\documentclass[
    letterpaper,
    10pt,
    english,
    aps,
    showpacs,
    showkeys,
    preprintnumbers,
    prd,
    floatfix,
    nofootinbib,
    superscriptaddress,
    notitlepage,
    twocolumn]{revtex4-1}

\def\articlecopyright{\textcopyright\ 20xx Elsevier Ltd. All rights reserved.}

\usepackage{cuted}
\makeatletter
\if@twocolumn\else
  
\fi
\makeatother
\usepackage{enumitem}
\usepackage{array}[=2016-10-06]
\usepackage{amsmath,amssymb,amsfonts,amsthm,makeidx,graphicx}
\usepackage{txfonts}
\usepackage{helvet}
\usepackage{cuted}
\usepackage[dvipsnames]{xcolor}
\renewcommand{\cite}[1]{\textcolor{brown}{\bf \citep{#1}}}

\definecolor{SlateBlue}{HTML}{355C7D}
\definecolor{CobaltBlue}{HTML}{0047AB}

\def\fhead#1{\noindent\textcolor{CobaltBlue}{\hspace{-0pt} \textbf{{\raisebox{-0.2ex}{\large \textbullet}} {\footnotesize\scriptsize #1:\quad}}}}

\def\eq#1{Eq.(\ref{eq:#1})}
\usepackage{nicefrac}
\usepackage{wrapfig}
\usepackage[switch,modulo]{lineno}
\usepackage{lineno}
\modulolinenumbers[5]
\usepackage{fix-cm}

\usepackage[pdfencoding = auto, psdextra]{hyperref}
\usepackage{color}
\usepackage{ulem}
\usepackage{lipsum}
\usepackage{xcolor}

\newcommand{\orcid}[1]{\,\href{https://orcid.org/#1}{\includegraphics[width=9pt]{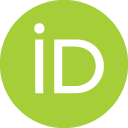}}\,}
\newcommand{\orcidTJ}{0000-0002-1334-7607} %
\newcommand{\orcidAK}{0000-0002-4090-0084} %
\newcommand{\orcidFO}{0000-0001-6799-2436} %
\newcommand{\muenster}{Institut f{\"u}r Theoretische Physik, Universit{\"a}t M{\"u}nster,
Wilhelm-Klemm-Stra{\ss}e 9, D-48149 M{\"u}nster, Germany}
\newcommand{\krakow}{Institute of Nuclear Physics Polish Academy of Sciences, PL-31342 Krakow, Poland}
\newcommand{\smu}{Department of Physics, Southern Methodist University, Dallas, TX 75275-0175, U.S.A.}

\def\smu{\affiliation{Department of Physics, Southern Methodist University, Dallas, TX 75275-0175, U.S.A.}}
\def\krakow{\affiliation{Institute of Nuclear Physics, Polish Academy of Sciences, 31342 Krakow, Poland}}
\def\muenster{\affiliation{Institute for Theoretical Physics, University of M{\"u}nster, Wilhelm-Klemm-Stra{\ss}e 9, 48149 M{\"u}nster, Germany}}

\begin{document}
\preprint{MS-TP-26-35}

\title{Global Analysis of Nuclear Parton Distribution Functions}
\thanks{Invited chapter to the Encyclopedia of Nuclear Physics (Elsevier).\\
Portions of this material are adapted from lectures delivered \\as part of the CTEQ Summer School series.\\[0pt]   %
}

\author{Tomas~Je\v{z}o\orcid{\orcidTJ}}
\email{tomas.jezo@uni-muenster.de}
\muenster{}

\author{Aleksander~Kusina\orcid{\orcidAK}} 
\email{aleksander.kusina@ifj.edu.pl}
\krakow{}

\author{Fredrick~Olness\orcid{\orcidFO}} 
\email{olness@smu.edu}
\smu{}

 \footnotetext{\articlecopyright\vspace{5pt} }

\begin{abstract}
This review surveys the theoretical framework and experimental inputs underpinning modern global analyses of proton and nuclear parton distribution functions (PDFs). We begin by introducing the fundamental theoretical concepts, including QCD factorization, sum rules, and scale evolution. We then survey the diverse experimental processes that constrain the individual quark and gluon distributions. Next, we present representative results from nuclear PDF analyses and discuss the associated theoretical and experimental uncertainties. Finally, we conclude with an outlook on future developments in the field, including anticipated advances from upcoming facilities such as the HL-LHC and the EIC.
\\
\vbox to 2.5cm {\null}
\end{abstract}

\date{\today}

\vspace*{2cm} 
\maketitle
\tableofcontents{}
\clearpage

\clearpage
\section{Introduction}

\fhead{The Fundamental QCD Force}
Of the four fundamental forces of nature, the strong interaction, governed by Quantum Chromodynamics (QCD),  remains one of the most challenging to understand quantitatively.
It exhibits the seemingly contradictory phenomena of quark and gluon confinement at large distances and asymptotic freedom at short distances. These distinctive features make QCD difficult to describe using perturbative methods and lead to a rich array of non-linear collective effects, including the formation of Quark–Gluon Plasma, whose properties continue to challenge and inspire theoretical and experimental investigation.

\fhead{Current and Future Experiments}
The ability to compute QCD processes with high precision is essential for interpreting the wealth of data collected at both fixed-target and collider experiments. These include measurements from the Fermilab Tevatron ($p\bar{p}$), DESY HERA ($ep$), BNL RHIC ($NN$), Jefferson Lab ($eN$), and the LHC ($pp, pN, NN$). Together, these data provide a robust foundation for precision QCD phenomenology and enable reliable predictions for current and future facilities, including the High-Luminosity LHC (HL-LHC)~\cite{ZurbanoFernandez:2020cco}, 
the Electron--Ion Collider (EIC)~\cite{AbdulKhalek:2021gbh},
and the Large Hadron electron Collider (LHeC)~\cite{LHeC:2020van}.

\begin{figure}[tb]
  \begin{center}
    \includegraphics[width=0.25\textwidth]{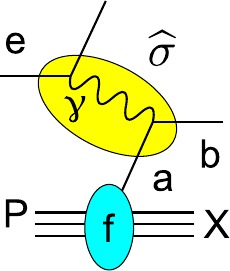}
  \end{center}
  \caption{This is a schematic illustration of the parton model for the process $ep {\to} b$ via photon exchange. The proton $p$ emits a parton $a$, which interacts with the electron $e$  via the exchange of a photon $\gamma$.   
  The parton distribution function (PDF) $f_{p\to a}$ (cyan) represents the (non-perturbative) probability of the proton emitting parton $a$. The partonic cross section $\widehat{\sigma}$ (yellow) denotes the (perturbative) hard-scattering process in which the parton $a$ and electron $e$ interact to produce the final state $b$. The remaining proton fragments are denoted by $X$.
  }
  \label{fig:epdis}
\end{figure}
\begin{figure}[tb]
  \begin{center}
    \includegraphics[width=0.48\textwidth]{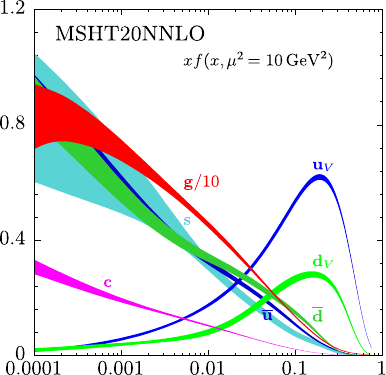}
  \end{center}
  \caption{A sample proton PDF at energy scale $\mu^2{=}10~{\rm GeV}^2$. 
  The gluon PDF is scaled by a factor of $1/10$ to facilitate comparison. 
  The up- and down-quark valence distributions $\{u_v, d_v\}$ show the characteristic peak at large $ x$.
  At this energy scale $(m_c {<}\mu {<} m_b{<}m_t)$, the charm PDF is present, but the bottom and top are not. 
  The width of the bands is an estimate of the PDF uncertainties.
  Figure from Ref.~\cite{ParticleDataGroup:2024cfk}.
 }
  \label{fig:protonPDF}
\end{figure}
\section{Parton Model}

We begin with the proton, whose partonic structure is well established, 
\cite{Ball:2026dyb, Cridge:2026sqj, Hou:2019efy,PDF4LHCWorkingGroup:2022cjn}
and then extend the formalism to nuclei. 
This generalization provides the theoretical framework needed to interpret the rich electron--ion scattering program at the forthcoming Electron--Ion Collider (EIC), enabling precise studies of the partonic structure of protons and nuclei.

\fhead{Parton Model}
The primary framework for studying the strong interaction in Quantum Chromodynamics (QCD) is the QCD Parton Model, which underpins modern calculations of the structure and interactions of protons and nuclei. By connecting the non-perturbative quark-and-gluon structure of hadrons to perturbatively calculable scattering processes, it provides the essential link between QCD and experimental observations. 

The parton model has successfully described a broad range of lepton--hadron and hadron--hadron scattering data, establishing it as one of the foundational theoretical tools of modern particle and nuclear physics~\cite{Soper:2026kvo}.

\fhead{An Example}
As a simple example illustrating the parton model shown in Fig.~\ref{fig:epdis}, consider the process in which an electron ($e$) scatters from a proton ($p$) by the exchange of a photon ($\gamma$) to produce a final-state particle ($b$). The corresponding cross section is proportional to:
\begin{align}
        \sigma_{ep\to b} \sim f_{p\to a}(x,\mu) \otimes \widehat{\sigma}_{ea \to b}(x,\mu) \quad .
   \label{eq:pm}
\end{align}
Here,  $\sigma_{ep\to b}$  is the experimental (observable) cross section for the \mbox{$(ep\to b)$} process,  
$f_{p\to a}(x,\mu)$ is the (non-perturbative) PDF which describes the  probability of a parton ``$a$'' with momentum fraction $x$ and energy $\mu$ being emitted from the proton $p$,  
and $\widehat{\sigma}_{ea\to b}(x,\mu)$ is the (perturbative) hard-scattering cross section (or partonic cross section) for the parton $a$ and electron $e$ to produce the final state~$b$.

In this example, we introduce the two key components of the parton model: the PDF ($f$) and the hard-scattering cross section ($\hat{\sigma}$). We will discuss each of these in turn.

\fhead{The Parton Distribution Functions (PDFs)}
The PDFs, $f_{p\to a}(x,\mu)$, describe the probability of finding a parton $``a"$
inside the proton with momentum fraction \mbox{$x\in[0,1]$} and energy scale $\mu$.
The parton can be a quark, anti-quark, or gluon.
In Figure~\ref{fig:protonPDF}, we show a sample set of proton PDFs. 

Because the parton distribution functions (PDFs) describe the proton's long-distance, non-perturbative structure, they are not amenable to perturbative calculations. Consequently, PDFs are traditionally determined through global analyses of experimental data,  although first-principles lattice QCD calculations are making steady progress toward determining PDFs directly from the underlying theory~\cite{Constantinou:2026wii}.

\fhead{Hard Cross Section}
The hard-scattering cross section, $\widehat{\sigma}$, describes the short-distance interaction between the electron and a parton that produces the final state. Unlike the non-perturbative structure of the proton encoded in the PDFs, this hard process involves only elementary particles at a large momentum-transfer scale. Consequently, it can be calculated systematically within perturbative QCD

\subsection{Factorization} 

\fhead{Factorization}
A central principle of the parton model which is illustrated in Fig.~\ref{fig:epdis} is the factorization principle, whereby the scattering process is decomposed into perturbative ($\widehat{\sigma}$) and non-perturbative ($f_{P\to a}$) contributions. 
Communication between these two components occurs exclusively through the exchanged parton~$a$~\cite{Collins:1989gx}.

\fhead{Hierarchy of Scales}
The fundamental principle underlying factorization is the separation of energy and time scales. In the proton’s rest frame, if a virtual photon interacts with an individual parton on a timescale much shorter than the proton’s internal dynamics, the remaining partons do not have sufficient time to respond during the scattering process. In this limit, the proton can be viewed as a static snapshot of its quark and gluon constituents, with their momentum distributions effectively frozen over the duration of the interaction.

More specifically, if the hard interaction is characterized by a large momentum scale Q, while the proton's internal dynamics are governed by the much lower non-perturbative scale $\Lambda$, then the condition
$Q\gg \lambda$
provides the scale separation that underlies the applicability of the parton model and QCD factorization.

Equivalently, this separation can be viewed in terms of time scales. The hard interaction occurs over a short time,
$t_{\rm short} \sim 1/Q$,
while the proton's internal dynamics evolve over a much longer time,
$t_{\rm long} \sim 1/\Lambda$.
Thus,
$t_{\rm short} \ll t_{\rm long}$,
which is equivalent to $Q\gg \Lambda$. During the brief hard interaction, the proton’s long-distance structure is effectively frozen, allowing the interaction to be described in terms of quasi-independent partons. This separation of short- and long-distance dynamics is the essential physical basis for the parton model and QCD factorization.

This separation of scales gives rise to the universality of PDFs, making them process-independent quantities that can be extracted from one set of measurements and applied to many different scattering processes.

While we have provided an intuitive explanation here,  factorization theorems have been rigorously proven for fundamental benchmark processes, including inclusive deep inelastic scattering (DIS), $e^+ e^-$-annihilation, and Drell–Yan lepton-pair production.

\fhead{Scale Invariance}
Let us briefly clarify the different energy scales that enter the parton model.

In Eq.~\ref{eq:pm}, the left-hand side, ($\sigma_{ep\to b}$), represents the physical cross section, and is therefore independent of any arbitrary theoretical scale choice. On the right-hand side, however, the cross section is factorized into a non-perturbative PDF ($f$) and a perturbatively calculable hard-scattering cross section ($\widehat{\sigma}$). The boundary between these two contributions is set by the \textbf{factorization scale},~($\mu$).

Generally, contributions from momentum scales below $\mu$ are absorbed into the non-perturbative PDF, while contributions at scales above $\mu$ are described by the perturbative hard-scattering cross section. The separation is not unique: changing $\mu$ shifts contributions between $f$ and $\widehat{\sigma}$. The PDFs therefore depend on $\mu$, as does the hard-scattering cross section, but these dependences cancel order by order up to the accuracy of the calculation. Consequently, the physical cross section $\sigma_{ep\to b}$ should be independent of the choice of factorization scale (up to residual higher-order theoretical uncertainties).

\fhead{Choice of Scales}
The factorization scale $\mu$ is not a physical observable; rather, it is a theoretical scale introduced to define the separation between the non-perturbative PDF and the perturbatively calculable hard-scattering cross section.

For inclusive DIS, the boson virtuality $Q$ provides the natural hard scale of the process. We therefore commonly choose
$\mu = Q$.
This choice is convenient because it aligns the factorization scale with the characteristic scale of the hard interaction, although other choices are possible.

For other processes, the natural hard scale may be different. For example, in Drell–Yan production of a $W$ or $Z$ boson, we typically choose
$\mu = m_{W,Z}$,
where $m_{W,Z}$ denotes the mass of the produced electroweak boson. More generally, we choose the factorization scale to be of the order of the process's characteristic hard scale.

The characteristic energy scale associated with the nucleon’s internal, long-distance QCD dynamics is set by the non-perturbative scale $\Lambda_{\rm QCD}$, typically around 200 MeV.
This provides the natural reference scale against which the much larger hard scale Q is compared.

\subsection{The Hard-Scattering Cross Section}

The hard-scattering cross section ($\widehat{\sigma}$), 
sometimes referred to as the partonic cross section,
can be calculated perturbatively order-by-order in perturbation theory. 

\fhead{Coupling Constants}
For the QCD processes, the expansion parameter is the strong coupling constant $\alpha_s(\mu)$. The specific value depends (logarithmically) on the $\mu$ scale, but at the $Z$-boson mass it is \mbox{$\alpha_s(m_Z)\simeq 0.118$}. 

We may also need to consider Quantum Electrodynamic (QED) processes where the perturbation expansion is governed by the fine-structure constant $\alpha(\mu)$. This is also scale-dependent, and is approximately \mbox{$\alpha(0)\sim 1/137$} for  low scales, and
\mbox{$\alpha(m_Z) = 1/128$} for  high scales.

At an approximate level, we note that \mbox{$\alpha_s^2 \sim \alpha$}; consequently, at next-to-next-to-leading order (NNLO or N2LO) in QCD, next-to-leading-order (NLO) QED corrections may also be relevant.

\fhead{Perturbative Order of Analyses}
Global analyses of proton PDFs are typically performed at N2LO with precisions approaching $\sim 1\%$ level, and significant progress is being made toward N3LO.~\cite{Ball:2026dyb, Cridge:2026sqj, Hou:2019efy,PDF4LHCWorkingGroup:2022cjn,xfitter2026}

Typical nuclear PDF  (nPDF) analyses are performed at NLO. Current efforts are extending these analyses to N2LO, building on the theoretical and computational developments established in proton PDF analyses~\cite{Eskola:2021nhw,AbdulKhalek:2022fyi,nCTEQ:2026ewr}. 
Note: the TUJU21 analysis fits nuclear PDFs at N2LO~\cite{Helenius:2021tof}.

\fhead{Pre-Computed Grid Techniques}
Although calculations are available for various processes at N2LO and N3LO, they typically involve multiple complex integrals, making direct numerical evaluation computationally expensive and often too slow for global fitting analyses.

To address this computational bottleneck, substantial effort has gone into developing precomputed-grid methods that accelerate these calculations. These methods reorganize the integration order so the convolution with the PDFs is performed last, allowing the computationally expensive parts of the calculation to be evaluated in advance.

All integrations, except for the final convolution with the PDFs, are evaluated in advance and stored as a multidimensional array of weights. Generating this grid is computationally intensive and can take considerable time, making it impractical to run within the repeated iterations of a global fitting loop.
Once the weight grid has been computed and stored, however, the final convolution with the PDFs can be evaluated quickly and efficiently.

Programs such as APPLgrid~\cite{Carli:2010rw}, 
fastNLO~\cite{Kluge:2006xs},
PineAPPL~\cite{Carrazza:2020gss} 
provide libraries and computational tools for implementing these precomputed-grid techniques. They enable the computationally expensive parts of higher-order QCD calculations to be evaluated in advance and stored as multidimensional grids of weights. These grids can then be convolved efficiently with PDFs, making the resulting predictions suitable for repeated evaluations within global fitting analyses.

\subsection{Characterizing the PDFs} 

\fhead{Determining PDFs}
Although PDFs are difficult to compute directly from first principles, they can be extracted from data using the factorized parton-model framework. The hard-scattering cross section ($\widehat{\sigma}$) is calculable perturbatively in QCD, while the observable cross section ($\sigma$) is measured experimentally. Comparing the two allows us to determine the PDFs.

\begin{figure}[tb]
  \begin{center}
    \includegraphics[width=0.48\textwidth]{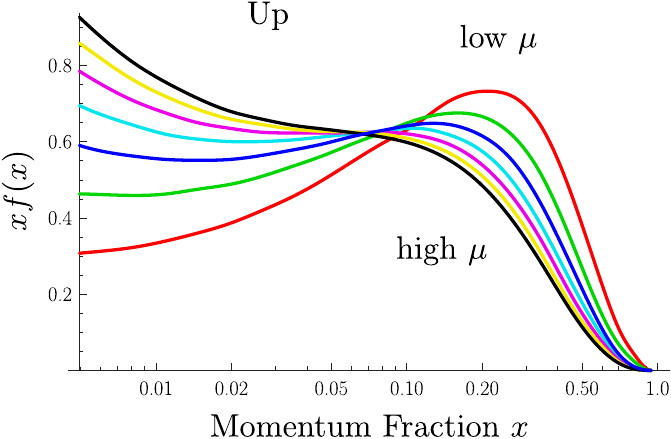}
  \end{center}
  \caption{We display the up quark PDF for a selection of energy scales $\mu$ as a function of the momentum fraction $x$. At low $\mu$ scales, we observe the characteristic valence peak at high $x$. As we increase the energy scale $\mu$, up quarks radiate gluons via the \mbox{$(u \to ug)$} process, which shifts the distribution toward lower $x$ values. This is evident in the plot, where the valence peak at large $x$ decreases while the low $x$ PDF increases.
  }
  \label{fig:upEvl}
\end{figure}

\fhead{Evolution Equation}
Although the factorization framework provides a strategy for determining the PDFs, the inversion problem remains formidable. The proton contains 13 types of partons (6 quarks, 6 anti-quarks, and the gluon), and each PDF depends on both the momentum fraction ($x$) and the energy scale ($\mu$). Extracting this large set of functions from a finite collection of experimental measurements is therefore a highly nontrivial undertaking.

An important simplification arises because QCD predicts how PDFs depend on the energy scale, $\mu$. Thus, rather than determining the PDFs independently at each scale, it suffices to specify them at a single reference scale $\mu_0$; their values at other scales can then be computed using the QCD evolution equations.

At low values of $\mu$, corresponding to a coarse spatial resolution, the proton is dominated by its primordial valence-quark structure ($uud$). As the resolution increases, additional partonic substructure becomes visible: quarks radiate gluons, and gluons subsequently split into quark--antiquark pairs or radiate additional gluons. 

These perturbative QCD processes determine how the PDFs evolve with the energy scale.
We can express this relation in terms of the DGLAP
(Dokshitzer, 
Gribov, 
Lipatov, 
Altarelli, 
Parisi) 
 evolution equations:
\begin{equation}
    \frac{\partial f_a(x,\mu)}{\partial \ln(\mu^2)} 
    \sim
    \frac{\alpha_s(\mu^2)}{2\pi} \, 
    \sum_b \,
    P_{a\to b} \otimes f_b    
    \quad .
    \label{eq:dglap}
\end{equation}
Here, $\alpha_s$ is the QCD strong coupling constant, and 
$P_{a\to b}$ describes the splitting function for parton $a$ to radiate parton $b$. At leading order, this occurs via processes such as $q{\to} qg$, $g{\to} q\bar{q}$, and $g{\to} gg$; it also extends to higher orders.

Therefore, once the PDFs are specified at an input scale ($\mu_0$), the DGLAP equations determine their values at any other scale ($\mu$). This transforms the inverse problem from determining a family of functions in both ($x$) and ($\mu$), to determining the PDFs at a single reference scale ($\mu_0$), with the scale dependence generated by QCD evolution.

In Figure~\ref{fig:upEvl} we show the up quark PDF at a selection of energy scales to illustrate the impact of DGLAP evolution from low to high scales.

\fhead{PDF Parametric Forms}
Operationally, we typically parameterize the PDF at the initial scale $\mu_0$ as 
\begin{equation}
   f_a(x,\mu_0) \sim
    c_0 \, x^{c_1} \, (1-x)^{c_2} \times I(x;c_3, ... , c_N)
    \quad .
    \label{eq:parm}
\end{equation}
where the function $I(x;...)$ can be a polynomial or a neural network. 
For example, the nNNPDF analysis~\cite{AbdulKhalek:2022fyi} uses a neural network to provide a flexible, model-independent parametrization of the initial nuclear PDFs.
The EPPS analysis~\cite{Eskola:2021nhw} parameterizes the nuclear modification factors, defined as the ratios of the nuclear PDFs to the corresponding proton PDFs; these factors describe how the parton distributions are modified when a proton is embedded in a nucleus.
The nCTEQ~\cite{nCTEQ:2026ewr} analyses used polynomial functional forms 
as shown in Eq.~\ref{eq:parm} to parametrize their initial PDFs.
Here, $c_0$ is a normalization constant, $c_1$ controls the small-$x$ behavior, and $c_2$ controls the large-$x$ behavior.

If we can extract the $\{c_0, ..., c_N\}$ parameters, we can determine the PDF at scale $\mu_0$ and use the DGLAP equation to then evolve to any $\mu$ scale. 

\fhead{PDF Sum Rules}
Prior to imposing constraints from experimental data, the PDFs must satisfy a variety of theoretical constraints embodied in fundamental sum rules. These relations constrain the allowed behavior of the parton distributions.

For a given parton flavor $q$, the PDF satisfies a set of sum rules. The first moment $\langle q \rangle$ determines the net number of partons of flavor $q$, while the second moment  $\langle xq \rangle$ determines the fraction of the proton's momentum carried by that flavor.
More specifically, we define:
\begin{align} \langle q \rangle  = \int_0^1 dx \, q(x) \ ,\qquad  
     \langle x\, q \rangle   = \int_0^1 dx \,x \, q(x)  \ . 
\end{align}
For the proton, the number sum rules must satisfy: 
\mbox{$\langle u -\bar{u} \rangle=2$},
\mbox{$\langle d -\bar{d} \rangle=1$},
and 
\mbox{$\langle s-\bar{s} \rangle=0$};
this reflects the primordial ($uud$) valence structure of the proton.
Note that the number sum rule involves the difference between the quark and antiquark distributions. This is necessary because QCD processes such as gluon splitting \mbox{$(g\to q\bar{q})$} can produce quark–antiquark pairs without changing the net flavor quantum number. Thus, although pair production can increase the individual quark and antiquark distributions, their difference remains unchanged. It is this difference that gives the conserved net number of quarks of a given flavor.

\begin{figure}[tb]
  \begin{center}
    \includegraphics[width=0.48\textwidth]{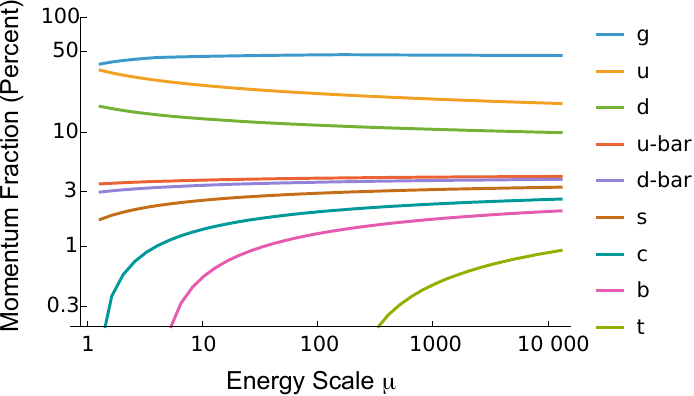}
  \end{center}
  \caption{We display the proton momentum fractions of the quarks and gluons 
  (in percent)  as a function of the energy scale $\mu$. 
  The anti-quark PDFs for strange, charm, and bottom are not shown, as these are equal to the corresponding quark PDFs. 
  In the limit of large $\mu$ scale the sea quarks $\{\bar{u},\bar{d},\bar{s}{=}s\}$ become comparable. 
  We use the 6-flavor PDF set from NNPDF3.0 of Ref.~\cite {NNPDF:2014otw}.
  }
  \label{fig:mom}
\end{figure}

\fhead{Momentum Fractions}
Momentum conservation dictates that the constituent partons must collectively carry the total momentum of the proton. Consequently, the momentum fractions carried by all quarks, antiquarks, and gluons must sum to unity, expressed as \mbox{$\sum_i \langle x q_i \rangle = 1$}, where the summation includes the gluon contribution. It is insightful to examine how the relative momentum distributions of these PDFs evolve across different energy scales.

In Fig.~\ref{fig:mom} we display the proton momentum fractions of the quarks and gluons as a function of the energy scale $\mu$. We observe that gluons carry approximately half of the proton's momentum. Additionally, the up quark contribution is roughly twice that of the down quark, consistent with the primordial $(uud)$ valence structure of the proton. At low energy scales, charm and bottom quarks are absent; however, as the scale increases, they emerge via the $g \to q\bar{q}$ gluon-splitting process once the energy threshold exceeds their respective quark masses. 

Figure~\ref{fig:mom} is generated using a \mbox{6-flavor} PDF set, in which the top-quark PDF is dynamically generated at sufficiently high energy scales. Because the top-quark PDF remains small over most of the relevant kinematic range, it is common practice to use \mbox{5-flavor} PDF sets instead. In the 5-flavor scheme, top quarks are not treated as partons in the initial state but are produced explicitly in the hard-scattering matrix element through the underlying \mbox{$g \to t\bar{t}$} partonic process.

\subsection{Generalizing to Nuclear PDFs}

\fhead{From Proton to Nuclear}
In the previous section, we outlined the general approach for determining proton PDFs. We will now use this as a starting point to generalize the approach for nuclei.

If QCD provides a complete description of the strong interaction, then its predictive power should extend beyond the proton to encompass the broad range of measurements on nuclear targets. The wealth of available nuclear data therefore offers stringent tests of the theory and its underlying assumptions.

Although proton PDF analyses describe free-proton data well, extending them to nuclear targets requires accounting for nuclear effects. This is especially important because nuclear data, such as neutrino scattering on heavy nuclei, offer unique constraints on the flavor decomposition of the nucleon PDFs.

\fhead{nPDFs in the literature}
Several nuclear parton distribution function (nPDF) analyses are currently available in the literature, employing a range of complementary methodological approaches, such as the 
  EPPS \cite{Eskola:2021nhw},
  nNNPDF \cite{AbdulKhalek:2022fyi}, 
  TUJU \cite{Helenius:2021tof}, 
  KSASG \cite{Khanpour:2020zyu}, 
  and DSSZ \cite{deFlorian:2011fp} analyses;
  for overviews see Refs.~\cite{Klasen:2023uqj, Arleo:2025oos}. 
In this paper, we use the nCTEQ26 framework as our primary example to illustrate the underlying methodology and key features, while also comparing its results with other available nPDF determinations. This approach allows us to discuss the specific features of nCTEQ26 in the broader context of existing analyses, while recognizing the different methodologies and complementary strengths of the various approaches.

\fhead{Constructing the nPDFs}
When parameterizing the parton distribution functions (PDFs) of a nucleus with charge Z and mass number A, ($f_k^A$), we first introduce an effective bound-proton ($f_k^{p/A}$) and bound-neutron ($f_k^{n/A}$) PDF~\cite{nCTEQ:2026ewr}.  
The nuclear PDF can then be constructed as follows:\footnote{%
It is common to normalize the nPDFs by the nuclear mass number $A$ to facilitate comparisons with proton PDFs and with nPDFs for different nuclei. However, when computing physical cross sections for a nucleus, the corresponding factor of $A$ must be restored. } %
\begin{align}
    f_k^A(x,Q) &= \frac{Z}{A} \, f_k^{p/A}(x,Q) + \frac{A-Z}{A} \, f_k^{n/A}(x,Q) \quad .
    \label{eq:npdf}
\end{align}
Here, the number of neutrons is \mbox{$N=A-Z$}.
For the bound neutron PDF, we typically assume it can be derived from the bound proton PDF relying on isospin symmetry by swapping the \mbox{$u\leftrightarrow d$} and \mbox{$\bar{u} \leftrightarrow \bar{d}$} quark distributions.
The bound-proton PDFs are parameterized in a manner analogous to the free-proton PDFs, with the same underlying functional form of \eq{parm} augmented by nuclear-dependent parameters, as discussed below.

\fhead{A-Dependence}
To incorporate the \mbox{A-dependence} of nuclear PDFs, we extend the parameterization of \eq{npdf} by promoting the coefficients ($c_i$) of \eq{parm} to A-dependent functions. This provides a unified framework in which the parton distributions evolve smoothly with the nuclear mass number and allows data from multiple nuclei to be fitted simultaneously.

There are several approaches for incorporating the nuclear  $A$-dependence into the PDF parameterization. For example, the nCTEQ26 framework models the $A$-dependence by parameterizing the coefficients $c_i$  as:
\begin{align}
    c_i(A) &=  p_i + a_i \, \ln A + b_i \, \ln^2 A  \quad . 
    \label{eq:adep}
\end{align}
This construction ensures that, in the limit $A \to 1$, the coefficients $c_i(A)$ reduce to the corresponding proton coefficients $p_i$. 
Consequently, the free-proton PDF serves as a natural boundary condition for the nuclear parameterization, improving the stability of the fit while reducing the number of independent free parameters.

This parameterization provides a smooth interpolation of the PDFs as a function of the nuclear mass number, $A$. As a result, nuclei with limited experimental constraints benefit from information provided by neighboring nuclei that are more precisely measured.
Conversely, the assumption of a smooth $A$-dependence limits the flexibility of the parameterization to describe nuclei with unusual structural properties, such as magic nuclei or weakly bound (halo) nuclei, which may exhibit behavior that deviates from the global trend.
A more general parameterization framework is therefore required to accommodate localized deviations from the smooth A-systematics associated with shell structure, weak binding, or other nuclear-structure effects.
An example of such a framework is explored in Ref.~\cite{nCTEQ:2023cpo}.

\begin{figure}[tb]
  \begin{center}
    \includegraphics[width=0.49\textwidth]{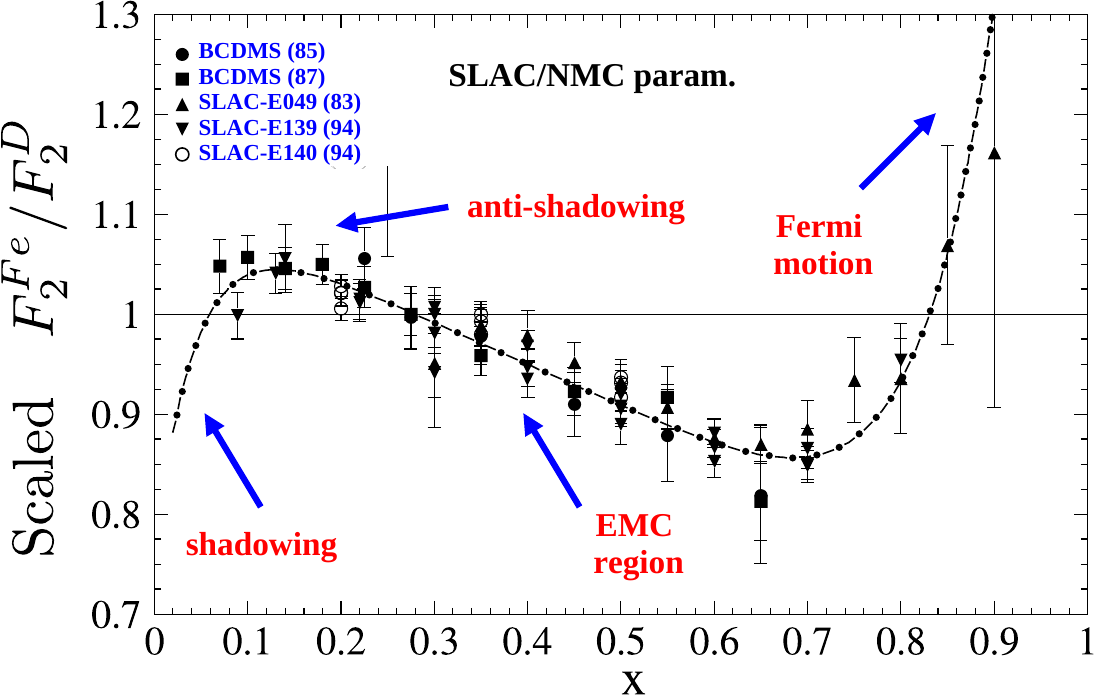}
  \end{center}
  \caption{The figure displays the nuclear modification ratio as a function of $x$ for neutral-current (NC) deep inelastic scattering (DIS) via photon exchange. 
  The ratio is constructed from the scaled structure functions of iron and deuterium, with the deuteron serving as an approximate isoscalar target, \mbox{$D \equiv (p+n)/2$.
  Figure from Ref.~\cite{Ruiz:2023ozv}.
  }
  }
  \label{fig:emc}
\end{figure}

\fhead{Nuclear PDF Modifications}
In the absence of nuclear interactions, \eq{npdf} would fully determine the nuclear PDFs as a simple superposition of free nucleons. While this provides a natural baseline, Fig.~\ref{fig:emc} illustrates the extent to which real nuclei deviate from this approximation.

In Fig.~\ref{fig:emc}, we compare the scaled structure function of iron, $F_2^{Fe}$, with that of deuterium, $F_2^D$. If nuclear effects were absent, this ratio would be unity.\footnote{%
For simplicity, we use deuterium as an approximation to the isoscalar combination of the proton and neutron, $(p+n)/2$. Although this approximation is subject to significant corrections, especially in the large-$x$ region, it is adequate for the present illustrative discussion.
} %
Instead, the data exhibit deviations of up to $\sim$15\%, revealing that the nuclear PDFs differ from a simple superposition of free-nucleon PDFs. Although \eq{npdf} provides a useful starting point, precision phenomenology requires incorporating these nuclear modifications.

 There are four distinct regions evident in Fig.~\ref{fig:emc}. 

\begin{itemize}

    \item 
At low values of $x$ (\mbox{$x \lesssim 0.1$}), the \textbf{shadowing region} emerges, where the ratio falls below unity~\cite{Paakkinen:2026dnh}.

    \item 
At slightly larger $x$ values (\mbox{$0.1 < x < 0.3$}), we transition into the \textbf{anti-shadowing region}. In this domain, the observed ratio surpasses unity, marking a distinct departure from the characteristics of the shadowing region.

    \item 
In the range \mbox{$0.3 < x < 0.7$}, the ratio falls approximately linearly, indicating a suppression of the nuclear structure function relative to that of the deuteron. This phenomenon, first observed by the European Muon Collaboration (EMC), is known as the \textbf{EMC effect}.
 
    \item 
For very large values of $x$ \mbox{$(x \gtrsim 0.7)$}, the ratio enters the \textbf{Fermi-motion} region, where it exceeds unity. In heavy nuclei, the Fermi motion of nucleons, together with nucleon--nucleon correlations, broadens the momentum distribution, allowing partons to probe momentum fractions that effectively extend beyond those of free nucleons. Consequently, the nuclear structure function is enhanced at large $x$, leading to a rapid increase in the ratio.

\end{itemize}

The results shown in Fig.~\ref{fig:emc} correspond to neutral-current (NC) deep inelastic scattering mediated by photon exchange. For charged-current (CC) interactions mediated by $W^\pm$ bosons, the extracted nuclear modifications appear to be systematically different. Reconciling these distinct modifications into a unified fit introduces tensions between the NC and CC datasets, which we examine in greater detail in our discussion of the DIS data~\cite{Kovarik:2010uv,Muzakka:2022wey}

\fhead{Super-Fast Partons}
For the proton, the momentum fraction $x$ lies in the range \mbox{$0 {\le} x {\le} 1$}. The upper bound follows directly from momentum conservation, ensuring that no parton can carry more than 100\% of the proton's momentum.

In the nuclear case, the kinematic limit $x{=}1$ is not strictly enforced. Because nucleons within a nucleus can exchange momentum through their interactions, a parton may carry a momentum fraction slightly greater than unity when measured relative to the average nucleon momentum. Such configurations are referred to as superfast partons.

Although superfast partons are physically allowed, both theoretical estimates and experimental measurements indicate that the PDFs are strongly suppressed in the region $x{>}1$. Consequently, most nuclear PDF analyses restrict their parameterizations and fits to the region $x{\leq}1$. This approximation greatly simplifies the analysis while having a negligible impact on the phenomenologically relevant observables, allowing the nuclear PDF framework to be implemented in a manner closely analogous to the proton case.

\fhead{Summary}
We have developed a mechanism for fitting the nuclear PDF in a manner analogous to that of the proton PDFs. This approach leverages the established theoretical framework of proton structure functions to systematically incorporate nuclear corrections, such as shadowing and Fermi motion, directly into the global fit analysis. 
By adopting a consistent methodology, we aim to minimize biases in the extraction of nuclear parton distribution functions (nPDFs) and establish a robust foundation for predicting cross sections in high-energy scattering processes involving nuclei. These predictions span a broad range of collision systems, including lepton–nucleus, proton–nucleus, and nucleus–nucleus collisions.
\section{The Global Fitting Process}

\begin{figure}[tb]
  \begin{center}
  \fbox{
    \includegraphics[width=0.48\textwidth]{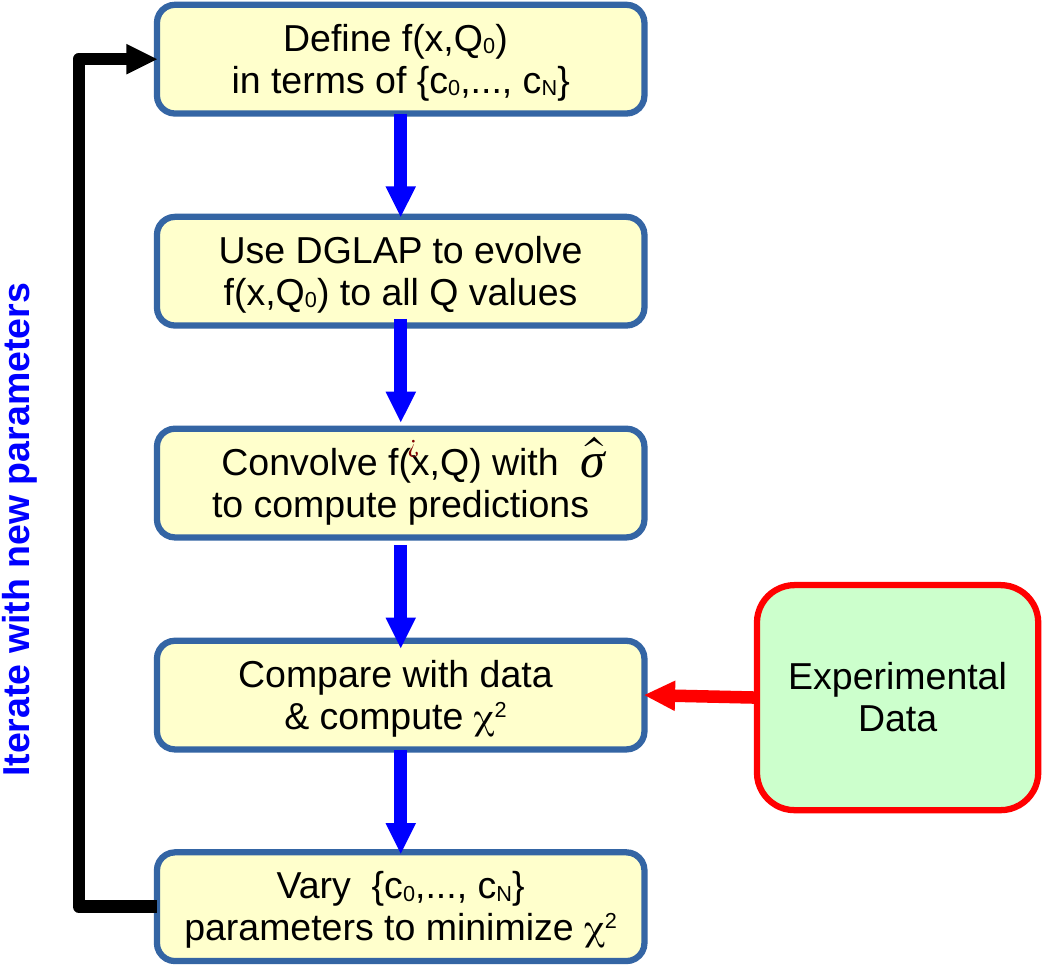}
    }
  \end{center}
  \caption{This flowchart illustrates the comprehensive workflow underlying a global PDF analysis, from theoretical inputs and experimental data selection to the final extraction of PDFs.
    }
  \label{fig:flowchart}
\end{figure}

\fhead{PDF Global Fitting}
Given the preceding analysis, we have established a methodology for determining the PDFs, as illustrated in the flowchart provided in Figure~\ref{fig:flowchart}.

\begin{enumerate}

    \item 
    Given a parameter set $\{c_0,\ldots,c_N\}$, the PDFs are specified at an initial scale $\mu_0$.

    \item 
    The PDFs are subsequently evolved to all relevant scales $\mu$ using the DGLAP evolution equations.
    
    \item
    The convolve of the PDF $f$ with the perturbatively calculable hard-scattering cross section $\widehat{\sigma}$ then yields theoretical predictions for the observable cross sections.

    \item 
    The predicted cross sections are directly compared with experimental measurements to assess the goodness of fit as quantified by~$\chi^2$.
 
    \item 
    The parameters  $\{c_0,\ldots,c_N\}$ are varied to minimize the $\chi^2$ and     obtain the optimal fit. 

\end{enumerate}
We now provide details of the fitting procedure in the following.
 
\fhead{The Fit Quality}
To assess how well a given set of PDFs describes the data, we construct a $\chi^2$ measure of the discrepancy between experiment and theory,
\begin{align}
\chi^2(c_N) &= \sum_i 
\frac{[D_i-T_i(c_N)]^2}{\delta \sigma_i^2}
\end{align}
which is summed over all the $ i$ data points. 
Here, $D_i$ is the experimental measurement,  
$T_i(c_N)$ is the theoretical prediction obtained from the PDFs with parameters $c_N$, and 
$\delta\sigma_i$ is the uncertainty on the measurement. 

Ideally, experimental measurements are accompanied by normalization, statistical, uncorrelated systematic, and correlated systematic uncertainties.
A variety of methodologies are available for incorporating experimental uncertainties into the $\chi^2$ definition and the fitting procedure, providing a consistent and rigorous treatment of statistical and systematic uncertainties\cite{Ball:2026dyb,Cridge:2026sqj,Hou:2019efy,PDF4LHCWorkingGroup:2022cjn,PDFLattice2024,Muzakka:2022wey,nCTEQ:2026ewr,Eskola:2021nhw,AbdulKhalek:2022fyi}.

By systematically varying the input parameters $\{c_N\}$, we can map out the $N$-dimensional $\chi^2$ landscape and identify its minimum. 
Recall that the initial PDF parametrization at the input scale, $\mu_0$, can be represented either by a chosen functional form with adjustable parameters or by a neural network.
The parameter values corresponding to this minimum define the best-fit PDFs, providing the optimal description of the experimental data within the chosen theoretical framework.

To highlight the core ideas, we have intentionally set aside several technical aspects of the analysis, including correlated systematic uncertainties, theoretical uncertainties, and other complexities that are incorporated in state-of-the-art PDF fits.
Details can be found in Refs.~\cite{Bailey:2020ooq,NNPDF:2024dpb,Hou:2019efy,Kovarik:2015cma,Eskola:2021nhw},

\fhead{Initial Conditions}%
For a global PDF analysis, a common choice for the input scale is
$\mu_0=m_c$, where $m_c$ is the charm-quark mass. In the conventional perturbative approach, heavy quarks, including charm, bottom, and top, are
assumed to vanish below their respective mass thresholds. 
Therefore, their PDFs are taken to be zero at the input scale. At higher scales, charm quarks are generated perturbatively through gluon splitting, 
\mbox{$g \to c \bar{c}$}, which referred to as  extrinsic charm distribution. This assumption significantly simplifies the initial parametrization, allowing the fit to focus on the light-quark distributions $\{u,d, s\}$, their antiquarks, and the gluon PDF at the input scale.

The treatment of charm in the proton distinguishes between two contributions: extrinsic charm and intrinsic charm.  While extrinsic charm is generated perturbatively through gluon splitting, the proton may also contain a nonperturbative charm component, known as intrinsic charm (Brodsky et al. 1980, 2015). This contribution arises from higher Fock-state configurations of the proton wave function that include charm-anticharm pairs. Unlike extrinsic charm, intrinsic charm can lead to a non-zero charm PDF at the input scale, even below the charm-quark mass~\cite{Ball:2022qks,Lyonnet:2015dca}.

The proton contains valence u and d quarks; therefore, we parametrize these separately from the u-bar and d-bar anti-quarks.
For the valence quarks, $u_v$ and $d_v$, we define these distributions as the difference between the corresponding quark and antiquark PDFs:
\mbox{$u_v = u-\bar{u}$}
and
\mbox{$d_v = d-\bar{d}$}.
This difference isolates the net quark content of the proton, excluding quark–antiquark pairs dynamically generated by processes such as gluon splitting.

Regarding the strange quark PDF, we assume it is generated via the $g \to s \bar{s}$ splitting process; therefore, we often set $s(x) = \bar{s}(x)$.
While some experimental measurements, such as neutrino deep inelastic scattering (DIS)~\cite{NuTeV:2007uwm}, have provided separate determinations for the strange quark (s) and anti-quark (s-bar) distributions, the observed difference remains minimal. Furthermore, higher-order gluon splitting processes may contribute to a slight inherent asymmetry between s and s-bar~\cite{Catani:2004nc}

\fhead{Counting Parameters}
Thus, at the inital scale $\mu_0$, we need to parametrize six PDF functions of~$x$:
$\{u,d,s,g,\bar{d},\bar{u}\}$. 
We will first count the free parameters in a polynomial parametrization of the initial PDFs, and then consider the corresponding parameter count for a neural-network representation.

\fhead{Polynomial Parameters}
When the initial PDFs at the starting scale are described by a parametrized functional form, we can identify and count the number of free parameters that must be determined through the fitting procedure. These parameters define the flexibility of the initial PDF parametrization and are the quantities adjusted during the fit to describe the experimental data.

For example, the CJ15 analysis~\cite{Accardi:2016qay} uses the functional form \begin{align}
    x f_a(x,\mu)
 &=
 c_0 x^{c_1} (1-x)^{c_2} (1+ c_3 \sqrt{x} + c_4 x)
 \end{align}
to parametrize the initial PDFs. 
This form is replicated for each PDF flavor $a$.
Although alternative parametrization forms are used in the literature, this example is sufficiently representative to illustrate the general approach.

Not all parameters in this parametrization are treated as free parameters; some are fixed during the fitting procedure, and others are constrained as noted below.
If we were to use an average of 5 parameters per parton flavor, we would arrive at a total of 30 free parameters (for instance, CT18~\cite{Hou:2019efy} uses 29, while MSHT~\cite{Bailey:2020ooq}) incorporates~32.

For the nuclear case, introducing \mbox{A-dependence} as illustrated in \eq{adep} triples the number of parameters. However, by using the proton PDF as a boundary condition to constrain the $p_i$ term in \eq{adep}, we can reduce the number of additional parameters to just twice that of the proton case.
Given the amount of available nuclear data, we further limit the number of free $a_i$ and $b_i$ parameters to approximately 30, a range comparable to that used for the proton. For example, nCTEQ26 uses 36 parameters~\cite{nCTEQ:2026ewr}, while EPPS21 uses~24~\cite{Eskola:2021nhw}.

\fhead{Neural Network Parameters}
If we use a neural network to describe the initial PDF, then the function 
\mbox{$I(x;c_3, ..., c_N)$} of Eq.~\ref{eq:parm} will be replaced by a neural network of the form $\textrm{NN}_a(x,A)$ where $a$ represents the flavor, and $A$ is the atomic mass number. 
The specific neural-network architecture can vary, but it generally consists of an input layer, one or more hidden layers, and an output layer. The total number of trainable parameters depends on the network configuration, including the number of layers and the number of neurons in each layer. 
For typical PDF applications, the number of trainable parameters can range from a few hundred to considerably more, depending on the network architecture.

\section{The Data}

\begin{figure}[!tb]
    \centering
    \includegraphics[width=0.45\textwidth]{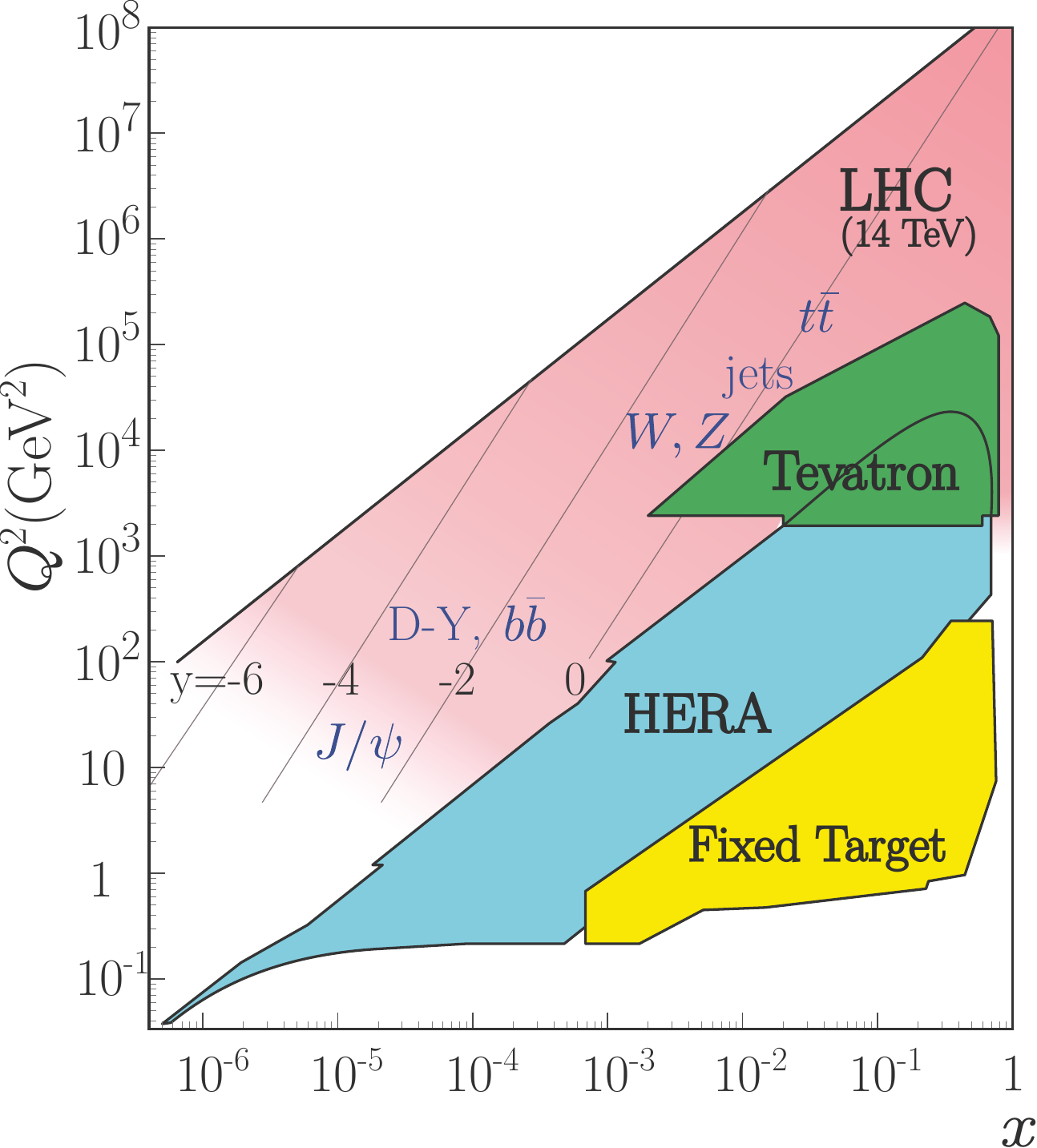}
    \caption{The figure illustrates the $\{x,Q^2\}$ kinematic coverage of selected experimental measurements used in global PDF analyses. The LHC extends the coverage to the highest energies through proton--proton collisions at up to 14~TeV, while the Tevatron provided complementary $p\bar{p}$ data at 2~TeV. HERA mapped a broad region of $(x,Q^2)$ through electron--proton ($ep$) scattering at 314~GeV, and a wide variety of fixed-target experiments constrain the lower-energy, larger-$x$ region.
    Not shown here is the RHIC collider, which had 255~GeV protons and 100~GeV nucleon beams ranging from proton to uranium.
    Figure adapted from Ref.~\cite{ParticleDataGroup:2024cfk}.
    }
    \label{fig:xqPlanePDG}
\end{figure}

\begin{figure}[!tb]
    \centering
    \includegraphics[width=0.45\textwidth]{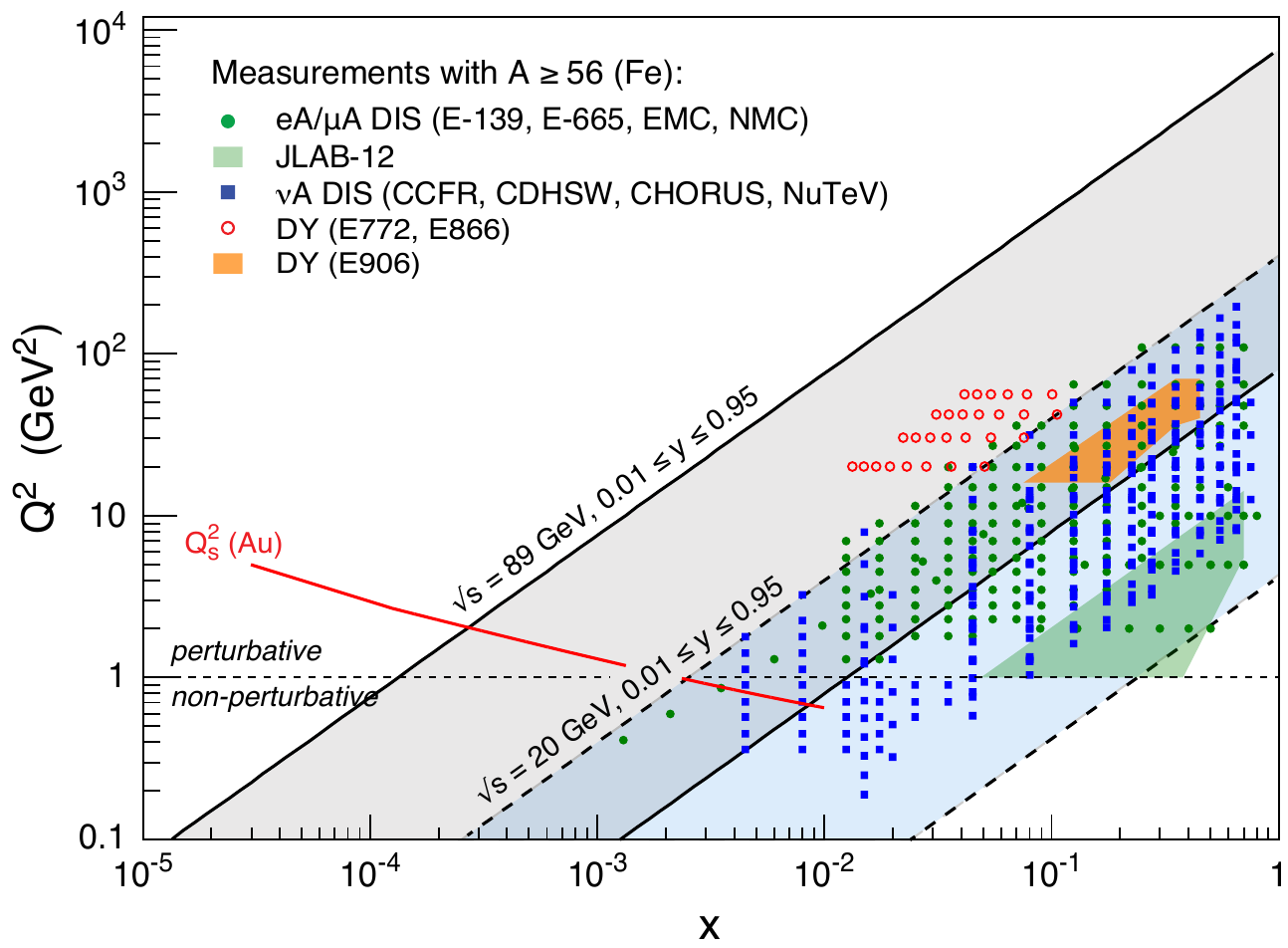}
    \caption{The $\{x,Q^2\}$ kinematic coverage of the EIC for DIS on nuclei compared to that of previous experiments. The expected ``saturation scale'' $Q^2_s(x)$ for non-linear gluon dynamics in a heavy nucleus is indicated by a red line.
    Figure from Ref.~\cite{AbdulKhalek:2021gbh}.
    }
    \label{fig:xqPlaneEIC}
\end{figure}

At this stage, the PDFs are specified in terms of a set of free parameters at the input scale $\mu_0$. To determine the $\{c_N\}$ parameters, we compare the model predictions with experimental data and iteratively adjust them until the agreement between theory and experiment, as measured by $\chi^2$, is optimized. In this way, the experimental measurements determine the PDFs that best describe the observed scattering processes.

A comprehensive determination of the PDFs requires including diverse experimental data spanning a wide range of kinematics. Since different measurements probe different parton flavors and momentum fractions, only a global analysis of complementary datasets can yield a robust and precise determination of the partonic structure.

In this section, we examine a representative set of experimental measurements that play a central role in constraining PDFs. Each dataset provides complementary information on different parton flavors and kinematic regions.

In Figure~\ref{fig:xqPlanePDG} we display the kinematic regions covered by various experimental facilities, including fixed-target experiments, the HERA $ep$ collider, the Tevatron proton--anti-proton collider, and the Large Hadron Collider (LHC) proton-proton collider. 
Similarly, Figure~\ref{fig:xqPlaneEIC} shows the kinematic reach of the future Electron Ion Collider (EIC) along with other selected measurements.

\goodbreak
\subsection{Deep Inelastic Scattering}
\begin{figure}[tb]
  \begin{center}
    \includegraphics[width=0.40\textwidth]{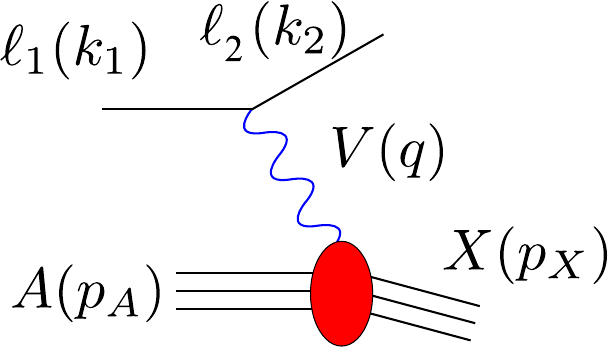}
  \end{center}
  \caption{We display the basic lepton-nucleus DIS process $\ell_1(k_1)+ A(p_A)\to \ell_2(k_2)+X(p_X)$ where the incoming lepton can be a charged lepton ($e,\mu,\tau$) or a neutrino $\{\nu_e,\nu_\mu,\nu_\tau\}$. The process is mediated by the exchange of a vector boson $V$ with momentum~$q$.}
  \label{fig:pmDIS}
\end{figure}
\subsubsection{The DIS Process}

One of the most important sources of information for determining PDFs is provided by deep-inelastic scattering (DIS) measurements. Owing to their clean experimental environment and direct sensitivity to the partonic structure of hadrons, DIS data have served as the cornerstone of PDF analyses for decades~\cite{Devenish:2004pb}. 

In the pioneering deep-inelastic scattering (DIS), a high-energy electron beam was directed onto a nuclear target, and the outgoing electrons were precisely measured. 

The term ``deep inelastic scattering" (DIS) derives its name from two primary characteristics: ``deep," as it involves probing the internal structure of the hadron, and ``inelastic," as the process results in the fragmentation of the hadron.

Conceptually, these experiments are reminiscent of the classic Rutherford scattering experiment, in which alpha particles were scattered by gold atoms, revealing the existence of a compact atomic nucleus. 

\fhead{Kinematic Variables}
In fully inclusive DIS, the energy and scattering angle of the outgoing electron are measured, independent of the hadronic final state. As a result, the cross section is inclusive over all possible hadronic final states and depends only on the kinematics of the scattered lepton.

The basic DIS process and kinematics are displayed in Figure~\ref{fig:pmDIS} showing the incoming lepton $\ell_i(k_1)$ and 
nucleus $A(p_A)$ exchanging an intermediate vector boson $V(q)$ to then produce the scattered outgoing lepton $\ell_2(k_2)$ and the remnants of the nucleus $X(p_x)$.

The energy ($E'$) and scattering angle ($\theta$) of the outgoing electron determine the DIS variables $x_{\rm BJ}$ and $Q^2$. Here, $x_{\rm BJ}$ is closely related to the partonic momentum fraction $x$, while $Q^2$ represents the squared momentum transfer of the exchanged boson and sets the characteristic scale of the interaction.
The relationship between $\{E',\theta\}$ and $\{x_{BJ},Q^2\}$ are given by:~\cite{ParticleDataGroup:2024cfk}
\begin{align}
    x_{\rm BJ} &= \frac{Q^2}{2 p \cdot q} 
    = \frac{2 E E' \sin^2(\theta/2)}{M(E-E')} 
    \quad , \\
    Q^2 &= -q^2
 = 4 E E' \sin^2(\theta/2) \quad .  
 \label{eq:xq}
 \end{align}
 Here, $E$ is the energy of the initial electron, and $M$ is the mass of the proton.\footnote{%
For notational simplicity, we will henceforth drop the ``BJ'' subscript. 
For the precise relation between $x_{\rm BJ}$ and the parton momentum fraction $x$, see Ref.~\cite{Ruiz:2023ozv}.}

It is also useful to define the inelasticity \mbox{$y=(q\cdot p)/(k_1 \cdot p)$} 
which has a range \mbox{$y\in [0,1]$}; this is proportional to the energy loss of the electron in the nucleon rest frame. 
Additionally, we define 
\begin{align}
W^2& =(p+q)^2 
= M^2 + Q^2 \left( \frac{1-x}{x} \right)
\quad , 
\end{align}
which is the squared mass of the recoil hadronic system, and \mbox{$s=(k_1+p)^2$}, which is the squared center-of-mass energy of the process.
\subsubsection{DIS Structure Functions}

\fhead{DIS Structure Functions}
The differential cross sections for both neutral-current (NC) and charged-current (CC) deep-inelastic scattering can be written in terms of the structure functions $F_{1,2,3}$. Within the parton model, these structure functions can be expressed in terms of the underlying parton distribution functions (PDFs), thereby connecting the measured cross sections to the proton's quark and gluon structure.
Specifically, the expression is:~\cite{ParticleDataGroup:2024cfk}
\begin{align}
    \frac{d^2 \sigma^i}{dx \, dy} 
    &= x(s-M^2) \, \frac{d^2 \sigma^i}{dx \, dQ^2} 
    \nonumber\\ 
    &= 
    \frac{4\pi \alpha^2}{x y Q^2} \, \eta^i \,
    \left\{
    \left(
    1-y- \frac{x^2 y^2 M^2}{Q^2}
    \right) F_2^i
    \right.
    \nonumber\\
    &\left.
    +(y^2 x)\, F_1^i \,
    \mp
    \left( y-\frac{y^2}{2} \right) x F_3^i
    \right\}
    \label{eq:dsig}
\end{align}
where\footnote{%
The $\eta^i$ factors account for the boson couplings and propagators. 
For the photon, $\eta^\gamma=1$, while $\eta^{Z,W}$  
involve the $G_F$ Fermi coupling constant, and are suppressed by propagator factors of $Q^2/(Q^2+M_{Z,W}^2)$. See Ref.~\cite{ParticleDataGroup:2024cfk} for the full details. 
}  %
\mbox{$i$=NC, CC} corresponds to the neutral-current (NC) or charged-current (CC) processes.
$\alpha$ is the electromagnetic coupling constant, 
and $M$ is the proton mass. 
For the $\mp$ in last term of \eq{dsig}, the ‘‘–’’ sign is taken for an incoming anti-lepton
$\{e^+, \bar{\nu}\}$, and the ``+'' sign for an incoming lepton  $\{e^-,\nu\}$.
As we typically work in the limit where $M^2/Q^2$ is small, 
the $F_2^i$ term simplifies to $(1-y)F_2^i$. 

In \eq{dsig}, we present $\{F_1,F_2,F_3\}$, but neglect $\{F_4,F_5,F_6\}$.
In the most general case,  $d^2\sigma$ is derived by constructing all possible Lorentz-invariant tensors from the available four-vectors, thus resulting in six independent structure functions. The structure function $F_6$ vanishes by CP invariance, while the contributions from 
$F_4$ and $F_5$ are proportional to the square of the lepton mass. Consequently, for light charged leptons these terms are strongly suppressed and are generally neglected~\cite{Spezzano:2025kvi,Ruiz:2023ozv}. 

\fhead{Proton Mass vs. Nucleon Mass}
An~important point is that $M$ denotes the nucleon (proton) mass, not the mass of the nucleus. This distinction has important consequences, as corrections to the parton-model factorization framework are controlled by powers of $M/Q$, rather than $AM/Q$. 

This behavior guarantees that corrections to factorization remain under control and do not scale with the nuclear mass number (A). As a result, the factorized description remains applicable to both light and heavy nuclei, enabling reliable theoretical predictions across the periodic table. The details of this property can be found in Ref.~\cite{Ruiz:2023ozv}.

\fhead{Longitudinal Structure Functions}
The longitudinal structure function  is \mbox{$F_L = r^2 F_2 - 2 x F_1$}, 
where \mbox{$r^2=1+4\varepsilon^2$} and \mbox{$\varepsilon=(xM/Q)$}. 
The ratio $r$ is typically small over much of the DIS kinematic range, 
and thus   \mbox{$F_L \simeq F_2 - 2 x F_1$}.

Since the longitudinal structure function is directly related to the difference between $F_2$ and $2xF_1$, its behavior is closely connected to the Callan-Gross relation. In the massless, leading-order parton model, the Callan-Gross relation, $F_2=2xF_1$, implies that the longitudinal structure function vanishes, $F_L=0$. This relation reflects the spin-$1/2$ nature of the proton's quark constituents; if the proton were instead composed of scalar (spin-0) partons, this relation would not hold~\cite{Callan:1969uq}.

Although the Callan--Gross relation is not exact, it provides a simple explanation for why the longitudinal structure function $F_L$ is comparatively small. Deviations from this relation arise from higher-order QCD corrections and other effects beyond the naive parton model~\cite{Schwartz:2010bz}.

Because the leading-order (LO) $F_L$ quark-initiated contribution is suppressed, the next-to-leading-order (NLO) contributions play a much more significant role. In particular, the sizable gluon-initiated contribution at NLO makes the longitudinal structure function $F_L$ a sensitive probe of the gluon parton distribution function (PDF)~\cite{Nocera:2026est}.

\fhead{\boldmath$F_3$ Structure Functions}
The structure function $F_3$ is associated with parity-violating interactions. 
In NC DIS mediated by photon exchange, parity is conserved, and therefore the photon makes no contribution to $F_3$. 
The \mbox{Z-boson} with mass $M_Z$ can contribute to $F_3$, but this is suppressed by factors of 
$Q^2/(Q^2+M_Z^2)$, and is therefore negligible for most low-energy DIS measurements.

The $W$-boson coupling is left-handed, so this is maximally parity violating.  But, this is suppressed by factors of 
$Q^2/(Q^2+M_W^2)$, and is therefore negligible for most low-energy DIS measurements.

\subsubsection{DIS Kinematic Cuts}

\begin{figure}[tb]
  \begin{center}
    \includegraphics[width=0.48\textwidth]{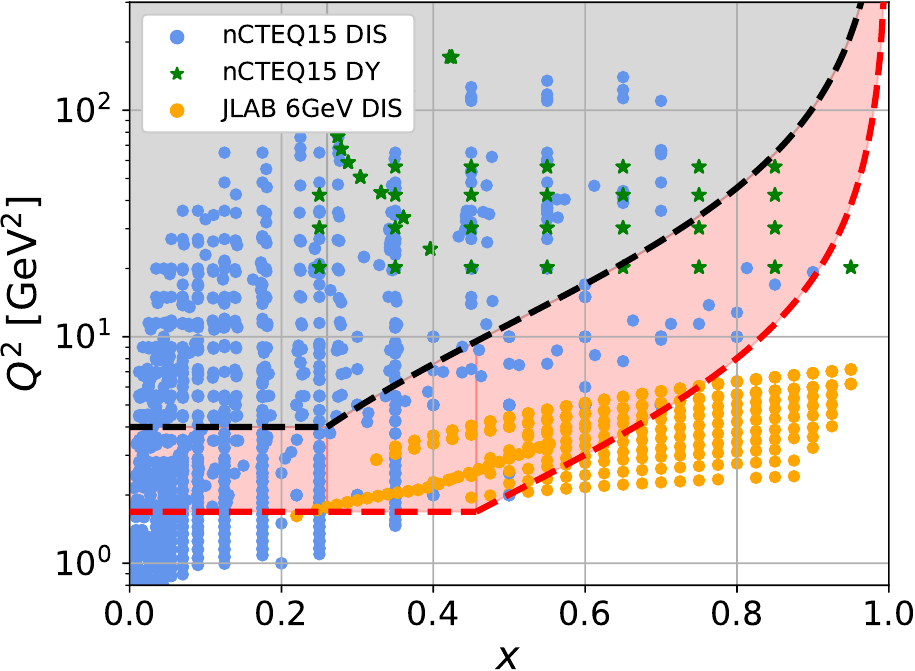}
  \end{center}
  \caption{
  The figure illustrates two commonly used sets of kinematic cuts applied to the DIS data. The black lines correspond to the more conservative cuts 
  \mbox{$\{Q^2, W^2\}=\{2^2, 3.5^2\}~{\rm GeV}^2$}  which exclude the Jefferson Lab (JLab) data shown as orange circles. The red lines indicate the relaxed cuts,  \mbox{$\{Q^2,W^2\}=\{1.3^2, 1.7^2\}~{\rm GeV}^2$},  which retain a substantial fraction of the JLab measurements.
  Figure from Ref.~\cite{Segarra:2020gtj}.
    }
    \label{fig:xqCut}
\end{figure}

\fhead{DIS Kinematic Cuts}
When selecting Deep Inelastic Scattering (DIS) data for global Parton Distribution Function (PDF) fits, it is standard practice to implement specific kinematic cuts. 

First, a lower bound is imposed on the $Q$ variable ($Q > Q_{cut}$); this is necessary because $Q$ defines the scale for the strong coupling constant, $\alpha_s(Q)$, which increases as the scale decreases. Consequently, this threshold ensures the exclusion of the non-perturbative, low-$Q$ regime. 

Second, we impose a lower cut on the invariant mass of the hadronic final state, $W$, to ensure that the selected events lie in the DIS regime and avoid the resonance region, where individual hadronic resonances dominate the final state.

Figure~\ref{fig:xqCut} illustrates the impact of these kinematic cuts in the $\{x,Q^2\}$ plane. The conservative cuts (shown by the black lines) exclude a substantial fraction of the available data, including the entire 6~GeV Jefferson Lab (JLab) data set. In contrast, the relaxed cuts extend into the lower-$Q^2$, higher-$x$ region, allowing a significantly larger body of data—including the JLab measurements—to be incorporated into the global analysis.

Studies have demonstrated that reliable global fits can be extended into this kinematic region, provided that additional theoretical corrections (including deuteron nuclear effects,~\cite{Accardi:2016qay,Li:2023yda,Alekhin:2022tip} target-mass corrections,~\cite{Ruiz:2023ozv}, short range correlations,~\cite{Hen:2026hyi} and higher-twist contributions\cite{Melnitchouk:2026isw}) are consistently included. Extending the analysis is particularly valuable because JLab experiments probe the large-$x$ frontier, while the EIC will provide a wealth of precision data at lower $Q^2$, together greatly expanding the kinematic reach of future PDF determinations.

\subsection{Neutral Current (NC) DIS}

We first examine the neutral-current (NC) DIS process, where a high-energy electron scatters from a nucleon or nucleus via the exchange of a virtual photon: $e N \to e  X$.
Because the electromagnetic interaction is well understood, NC DIS provides a particularly clean window into the partonic structure of hadronic matter.

\fhead{Proton Structure Functions}
To simplify our discussion, we will work at leading order, as the relationship between the $F_{1,2,3}$ structure functions and the PDFs is particularly straightforward in this limit.
This analysis can be extended to higher orders; the nuclear PDF analysis is typically performed at NLO, and the proton analysis at NNLO.

According to the Callan-Gross relation, $F_1$ is directly related to $F_2$. Furthermore, since $F_3$ vanishes for a photon, we will focus our analysis on the $F_2$ structure function.
 
Because the photon couples to quarks in proportion to their charge, the $F_2^{ep}$ structure function is proportional to the individual parton PDFs weighted by the square of their charges. 
Thus, we find: 
\begin{align}
    F_2^{ep} &= \frac{4}{9} \left[ u + \bar{u}+ c + \bar{c} \right]
              + \frac{1}{9} \left[ d + \bar{d}+ s + \bar{s} \right] 
              \, .
\label{eq:fep}             
\end{align}
In the above, the heavy b and t quarks have been neglected. 

\fhead{Neutron Structure Functions}
While we unfortunately do not have free neutron targets, it is useful to compare the corresponding electron-neutron structure function $F_2^{en}$.

The proton and neutron differ primarily in their valence-quark content: the proton has the valence structure $uud$, while the neutron has $ddu$. Assuming isospin symmetry, the neutron structure functions can therefore be obtained from those of the proton by interchanging the up- and down-quark distributions:
 $u\leftrightarrow d$ and $\bar{u}\leftrightarrow \bar{d}$.
 Thus, for  the neutron structure function $F_2^{en}$ we have:
\begin{align}
    F_2^{en} &= \frac{4}{9} \left[ d + \bar{d}+ c + \bar{c} \right]
              + \frac{1}{9} \left[ u + \bar{u}+ s + \bar{s} \right] 
              \, .
\label{eq:fen}             
\end{align}
Note that the PDFs in \eq{fen} are those of the proton.\footnote{%
To be explicit, we assume $u=u_p=d_n$, $d=d_p=u_n$ for the quarks, and similarly for the anti-quarks.
}  %

\fhead{Isoscalar Structure Functions}
A useful quantity to examine is the isoscalar distribution, defined as the average of the proton and neutron distributions, $I=(p{+}n)/2$.
Many nuclei have nearly equal numbers of protons and neutrons, making them approximately isoscalar. As a result, this combination provides a convenient baseline for studying nuclear effects.
\begin{align}
    F_2^{eI} &= \frac{5}{18} \left[  u+d +  \bar{u}+\bar{d}  \right]
              +\frac{4}{9} \left[   c + \bar{c} \right]
              + \frac{1}{9} \left[  s + \bar{s} \right] \, .
\label{eq:fiso}             
\end{align}

\fhead{DIS Observations}
We highlight several interesting observations regarding the results presented above.

\begin{itemize}

    \item 
Proton $F_2^{ep}$ measurements are more sensitive to up-type quarks ($u, c$) than down-type quarks ($d, s$) because of the larger electric charge associated with up-type quarks. In part, this is why the up-quark parton distribution function (PDF) of the proton is determined with greater precision than the down-quark PDF.

    \item 
Since gluons ($g$) carry no electric charge, the Deep Inelastic Scattering (DIS) process is insensitive to the gluon parton distribution function (PDF) at leading order. Consequently, determining the gluon PDF requires combining higher-order DIS predictions with data from other physical processes.

    \item 
The isoscalar structure function $F_2^{eI}$ is sensitive solely to the sum of the up and down PDFs. While isoscalar nuclei facilitate the determination of the $(u+d)$ sum, attempting to invert these relations to extract individual $u$ and $d$ distributions is mathematically singular, as the distinction between the two becomes arbitrary in this limit.

\item 
Since a free neutron target is not available, we need alternate methods to infer the PDF of the neutron. For example, the BONUS experiment used a deuterium ($pn$) target and tagged the spectator proton. This allowed the electron to be identified as scattering from the ``loosely bound'' neutron, providing a close approximation to a free-neutron measurement while substantially reducing nuclear effects.

\end{itemize}

\subsection{Charged Current (CC) DIS}

Neutral-current (NC) DIS measurements provide some of the most precise constraints on PDFs~\cite{Morfin:2021ujm}.
However, because the electromagnetic interaction couples to the quark electric charge, these measurements determine only charge-weighted sums of the quark distributions. To isolate the individual quark flavors, one must combine NC DIS with complementary experimental processes that have different flavor sensitivities.

The charged-current (CC) deep inelastic scattering (DIS) process is particularly valuable because it provides sensitivity to four distinct linear combinations of quark parton distribution functions (PDFs).

However, CC DIS presents two principal challenges. 
First, because the interaction is mediated by the massive $W^\pm$ boson (rather than the photon in neutral-current DIS), the cross section is substantially smaller than for the corresponding neutral-current (NC) process. 
Second, because this process involves a neutrino in either the initial or final state, the measurements typically use high-density, heavy nuclear targets to obtain sufficient event rates. Consequently, the measured cross sections are subject to nuclear effects, and reliable extraction of nucleon structure requires corresponding nuclear corrections.

We can broadly classify CC DIS processes into two categories with the neutrino in either the initial or final state:
$\nu N \to eX$, or $eN \to \nu X$.
We will examine the neutrino-nucleon ($\nu N$) case first.

\fhead{Neutrino Charged Current (CC)  DIS}
Neutrino-nucleon deep inelastic scattering (DIS)  
\mbox{$(\nu N \to \ell X)$} proceeds via the exchange of a charged $W$ boson and provides critical insights into  CC DIS structure functions. Experiments typically utilize high-intensity neutrino beams directed at massive targets—such as iron or lead—to compensate for the extremely small neutrino cross-section.

The CHORUS (CERN Hybrid Oscillation Research Apparatus, CERN-WA95) experiment operated at CERN from 1994 to 1997. The detector used a lead/scintillating-fiber calorimeter to measure neutrino interactions~\cite{CHORUS:2005cpn}.

The NuTeV (Neutrinos at the Tevatron) experiment was conducted at Fermilab during the 1996–1997 fixed-target run. They used a 700-ton iron-scintillator detector (originally from the CCFR experiment) to achieve good statistics. 
In addition, the NuTeV experiment could select either neutrinos or antineutrinos for the beam, allowing these structure functions to be determined separately~\cite{NuTeV:2001dfo,NuTeV:2005wsg,NuTeV:2007uwm}.

\fhead{Neutrino DIS Structure Functions}
Specifically, the neutrino-nucleon CC DIS process can measure these four structure functions:
\begin{align}
    F_2^{\nu p} = 2x       &\left[ d + s + \bar{u}+ \bar{c} \right] \\
    F_2^{\bar{\nu} p} = 2x &\left[ u + c + \bar{d}+ \bar{s} \right] \\
    F_3^{\nu p} = 2 &\left[ d + s - \bar{u}- \bar{c} \right] \\
    F_3^{\bar{\nu} p} = 2 &\left[ u + c - \bar{d}- \bar{s} \right] \quad .
\end{align}
Note that these expressions are only at leading order, and the CKM quark mixing matrix has been neglected, as well as the $\{b,t\}$ quarks.
The structure functions  $F_2$ are parity-conserving, and $F_3$ are parity-violating.
As before, the neutron structure functions can be obtained from those of the proton by interchanging the up- and down-quark distributions.

\fhead{Nuclear Corrections}
Since neutrino scattering data are obtained on heavy nuclear targets (e.g., iron or lead), their use in proton PDF analyses requires accounting for nuclear effects to relate the measured cross sections to those of free protons, as illustrated in Fig.~\ref{fig:emc}. 
This introduces an additional theoretical uncertainty and has, in part, motivated extensive studies of nuclear parton distribution functions (PDFs)~\cite{Paukkunen:2013grz,Paukkunen:2010hb,Arleo:2025oos}

\fhead{Electron CC DIS}
It is also possible to study the inverse process, $eN \to \nu X$. These measurements were performed at the HERA $ep$ collider, and will also be possible to study at the upcoming EIC. 
This measurement is more challenging because the outgoing neutrino remains unobserved; consequently, the hadronic remnants, denoted as $X$, must be precisely measured~\cite{AbdulKhalek:2021gbh,Arratia:2020azl}.

\subsection{DIS Dimuon Production}\label{sec:dimuon}

\begin{figure}[tb]
  \begin{center}
    \includegraphics[width=0.45\textwidth]{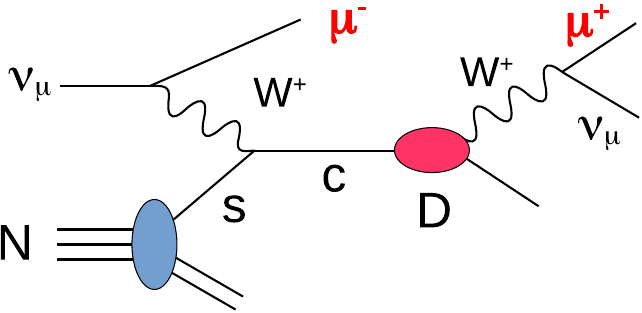}
  \end{center}
  \caption{
  In charged-current (CC) neutrino--nucleon deep inelastic scattering (DIS), the incoming neutrino exchanges a $W^+$ boson with a strange quark, producing a charm quark and a primary muon $\mu^-$. The charm quark subsequently hadronizes into a charmed meson (e.g., a $D$ meson), which can decay semi-leptonically via a $W^+$ boson to produce a second muon $\mu^+$. The resulting experimental signature is a pair of isolated, oppositely charged muons.
  }
  \label{fig:dimuon}
\end{figure}

Taken together, neutral-current and charged-current DIS measurements constrain five independent linear combinations of the PDFs. This is sufficient to determine the up- and down-quark sectors, while additional processes are needed to further separate the strange quark, heavier flavors, and the gluon.

\fhead{Strange PDF}
The next lightest quark flavor is the strange quark. Its PDF is difficult to determine because the strange quark has the same electric charge and weak couplings as the down quark, while its distribution is much smaller. As a result, inclusive measurements are dominated by the down-quark contribution, and dedicated processes are required to isolate the strange-quark PDF.

\fhead{Dimuons}
Dimuon events from neutrino-induced charged-current
charm production can provide strong constraints on the
strange sea. Their signature in a detector is a pair of
oppositely charged muons and a hadronic shower. The
second muon is produced in the semileptonic decay of the
charmed particle.
The partonic process proceeds via the reaction  chain: 
\begin{align}
    \nu_\mu + s \to \mu^- + c  \to \mu^- \mu^+ X \quad ,
    \label{eq:dimuon}
\end{align}
as shown in Figure~\ref{fig:dimuon}.
In this process, a muon neutrino ($\nu_\mu$) emits a $W^+$~boson, which subsequently scatters off a strange quark~($s$) to produce a charm quark~($c$). The resulting charm quark undergoes hadronization into a $D$~meson, which decays into a muon in approximately 10\% of occurrences. Consequently, the experimental signature of this process is a pair of isolated, oppositely charged muons detected within the apparatus.

This process can be repeated for an anti-neutrino. 
Here, the incoming $\bar{\nu}_\mu$ produces a $\mu^+$ and 
a $W^-$-boson, which interacts with an anti-strange quark, producing an anti-charm quark which can decay via a $W^-$-boson, producing a $\mu^-$ secondary muon. 
 In this case, the primary muon will be positively charged, while the secondary muon (typically of lower energy) will be negatively charged.
Consequently, by selecting either a neutrino or an anti-neutrino beam, the experiment can independently probe the strange and anti-strange quark distributions, respectively.

\fhead{Backgrounds}
A potential background arises from charged-current interactions involving a down quark, which is converted into an up quark that subsequently undergoes semileptonic decay. However, in the NuTeV kinematic regime, the muon produced from the decay of the relatively light up quark is typically low in energy and remains embedded within the associated hadronic shower. In contrast, charm-quark production yields a much heavier charmed hadron ($D$), whose semileptonic decay is more likely to produce an energetic, isolated muon that can be clearly distinguished from the hadronic shower. This difference provides an effective experimental signature for identifying charm production and, consequently, constraining the strange-quark PDF.

\fhead{NuTeV Results}
The dimuon production process in fixed-target neutrino--nucleon deep inelastic scattering (DIS), discussed above, provides a direct constraint on the strange quark PDF. These measurements indicate that, for \mbox{$x \, {\gtrsim}\, 0.1$}, the strange quark distribution is approximately one-half the magnitude of the corresponding $\bar{u}$ and $\bar{d}$ distributions~\cite{NuTeV:2001dfo,CCFR:1994ikl}.

Since the $\bar{u}$, $\bar{d}$, and $s$ quarks are all produced primarily through gluon splitting, the naive expectation in the limit of massless quarks is that their distributions should be comparable. The larger mass of the strange quark suggests that the strange sea should be suppressed relative to the light-quark sea. 

While this expectation is broadly consistent with fixed-target neutrino measurements, it does not provide the complete picture. As we will discuss in the context of $W/Z$ boson production at the LHC, recent measurements have revealed a more complex pattern for the strange quark distribution.

\subsection{Drell-Yan}
\begin{figure}[tb]
  \begin{center}
    \includegraphics[width=0.40\textwidth]{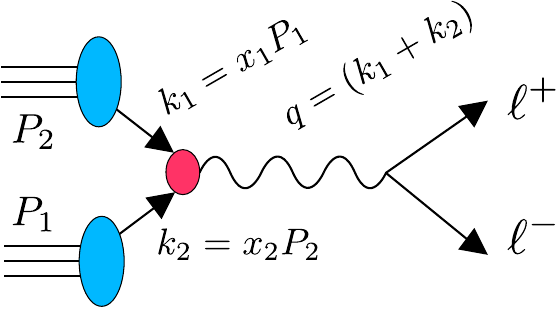}
  \end{center}
  \caption{
    In the Drell--Yan process, the incoming hadrons $P_1$ and $P_2$ each emit a parton carrying momentum fractions $x_1$ and $x_2$, respectively. The quark and anti-quark then annihilate to produce an intermediate electroweak boson ($\gamma^*$, $W^\pm$, or $Z$) with four-momentum $q$, which subsequently decays into a pair of charged leptons, $\ell^+\ell^-$.
    }
\label{fig:dy}
\end{figure}
The Drell--Yan process, illustrated in Figure~\ref{fig:dy}, is a hard-scattering process in hadron--hadron collisions in which a quark from one hadron annihilates with an anti-quark from the other, producing an intermediate electroweak boson (a virtual photon, $W^\pm$, or $Z$). The boson subsequently decays into a lepton--antilepton pair~\cite{Drell:1970wh}.

\fhead{DY Discoveries}
The Drell--Yan (DY) process has been a cornerstone of experimental particle physics, contributing to several landmark discoveries, including: 
the 1974 discovery of the  J/Psi (charm) meson, 
the 1977 discovery of the Upsilon (bottom) meson,
and the 1983 discovery of the $W$ and $Z$ bosons. 

\fhead{DY Cross Section}
At leading order (LO), the cross section for the process is:
\begin{align}
    \frac{d^2 \sigma}{dx_1 \, dx_2} &=
    \sum_{q, \bar{q}} \ 
    \left\{
    q(x_1) \, \bar{q}(x_2) + 
    q(x_2) \, \bar{q}(x_1) 
    \right\}
    \, \widehat{\sigma} \, .
\end{align}
The Drell-Yan process provides valuable insights into the distribution functions of quarks and antiquarks.

This process has been studied in a variety of collision systems, including proton--antiproton collisions at Fermilab, nucleus--nucleus collisions at RHIC, and both proton--proton and nuclear collisions at the LHC.

\fhead{DY Kinematics}
An important consideration for the DY kinematics is that the partonic center-of-mass frame is generally boosted with respect to the hadronic center-of-mass frame because the colliding partons carry unequal momentum fractions of their parent hadrons.

For example, we can define the Feynman scaling variable $x_F\,{=}(x_1{-}x_2)$, which, at leading order, is proportional to the longitudinal momentum of the produced boson in the hadronic center-of-mass frame. Thus, $x_F$ quantifies the longitudinal boost of the partonic system.

At leading order (LO),  rather than using the momentum fractions $x_1$ and $x_2$, it is often more convenient to parameterize the kinematics in terms of the variables $y$ and $\tau$, where $y=(\nicefrac{1}{2})\ln[x_1/x_2]$ denotes the rapidity of the produced boson and
$\tau =x_1 x_2 = Q^2/s$ is related to its invariant mass $Q^2=q^2$, with $s=(P_1+P_2)^2$ being the invariant energy of the hadronic system.

In addition to the boost between the partonic and hadronic center-of-mass (CMS) frames, the laboratory frame need not coincide with the hadronic CMS frame. In proton--lead collisions at the CERN LHC, the proton and lead beams have different nucleon-level energies, so the hadronic CMS is boosted relative to the laboratory frame. This results in a rapidity shift between the two frames that is determined by the ratio of the beam energies: $\delta y = (1/2)\ln[E_1/E_2]$.

\fhead{\boldmath$\bar{d}/\bar{u}$ Ratio}
Fixed-target DY experiments can provide unique information on the 
ratio of the anti-down to anti-up quark distributions. 

\begin{figure}[tb]
  \begin{center}
    \includegraphics[width=0.49\textwidth]{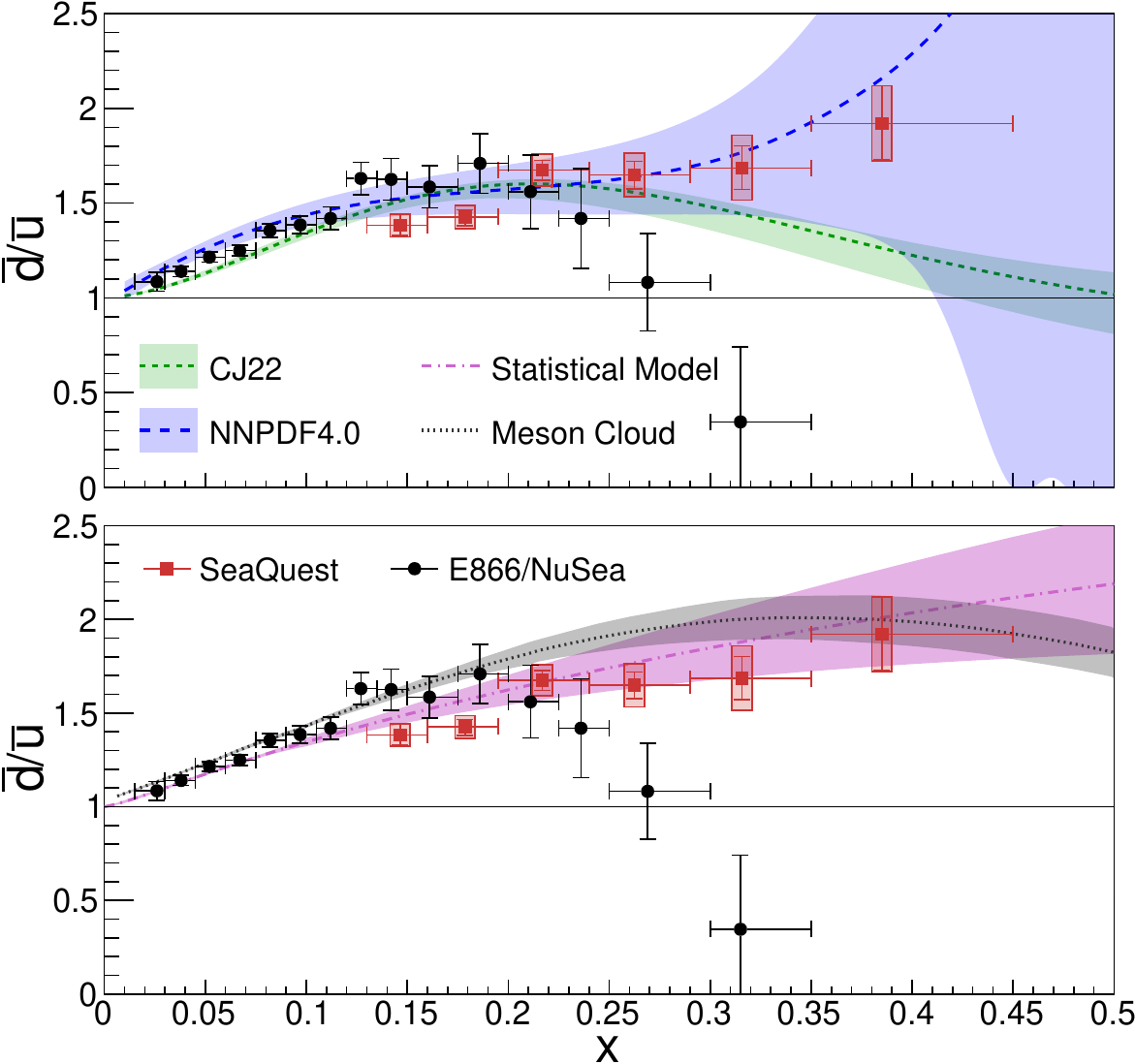}
  \end{center}
  \caption{
  The SeaQuest/E906 experiment provides a new measurement of the $\bar{d}/\bar{u}$ flavor asymmetry in the nucleon sea, which can now be compared against previous results from the NuSea/E866 and selected predictions.
  Figure from Ref.~\cite{FNALE906SeaQuest:2025kjo}
  }
  \label{fig:SeaQuest}
\end{figure}

For example, the Fermilab E906/SeaQuest collaboration measured the Drell-Yan process using a 120 GeV proton beam incident on liquid hydrogen and liquid deuterium targets, and the results are displayed in Figure~\ref{fig:SeaQuest}~\cite{SeaQuest:2021zxb}.

Because these types of measurement uniquely determines the $\bar{d}/\bar{u}$ ratio, it is standard practice in global PDF analyses to parameterize the combinations  $\{\bar{u}{+}\bar{d},  \bar{d}/\bar{u}\}$ rather than the individual $\{\bar{u},\bar{d}\}$ anti-quarks.

In a fixed-target experiment, a hadron beam ($P_1$) impinges on a stationary target ($P_2)$, and the detector typically samples the forward region ($y>0$) in the beam direction. 
As a result, the dominant events satisfy $x_1 \gg x_2$, with the beam providing large-$x$ ($x_1$) partons and the target providing small-$x$ ($x_2$) anti-partons.

For the case of a proton beam on a hadronic target, the Drell--Yan cross sections reduce to:
\begin{align}
    \sigma^{pp} &\propto 
    \frac{4}{9} u(x_1) \, \bar{u}(x_2) +
    \frac{1}{9} d(x_1) \, \bar{d}(x_2)
    \quad , 
    \\
    \sigma^{pn} &\propto 
    \frac{4}{9} u(x_1) \, \bar{d}(x_2) +
    \frac{1}{9} d(x_1) \, \bar{u}(x_2)
    \quad .
    \label{eq:dysig}
\end{align}
Here, we have assumed that the anti-quarks are negligible in the large $x_1$ region.
For the neutron, we have assumed isospin symmetry to swap \mbox{$u\leftrightarrow d$} and \mbox{$\bar{u}\leftrightarrow \bar{d}$}.

If we now construct the ratio of proton-deuteron to proton-proton scattering, we obtain:
\begin{align}
    \frac{\sigma^{pd}}{2 \sigma^{pp}}
    &\simeq
    \frac{1}{2}\, 
    \left(
    1+\frac{\bar{d}_2}{\bar{u}_1}
    \right) \quad . 
\end{align}
For simplicity, we approximate the deuteron PDFs by the sum of the proton and neutron PDFs. While this approximation is adequate for the present illustration, nuclear corrections to the deuteron have been studied extensively and are reviewed in Refs~\cite{Li:2023yda,Alekhin:2022tip}.

\fhead{\boldmath$W/Z$ Production}
The Drell-Yan process provides one of the primary mechanisms for producing heavy electroweak gauge bosons $W^\pm$ and $Z$ in hadronic collisions. Measurements of these processes have been carried out with high precision at both Fermilab Tevatron and the Large Hadron Collider (LHC), providing stringent tests of the Standard Model.

Proton--anti-proton collisions at the Fermilab Tevatron yielded significant insights into the properties of anti-quarks, enabled by the anti-proton beam.

 The Large Hadron Collider (LHC)  initially operated at a center-of-mass energy of $\sqrt{s}=7$~TeV, and subsequently increased the energy to $\sqrt{s}=13~{\rm TeV}$.
 This enabled the study of protons at a smaller momentum fraction ($x$), where the strange parton distribution function (PDF) is more prominent.

For example, the cross sections for the $W^\pm / Z$ boson production is proportional to:
\begin{align}
    \sigma(W^+) \propto u \bar{d} + u \bar{s} + c \bar{d} + c \bar{s}  \quad , \nonumber \\
    \sigma(W^-) \propto \bar{u} d + \bar{u} s + \bar{c} d + \bar{c} s   \quad ,  \\
    \sigma(Z  ) \propto \bar{u} u + \bar{d} d + \bar{s} s + \bar{c} c   \quad . \nonumber
    \label{eq:wzprod}        
\end{align}
We observe that the $W$ cross section is linear in $s(x)$ while $Z$ is quadratic in $s(x)$; 
thus, the ratio is sensitive to the strange PDF.

\fhead{LHC Strange PDF Determination}
The \mbox{ATLAS} experiment 
measured the $W^\pm /Z$ boson production cross sections, 
and used the ratio to constrain the strange quark PDFs~\cite{ATLAS:2016nqi}.
The \mbox{CMS} experiment 
studied the associated  $W+c$ production cross section to constrain the strange quark PDFs~\cite{CMS:2013wql}.
These measurements indicated that at small-$x$ \mbox{($x \approx 0.02$)}, the strange quark sea was comparable to the light anti-quark sea, with 
\mbox{$s(x) \approx \bar{u}(x) \approx \bar{d}(x)$}.
A subsequent analysis found no significant tension among the LHC data sets and provided further support for an unsuppressed strange-quark distribution in the proton~\cite{Cooper-Sarkar:2018ufj}.

This result challenged the conventional expectation obtained by $\nu N$-DIS measurements that the larger mass of the strange quark would lead to a suppressed strange-quark distribution relative to the light-quark sea. 
However, this observation may not be entirely unexpected, since the LHC probes much higher energy scales, where the strange-quark mass becomes less relevant and can often be neglected.

\begin{figure}[!tb]
    \centering
    \includegraphics[width=0.45\textwidth]{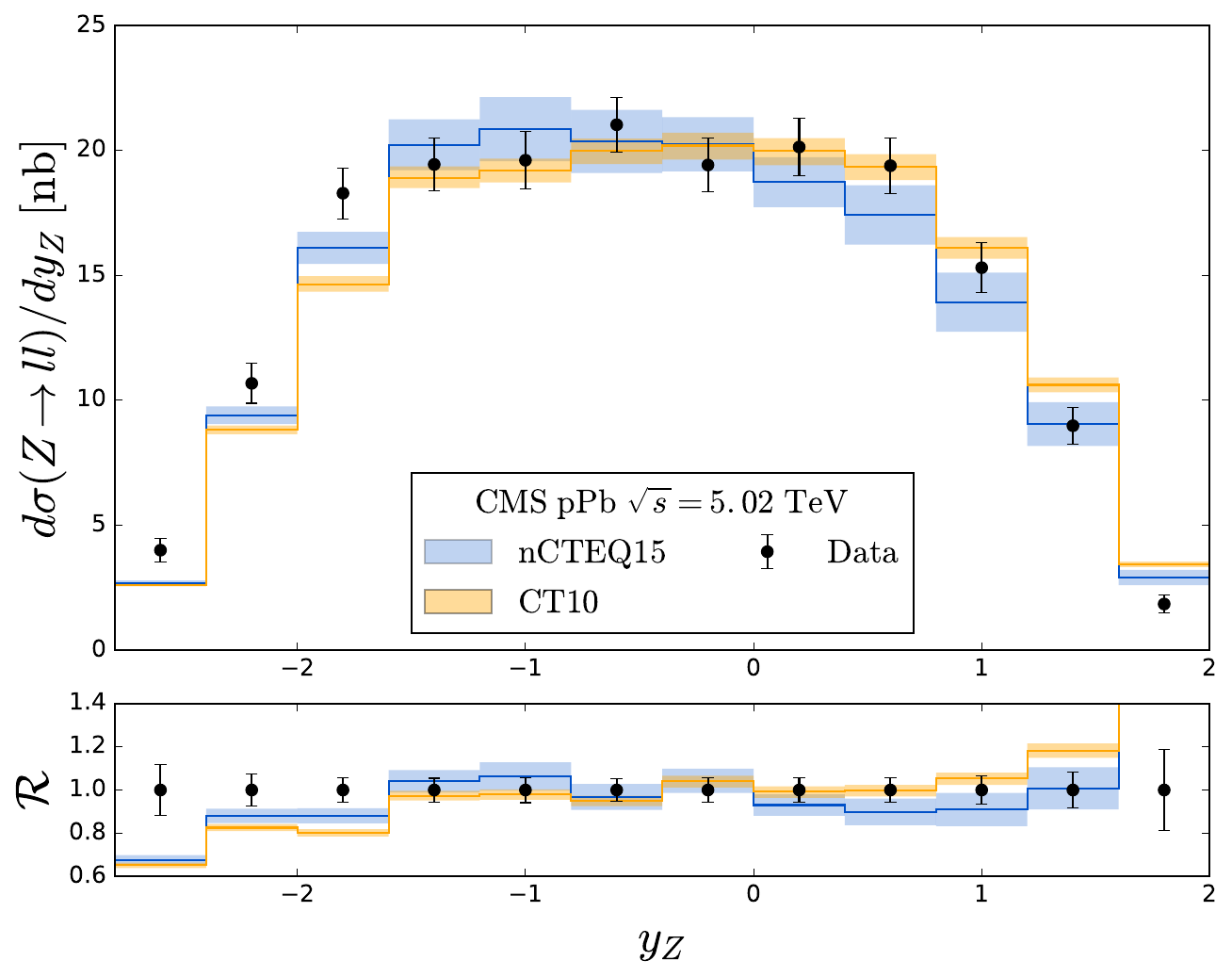}
    \caption{The cross section for $Z$~production in $pPb$ collisions at the CERN LHC as measured by the CMS collaboration with \mbox{$\sqrt{s}= 5.02$~TeV}.
    For $p$Pb, the rapidity shift between the CMS and LAB frame is 
    \mbox{$y_{CM}= y_{LAB}-0.465$}.
    Events at large $y_{CM}$ correspond to large proton $x_1$, and 
    events at small $y_{CM}$ correspond to large lead~$x_2$.
    Figure from Ref.~\cite{Kusina:2016fxy}.    
    }
    \label{fig:cmsWZ}
\end{figure}

\fhead{Nuclear \boldmath$W/Z$ Production}%
Since the $\nu N$-DIS measurements were performed on heavy nuclear targets, whereas the LHC measurements were made using proton--proton collisions, it is natural to ask whether nuclear effects contribute to the observed difference between the extracted strange-quark distributions.

The LHC has also measured $W/Z$ boson production in proton--lead collisions, providing a direct opportunity to compare the strange quark distribution in free protons and heavy nuclei. 
Figure~\ref{fig:cmsWZ} shows the cross section for $ Z$ Production in $pPb$ collisions at the LHC versus rapidity $y_Z$, computed with the nCTEQ15 nPDFs (blue). For comparison, the results are also shown with the CT10 proton PDF which contains no nuclear modification factors~\cite{Kusina:2016fxy}.  

These analyses found no significant suppression of the strange quark PDF in either the proton or the lead nucleus, indicating that nuclear effects alone cannot explain the differences between the fixed-target neutrino and LHC measurements~\cite{Kusina:2016fxy,Helenius:2021tof}.

Recent work~\cite{Helenius:2026uuz} has extended the calculations of $\nu N$ dimuon production to NNLO, significantly reducing scale uncertainties at large $x$. At small $x$, the NNLO corrections become negative, improving the compatibility between the dimuon and LHC data relative to NLO analyses.

\fhead{Strange PDF Recap}
The emerging picture of the strange quark PDF is therefore more nuanced than previously envisioned.
 At larger values of $x$ ($x\gtrsim 0.1$), the strange quark distribution is suppressed by approximately 50\% relative to the $\bar{u}$ and $\bar{d}$ distributions, whereas at smaller $x$ ($x\sim 0.02$) it is comparable in magnitude to the light anti-quark sea.

\subsection{Jets }

\begin{figure}[tb]
  \begin{center}
    \includegraphics[width=0.30\textwidth]{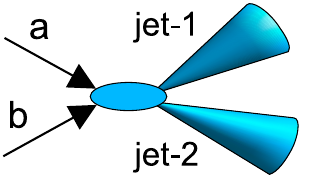}
  \end{center}
  \caption{
    Schematic illustration of two-jet production. The incoming partons $a$ and $b$, which may be quarks, anti-quarks, or gluons, undergo a hard scattering. The outgoing partons subsequently hadronize into collimated sprays of particles that are reconstructed as jets and are approximately contained within jet cones.
  }
  \label{fig:jet}
\end{figure}

The experimental data discussed thus far primarily constrain the $u$, $d$, and $s$ quark PDFs. Equally important are the gluons, which carry roughly half of the momentum of the proton (or nucleus). We therefore now consider several experimental processes that are particularly sensitive to the gluon PDF.

\begin{figure}[tb]
  \begin{center}
    \includegraphics[width=0.49\textwidth]{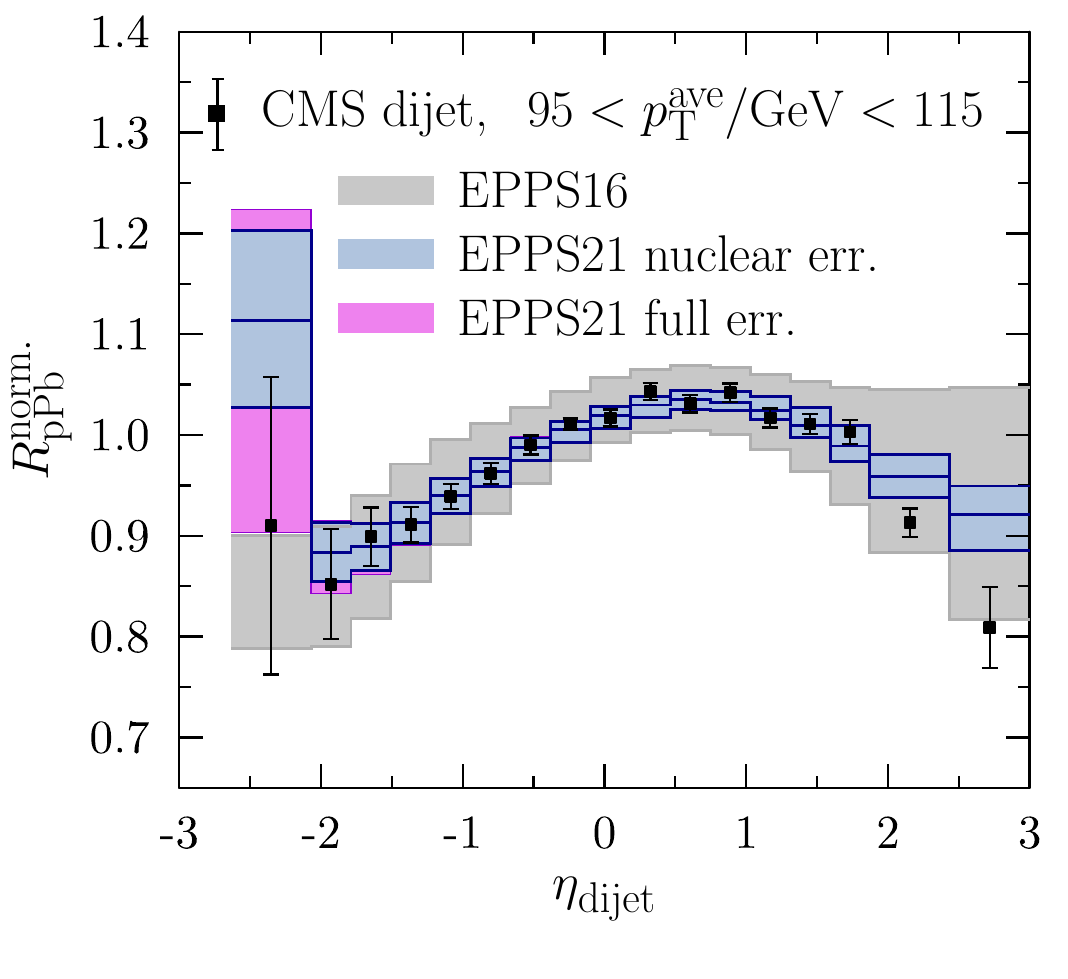}
  \end{center}
  \caption{
  The nuclear modification double  ratio for 
  CMS dijet data~\cite{CMS:2018jpl} compared with the EPPS21 analysis 
  for an intermediate $p_T^{\rm ave}$ region.
  Figure from~Ref.~\cite{Eskola:2021nhw}.
    }
  \label{fig:jetEPPS}
\end{figure}
\begin{figure}[tb]
  \begin{center}
    \includegraphics[width=0.49\textwidth]{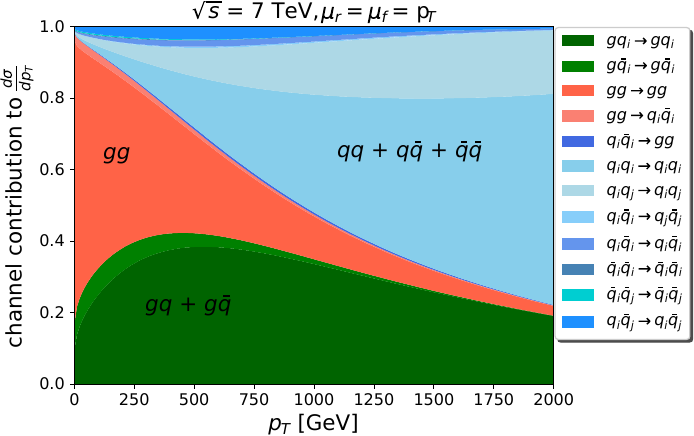}
  \end{center}
  \caption{
    We present the fractional contributions of the leading-order partonic subprocesses to jet production as a function of the jet transverse momentum, $p_T$, for 7~TeV $pp$ collisions at the  CERN LHC. At low $p_T$, the gluon--gluon ($gg$) channel (red) dominates, while the quark--quark ($qq$) contribution (blue) becomes increasingly important at higher $p_T$, but the quark--gluon ($qg$) contribution (green) is still significant. 
    Here, $q$ denotes both quarks and anti-quarks.
    Figure from Ref.~\cite{Niehues2024}.
    }
  \label{fig:jetFrac}
\end{figure}

\fhead{Jet Production}
Jet production arises from the hard scattering of two incoming partons, producing two energetic outgoing partons. These partons then fragment and hadronize, producing collimated sprays of particles that experiments reconstruct as jets.
This process is illustrated schematically in Figure~\ref {fig:jet} 
for the case of incoming partons $a$ and $b$ producing a two jet final state.

Experimentally, one can measure either a single inclusive jet, or a pair of jets (di-jets). At higher orders in perturbative QCD, additional hard partons may be radiated, giving rise to events containing three or more jets.
Figure~\ref{fig:jetEPPS} compares theoretical predictions using the EPPS nPDFs with CMS dijet data from $pPb$ collisions as a function of the jet pseudorapidity $\eta_{\rm dijet}$.

\fhead{Jet Definition}
In its simplest description, a jet is a collimated spray of hadrons produced by the fragmentation and hadronization of a high-energy quark or gluon. Experimentally, jets are reconstructed by clustering particles that are close in the detector's angular coordinates.
A commonly used measure of angular separation is the jet radius, 
$R^2= \eta^2+\phi^2$ 
where $\eta=-\ln[\tan(\theta/2)]$ is the pseudorapidity and $\phi$ is the azimuthal angle.
Particles separated by less than a characteristic radius $R$ are grouped into a single jet.
For small-mass particles, the pseudorapidity $\eta$ is approximately equal to the true rapidity $y$, and it conveniently depends only on the polar angle $\theta$.

Alternatively, jets can be reconstructed using sequential clustering algorithms such as $k_T$, Cambridge/Aachen, or anti-$k_T$. These methods adapt naturally to the event topology and provide a more reliable jet definition, especially in events with multiple nearby jets~\cite{Larkoski:2024uoc}.

\fhead{Relative Contributions}
At leading order, jet production receives contributions from three classes of partonic subprocesses: quark--quark ($qq$), quark--gluon ($qg$), and gluon--gluon ($gg$) scattering, where the quark channel includes both quarks and antiquarks.

The relative importance of these subprocesses depends strongly on the measurement kinematics and reflects the underlying parton densities.
This is  illustrated in Figure~\ref{fig:jetFrac} for the  LHC $pp$ processes~\cite{Niehues2024}.

At small $x$ and low momentum scales, the large gluon density makes the $gg$ channel dominant, with the $qg$ channel providing the next-largest contribution. As the characteristic momentum scale and $x$ increase, the gluon density falls relative to the quark densities, making the $qg$ and eventually the $qq$ channels increasingly important. In the large-$x$ region, where the proton is dominated by its valence $u$ and $d$ quarks, jet production is governed primarily by quark--quark ($qq$) scattering.

\subsection{Single Inclusive Hadron (SIH) Production}

\begin{figure}[tb]
  \begin{center}
    \includegraphics[width=0.35\textwidth]{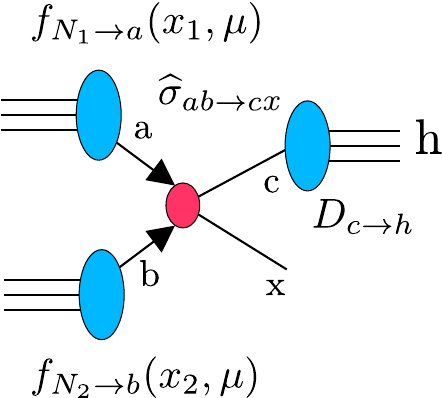}
  \end{center}
  \caption{
    Schematic illustration of Single Inclusive Hadron (SIH) production. The incoming hadrons each emit a parton, $a$ and $b$, which undergo a hard scattering to produce an outgoing parton, $c$. The parton $c$ then fragments into the observed hadron, $h$, through the fragmentation function $D_{c\to h}$. The incoming partons may be any combination of gluons, quarks, and anti-quarks.
    }
  \label{fig:sihDiagram}
\end{figure}
\begin{figure}[tb]
  \begin{center}
    \includegraphics[width=0.49\textwidth]{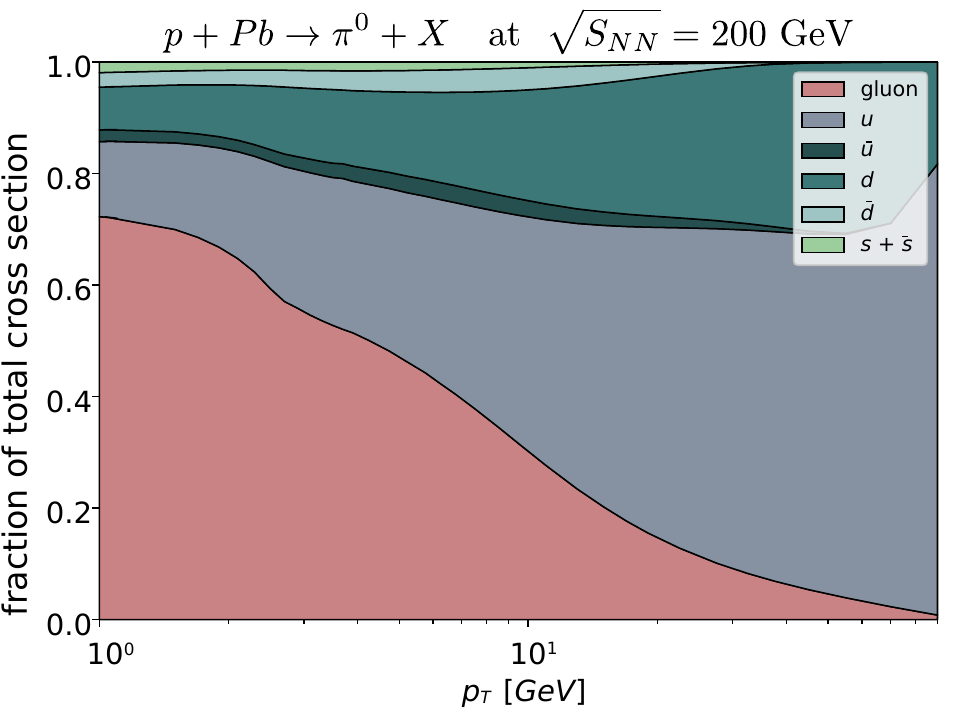}
  \end{center}
  \caption{
We display the fractional contributions of the individual lead-nucleus parton distribution functions, $f_i^{\mathrm{Pb}}(x,Q)$, to the total \mbox{$p\,\mathrm{Pb}\rightarrow\pi^0\,X$} cross section. For the displayed RHIC energies \mbox{$(\sqrt{s_{NN}}=200~\mathrm{GeV})$}, the gluon PDF provides the largest contribution in the low $p_T$ region. At the higher LHC energies (not shown), the gluon fraction increases further because the process probes smaller values of $x$, where the gluon distribution becomes increasingly dominant.
Figure from Ref.~\cite{Duwentaster:2021ioo}.
    }
  \label{fig:sihPlot}
\end{figure}

Next, we consider Single Inclusive Hadron (SIH) production, which includes the production of pions, kaons, and other identified hadrons in hadronic collisions as observed at RHIC (PHENIX, STAR) and LHC (ALICE). 

\fhead{SIH Process}
The generic factorized expression for the SIH cross section is:
\begin{align}
    \sigma_{N_1 N_2} = f_a^{N_1} \otimes f_b^{N_1} \otimes \widehat{\sigma}_{ab\to c} \otimes D_{c\to h} \quad ,
\end{align}
where, the incoming hadrons (or nuclei) $h_1$ and $h_2$ each supply a parton, $a$ and $b$, which undergo a hard scattering to produce an outgoing parton~$c$. Parton~$c$ subsequently fragments into the observed hadron $h$ as described by the fragmentation function $D_c^h$, with the remaining particles contributing to the unobserved hadronic final state.
Figure~\ref{fig:sihDiagram} illustrates the basic process. 

\fhead{Fractional Contributions}
Figure~\ref{fig:sihPlot} shows the fractional partonic contributions to neutral pion production in $p-\mathrm{Pb}$ collisions at RHIC energies. The gluon-initiated processes dominate at low transverse momentum $p_T$, while the contribution from quark-initiated processes becomes increasingly important as $p_T$  increases. This pattern also holds for the LHC processes. 

Consequently, single inclusive hadron production provides a powerful constraint on the gluon parton distribution function (PDF), particularly in the low- and intermediate-$p_T$ regions where gluon-initiated subprocesses dominate.

\fhead{Fragmenetation Function}
The single inclusive hadron production introduces an additional nonperturbative quantity: the fragmentation function, $D_c^h$, which encodes the probability that parton $c$ hadronizes into the observed hadron $h$.

Fragmentation functions (FF) play a role analogous to that of Parton Distribution Functions (PDFs). While PDFs encode the nonperturbative structure of the incoming hadrons, fragmentation functions describe the nonperturbative hadronization of the outgoing partons into the observed hadrons. Like PDFs, they satisfy QCD factorization theorems, evolve with the factorization scale $\mu$ through perturbative evolution equations, and obey well-established sum rules.

As with the various PDF sets available in the literature, a common phenomenological approach is to compare predictions obtained with different fragmentation function sets in order to assess the associated theoretical uncertainties.

While we will not expand on the fragmentation details here, please refer to Ref.~\cite{Duwentaster:2021ioo} for further information.

\subsection{Quarkonium \& Open Heavy Flavor Production}
\begin{figure}[tb]
  \begin{center}
    \includegraphics[width=0.40\textwidth]{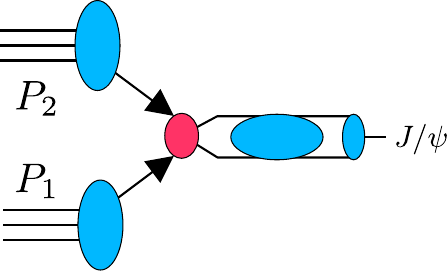}
  \end{center}
  \caption{
  A schematic representation of quarkonia production for the production of the $J/\psi$ meson. 
  The inital virtual photon $\gamma^*$ produces a $c \bar{c}$ pair and
  can come from an incident lepton or nucleus.
    }
  \label{fig:qkonia}
\end{figure}

The production of a quarkonium and open heavy flavors begins with a hard scattering between partons $\{a,b\}$ from the incoming hadrons $\{A, B\}$, producing a heavy quark--anti-quark pair. The subsequent nonperturbative evolution into the observed final state, $\mathcal{Q}$, is encoded in the \mbox{$d\widehat{\sigma}(ab\to {\cal Q})$} factor.
This can be represented by:
\begin{align}
    d\sigma(AB\to {\cal Q}X) 
    &=
    f_a^A \otimes f_b^B \otimes {\cal O}(ab\to {\cal Q}) 
\end{align}
Figure~\ref{fig:qkonia} illustrates an example production of a $J/\psi$ meson via gluon exchange. 
The virtual photon $\gamma^*$ produces a $c\bar{c}$ pair, and this can come from an initial hadron or lepton. 
For example, LHC measurements from  ALICE, ATLAS, CMS, and LHCb were analyzed in recent global nPDF analyses~\cite{nCTEQ:2026ewr}. 

\fhead{Crystal Ball Function}
Because the nonperturbative hadronization of a heavy quark--antiquark pair into a bound quarkonium state cannot yet be derived from first principles, phenomenological studies typically employ data-driven methods to determine the nonperturbative \mbox{${\cal O}(ab\to {\cal Q})$} operator.
A widely used phenomenological parameterization is the Crystal Ball function, which accurately describes the transverse-momentum ($p_T$) spectrum by combining a Gaussian core with a power-law tail. This parameterization typically involves four or five free parameters determined from proton data and then applied to nuclear targets, thereby providing a reliable description of the observed experimental spectra~\cite{Kom:2011bd,Kusina:2020dki,Kusina:2017gkz,
Duwentaster:2021ioo,Duwentaster:2022kpv}.

\begin{figure*}[!tbp]
    \centering
    \includegraphics[width=0.85\linewidth]{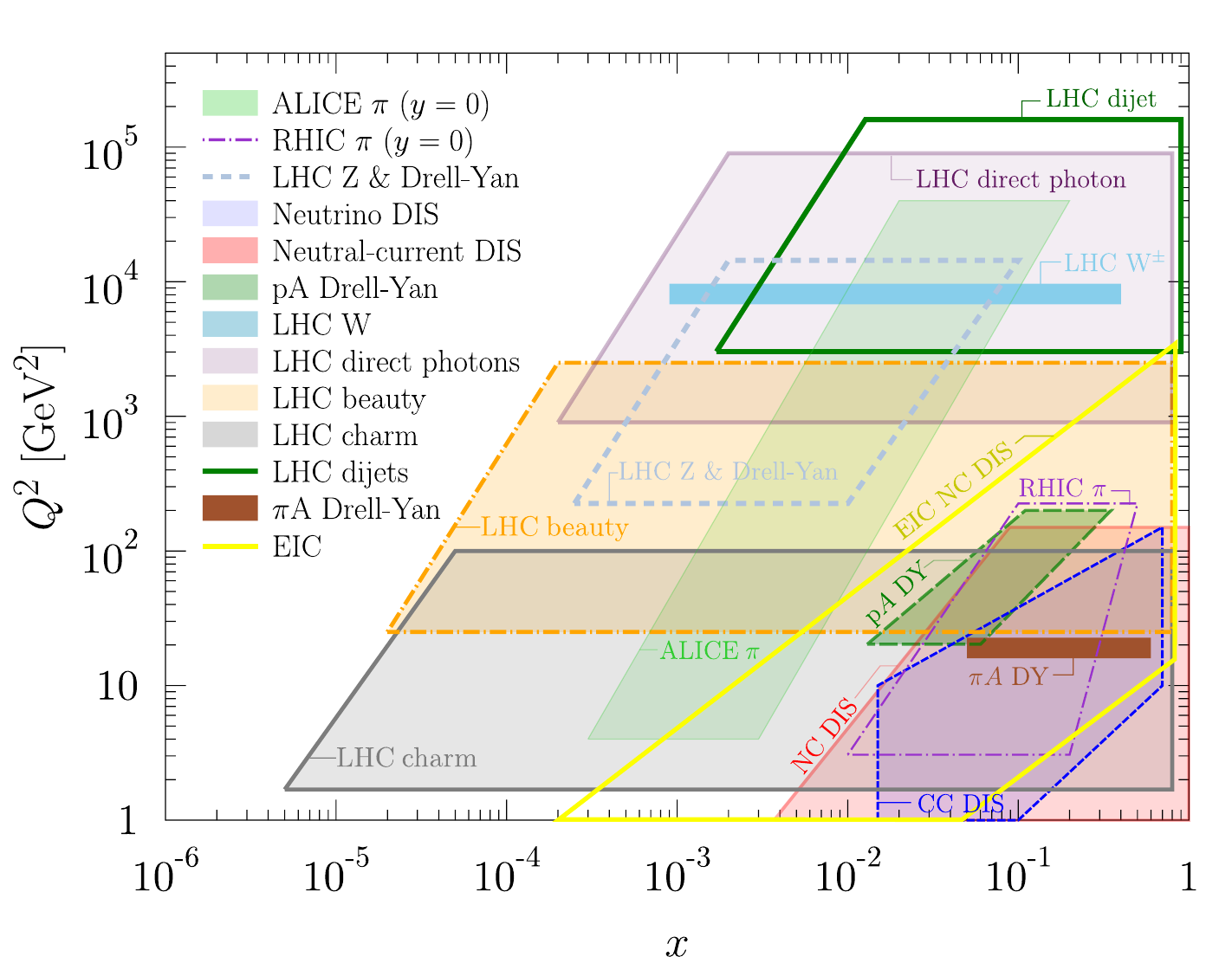}
    \caption{
    The selection of datasets used in modern nPDF analyses. 
    Collectively, these datasets provide strong constraints over a broad kinematic range.
    Figure adapted from  Ref.~\cite{Klasen:2023uqj}.
    }
    \label{fig:xqPlane}
\end{figure*}

\fhead{Recap}
Measurements of quarkonium states such as $J/\psi$, $\Upsilon(1S)$, and $\Upsilon(2S)$, together with open heavy-flavor production (e.g., $D^0$ mesons), at RHIC and the LHC provide valuable probes of the gluon content of the proton and nuclei. Because these processes are dominated by gluon-initiated hard scatterings, the resulting data sets provide strong constraints on the gluon PDF.
In particular, LHC data provide important constraints on PDFs at very small $x$, as illustrated in Figure~\ref{fig:xqPlane}.

\section{Selected results from Nuclear Global Fits}
Following our discussion of the theoretical foundations of PDF global analyses and the experimental input data, we now turn to selected results.
As emphasized throughout this review, accurately determining the individual parton distribution functions (PDFs) across the full kinematic range requires a broad and diverse set of complementary experimental measurements. Each dataset provides constraints in different regions of phase space, and their combination is essential for obtaining a reliable and comprehensive determination of the PDFs.

\subsection{Kinematic Span of the Data}

\fhead{\boldmath$xQ$ Kinematic Map}
Figure~\ref{fig:xqPlane} (taken from Ref.~\cite{Klasen:2023uqj}) shows the datasets included in a modern nuclear PDF global analysis, mapped onto the corresponding ${x,Q^2}$ kinematic plane. The complementary kinematic coverage of these measurements, together with their differing sensitivities to specific parton flavors, is essential for constraining the individual quark and gluon distributions over a broad range of momentum fractions and energy scales. A comprehensive global analysis that combines the full range of available data therefore provides the most stringent and robust constraints on nuclear PDFs across the widest possible kinematic region.

\begin{figure*}[!tbp]
    \centering
    \includegraphics[width=0.30\linewidth]{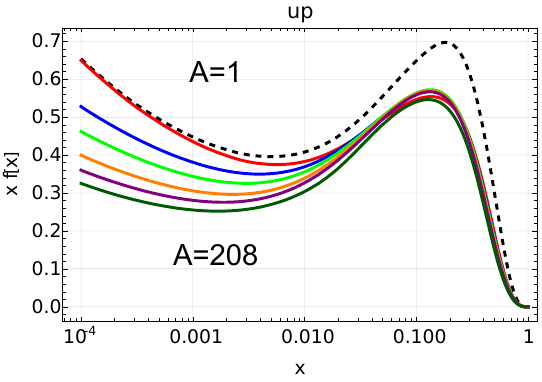}
    \includegraphics[width=0.30\linewidth]{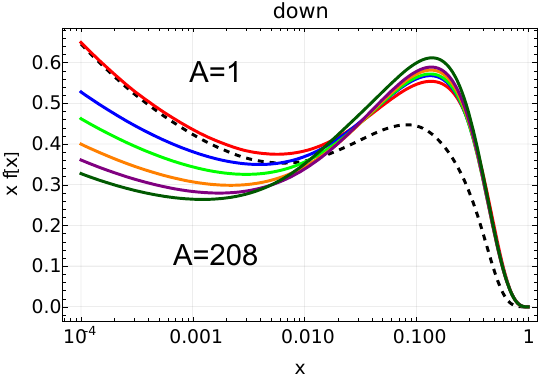}
    \includegraphics[width=0.30\linewidth]{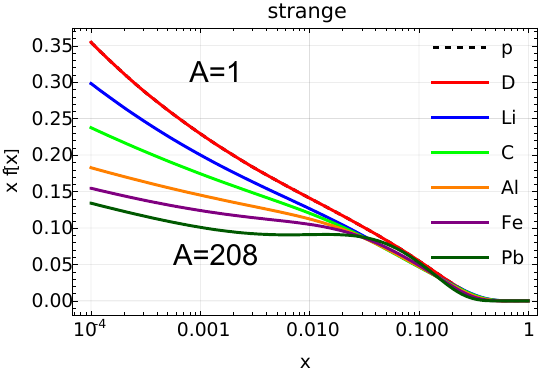}
    \includegraphics[width=0.30\linewidth]{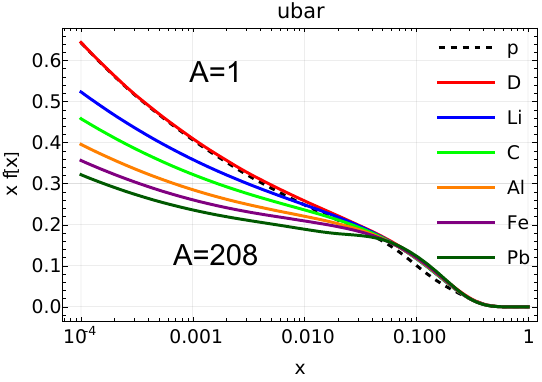}
    \includegraphics[width=0.30\linewidth]{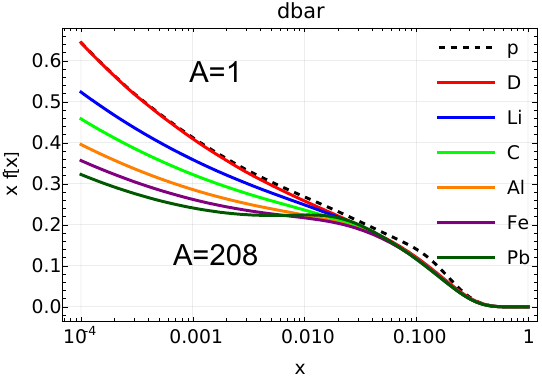}
    \includegraphics[width=0.30\linewidth]{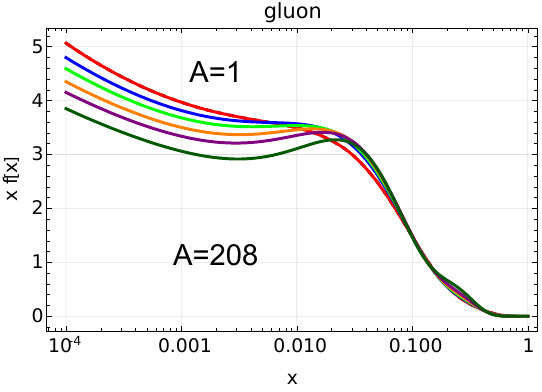}
    \caption{ 
    The nCTEQ26 PDFs~\cite{nCTEQ:2026ewr} are displayed as a function of $x$ at \mbox{$Q = 2$}~GeV for a selection of nuclei. The variation in nuclear mass number $A$ is evident when comparing the curves, and the nuclear PDFs are approximately isoscalar, except for the proton (represented by the black dotted line).
    }
    \label{fig:pdfEVL}
\end{figure*}
\subsection{Sample Distributions}

\fhead{Sample nPDFs}
In Figure~\ref{fig:pdfEVL}, we present the nuclear PDFs for the nCTEQ26 set. The variation with nuclear mass number A is clearly evident when comparing the individual nuclear curves.

For the valence PDFs, we observe the characteristic peak at intermediate momentum fractions $(x {\sim} 0.2)$. In contrast, the gluon and sea-quark distributions \mbox{$\{\bar{u}, \bar{d},s\}$} rise monotonically as $x$ decreases and do not exhibit a comparable peak.

As the nuclear mass number, $A$, increases, the PDFs at small $x$ are systematically suppressed, while a modest enhancement develops in the intermediate-$x$ region. This behavior reflects the constraints imposed by the momentum sum rule, which requires that momentum suppressed at small $x$ be redistributed to other regions of $x$.

This plot shows only the central values of the nuclear PDFs. A complete PDF determination also requires reliable estimates of the associated uncertainties, which are crucial for precision tests of the Standard Model and for maximizing the sensitivity of searches for new physics beyond it.

\begin{figure}[tb]
  \begin{center}
    \includegraphics[width=0.45\textwidth]{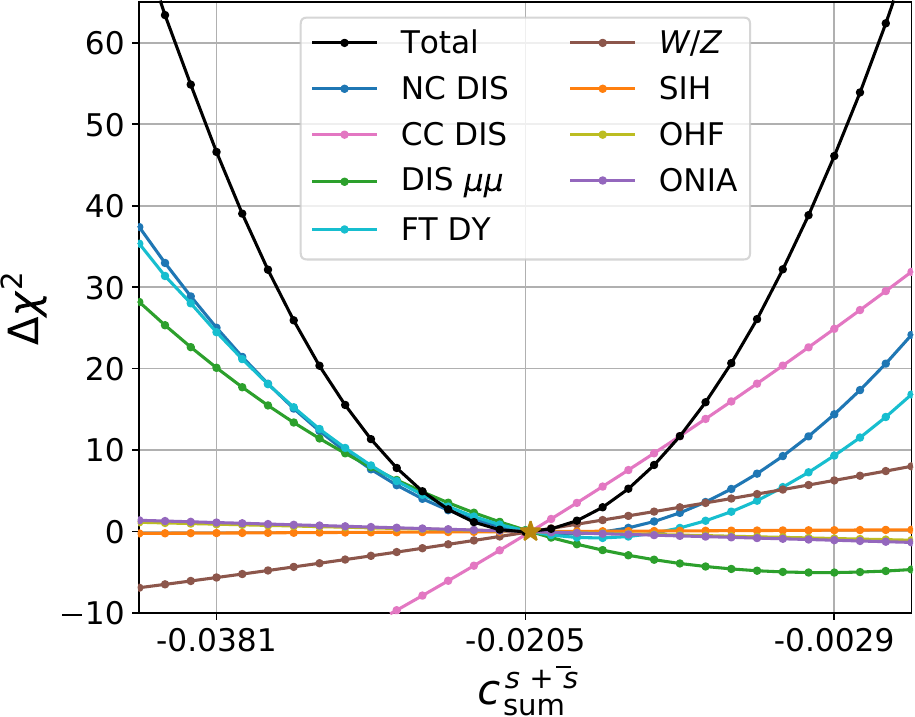}
  \end{center}
  \caption{
    The variation of $\chi^2$ as a function of the  $\{c_{\rm sum}^{s{+}\bar{s}}\}$ parameter with all other parameters fixed. The black curve represents the total $\chi^2$, while the colored curves illustrate the contributions from individual datasets, highlighting that the final minimum is a compromise solution.
  Figure from Ref.~\cite{nCTEQ:2026ewr}.
  }
  \label{fig:scanPlot}
\end{figure}
\subsection{nPDF Uncertainties}

In addition to determining the optimal nPDFs that best describe the available experimental data, we also seek to quantify their uncertainties. This uncertainty assessment is essential for understanding the range of PDFs consistent with the data and for propagating these uncertainties to predictions of physical observables.

There are two general approaches to determining PDF uncertainties.
The Hessian approach characterizes the $\chi^2$ surface near its global minimum. By examining the curvature of the $\chi^2$ function with respect to the fit parameters, one constructs the Hessian matrix, which is then used to determine the PDF uncertainty eigenvectors and quantify the uncertainties associated with the fitted PDFs~\cite{Pumplin:2001ct}.

The Monte Carlo approach generates an ensemble of PDF replicas that sample the range of distributions allowed by the experimental data. 
These PDF replicas are constructed by varying the input data according to their uncertainties and performing independent fits for each data replica.  The resulting ensemble of PDFs allows for flexible computation of PDF uncertainties~\cite{Ball:2008by,DelDebbio:2004xtd}.

In the limit of linear error propagation, the Hessian and Monte Carlo approaches are equivalent, and PDF error sets can be transformed between these two representations. However, when nonlinear effects or non-Gaussian uncertainties become important, the Monte Carlo approach provides a more flexible framework for characterizing the full uncertainty distribution~\cite{Watt:2012tq,Hou:2016sho,Carrazza:2015aoa}.

More recently fully Bayesian approaches based on Markov Chain Monte Carlo have been shown to account for non-Gaussian and also multi-modal cases~\cite{Risse:2025qlo,Derakhshanian:2026zkx}.

We first describe the procedure for determining PDF uncertainties using the Hessian approach, in which we systematically vary the input PDF parameters. We will then turn to the Monte Carlo approach and discuss how it provides an alternative framework for quantifying these uncertainties.

\fhead{Parameter Scans}
Figure~\ref{fig:scanPlot} shows the parameter scan for a sample strange quark parameter while keeping all other parameters fixed.  The black curve shows the combined $\chi^2$ value, and the colored curves show contributions from separate data sets to this total~$\chi^2$.
The global $\chi^2$ minimum is determined by the combined influence of all experimental data sets. In practice, the best-fit parameter value is typically a compromise, with some measurements pulling the fit toward larger values and others toward smaller values.

\fhead{PDF Uncertainties \& Tolerance Criteria}
Although the parameter scans above are valuable for illustrating the impact of individual constraints on a given parameter, they neglect correlations with the remaining fit parameters.  
An accurate mapping of the  $\chi^2$ hypersurface therefore requires a complete refit, in which all other parameters are reoptimized at every point in parameter space before extracting the PDF uncertainties.

As the fit parameters are displaced from their best-fit values, the global $\chi^2$ is allowed to increase up to a prescribed tolerance, \mbox{($T \ge \Delta\chi^2$)}. This tolerance defines the range of acceptable PDF variations that remain consistent with the experimental data.

A critical aspect of PDF uncertainty determination is the choice of the tolerance parameter, ($T$), which defines the range of parameter variations considered statistically acceptable. Establishing an appropriate value requires a detailed assessment of the experimental constraints, including the consistency and tensions among the individual data sets incorporated in the global fit.

No universally accepted procedure exists for this task, since each global PDF analysis incorporates a different combination of experimental data, theoretical assumptions, and fitting strategies. Consequently, the criteria for determining tolerance must be established on a case-by-case basis.
\cite{Eskola:2021nhw,AbdulKhalek:2022fyi,Derakhshanian:2026zkx,nCTEQ:2026ewr}

\begin{figure}[tbh]
    \centering
    \includegraphics[width=0.45\textwidth]{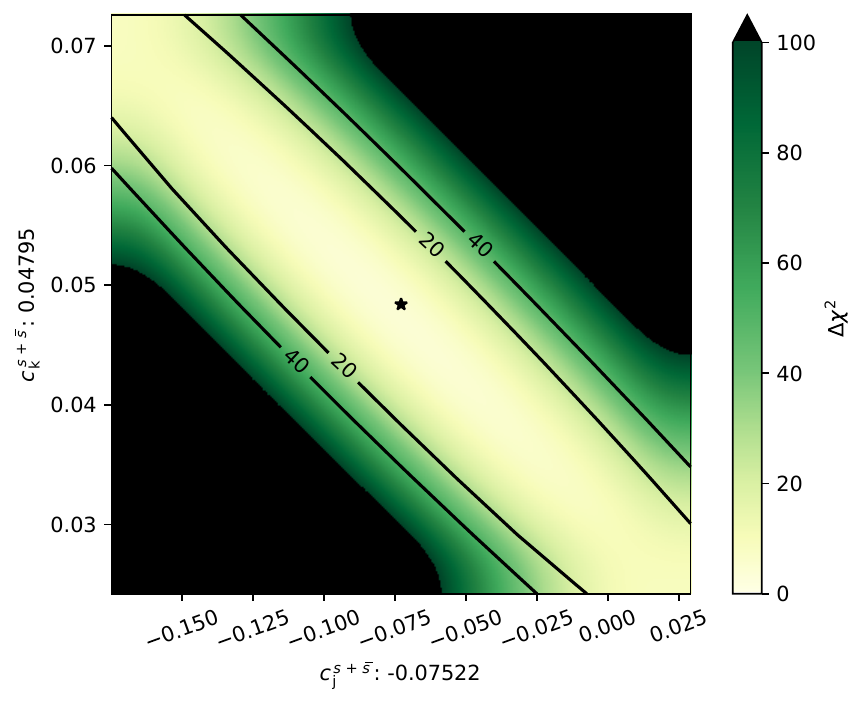}
    \caption{
    The $\chi^2$ surface for the two sample parameters $\{c_j,c_k\}$ is shown to illustrate their correlation. The star at the center denotes the optimal parameter values, while the contours are labeled with their corresponding $\chi^2$ values.
    }
    \label{fig:2dplot}
\end{figure}

\fhead{nPDF Uncertainties}
Using the techniques illustrated in Fig.~\ref{fig:scanPlot}, we can determine the uncertainties of the parameters $\{c_i\}$ that define the PDFs at the initial scale, $\mu_0$. However, propagating these uncertainties to physical observables requires more than knowledge of the individual parameter uncertainties, because the fit parameters are often strongly correlated. Accurately estimating the uncertainty of an observable therefore requires accounting for these correlations.

\fhead{Hessian Basis}
Figure~\ref{fig:2dplot} shows a representative example of these parameter correlations, suggesting that a more natural basis is provided by the eigenvectors of the Hessian matrix. In this basis, the parameter correlations are removed, allowing the uncertainties to be treated independently along each eigenvector direction.

Hessian matrix is: 
\begin{align}
    H_{ij} &= \frac{1}{2} \, 
    \left(
    \frac{\partial^2 \chi^2}{\partial c_i \partial c_j}
    \right) \quad . 
    \label{eq:hess}
\end{align}
Assuming the  $\chi^2$ surface can be approximated by a quadratic form in the vicinity of its minimum, then 
\begin{align}
    \chi^2 &\simeq \chi_0^2 + \sum_{i,j} \, H_{ij} \, \delta c_i \, \delta c_j
    \quad ,
    \label{eq:chiHess}
\end{align}
where $\delta c_i$ represents the deviation of $c_i$ from the minimum.

We can transform from the original fit parameters $\{c_i\}$ to a new basis $\{z_i\}$ defined by the orthonormal eigenvectors of the Hessian. 
In this basis, the parameter directions are uncorrelated and normalized, greatly simplifying the reliable propagation of PDF uncertainties.

\fhead{Hessian Eigenvalues}
In addition to the strong correlations among the fit parameters, the parameter directions exhibit a wide range of sensitivities. This behavior is reflected in the eigenvalues of the Hessian matrix, which can span more than ten orders of magnitude. 

Furthermore, the quadratic approximation to the $\chi^2$ surface is not equally valid in all directions. In particular, it begins to break down along directions associated with the smallest eigenvalues, where the $\chi^2$ profile often becomes noticeably asymmetric and deviates from the simple quadratic form assumed in \eq{chiHess}. 
However, these deviations are only partially captured by the Hessian error approach.

\fhead{PDF Error Sets}
Given the Hessian eigenvector basis $\{z_i\}$ for an $N$-parameter fit, we vary each eigenvector coordinate $z_i$ independently in both the positive and negative directions until the prescribed tolerance, $T$, is reached. This procedure generates a pair of error PDFs, $\{f(z_i^{+}),f(z_i^{-})\}$, for each eigenvector direction. Repeating the procedure for all $N$ eigenvectors yields $2N$ error PDFs, together with the central PDF, providing the complete Hessian error set for uncertainty propagation.

With this set of $2N{+}1$ error PDFs, we can determine the PDF uncertainty of any observable $X$ to be:
\begin{align}
    \Delta X &= \sqrt{\sum_{i=1}^{N}  
    \left(
    \frac{X_i^+ - X_i^-}{2}
    \right)^2
    }  %
    \quad ,
    \label{eq:errorX}
\end{align}
The factor of $2$ in the denominator converts the difference between the positive and negative Hessian predictions, \mbox{$(X_i^{+}-X_i^{-})$}, into a half-width that represents the variation along a single eigenvector direction. This prescription is specific to Hessian PDF sets, where the error PDFs are generated in $\pm$ pairs. 

\fhead{Monte Carlo error PDFs}
An alternative approach is the Monte Carlo, or replica, method, which represents PDF uncertainties through an ensemble of equally probable PDF sets. Each replica is consistent with the experimental uncertainties, and the resulting ensemble samples the underlying probability distribution of the PDFs. PDF uncertainties for any observable are then obtained by evaluating the observable with each replica and computing the corresponding statistical spread.

Several methods are available for constructing Monte Carlo replicas.
For example, in the NNPDF approach,~\cite{AbdulKhalek:2022fyi} artificial data replicas are generated by fluctuating the experimental measurements according to their uncertainties and correlations. A separate fit is then performed to each replica dataset, producing an ensemble of PDF sets.

Alternatively, when the initial PDFs are described by a parameterized functional form, 
 replicas can be generated by sampling the fitted parameters, $(c_i)$, according to their covariance matrix.  

In all cases, the resulting ensemble samples the range of PDFs consistent with the available input information and provides a basis for quantifying their uncertainties.
The uncertainties are determined directly from the distribution of the resulting replicas. This approach naturally accommodates non-Gaussian features and nonlinear behavior, without relying on the linear approximation inherent in the Hessian method~\cite{Hou:2016sho, Watt:2012tq,Carrazza:2015aoa}.

As these  Monte Carlo PDF sets do not consist of paired error PDFs,  each replica is treated as an independent realization, and the corresponding deviation is measured relative to the average prediction, $\langle X \rangle$,
such that the uncertainty is: 
\begin{align}
    \Delta X &= \sqrt{
    \frac{1}{N-1} \, 
    \sum_{i=1}^{N}  
    \left( {X_i - \langle X \rangle } \right)^2
    }  %
    \quad .
    \label{eq:errorXMC}
\end{align}
Monte Carlo PDF sets typically contain between 100 and 1000 error PDFs, and the factor \mbox{$1/(N-1)$} accounts for the corresponding variation in the number of replicas.

\begin{figure*}[!tbhp]
    \centering
    \includegraphics[width=0.99\linewidth]{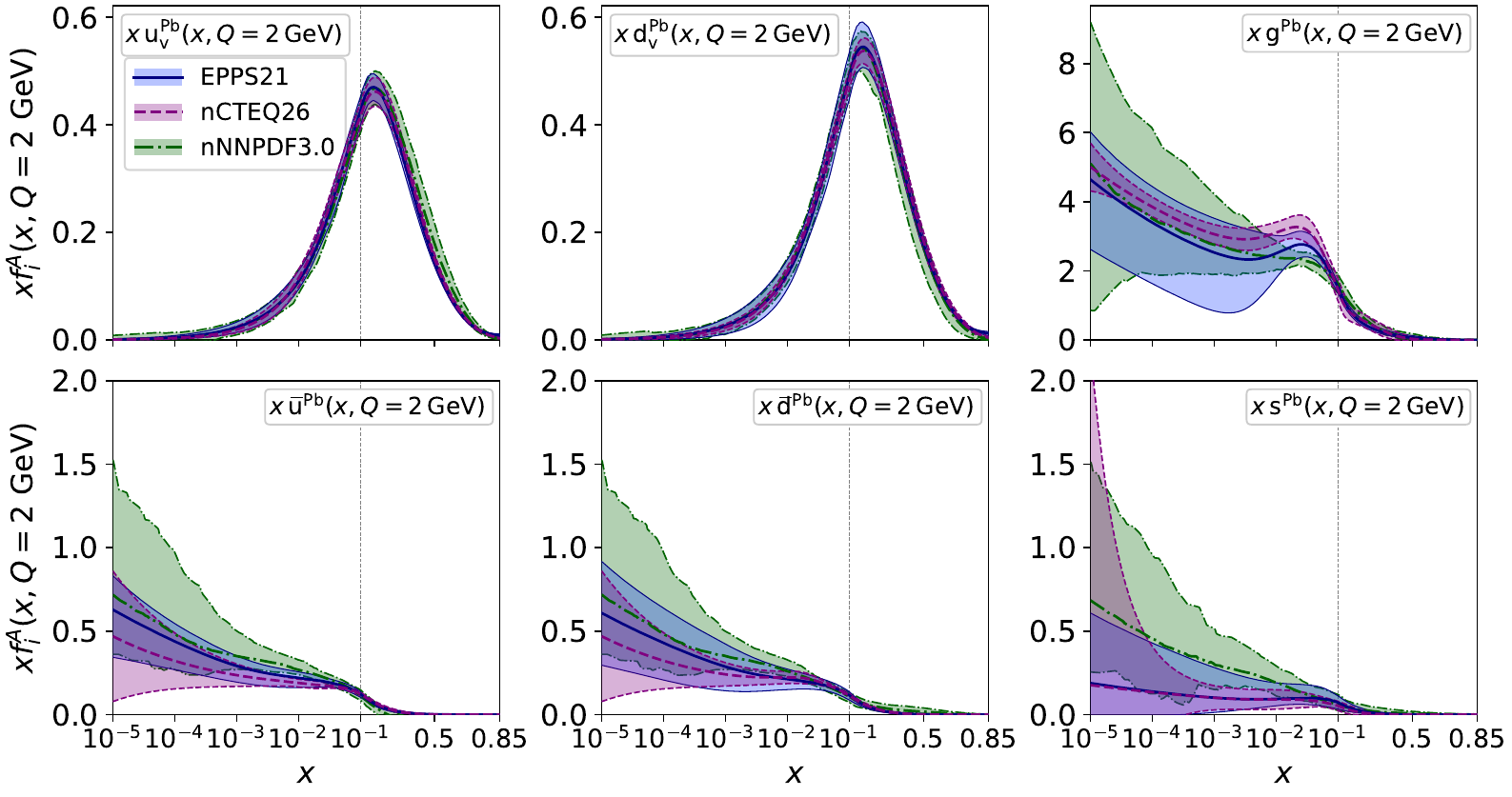}
    \caption{
    We display the nPDFs for lead (${}^{208}Pb$) for selected PDFs as a function of the momentum fraction $x$. The $x$-axis is a combined log-linear scale. 
    The PDFs are
    EPPS21~\cite{Eskola:2021nhw}, 
    nNNPDF3.0~\cite{AbdulKhalek:2022fyi}, and 
    nCTEQ26~\cite{nCTEQ:2026ewr}.
    The shaded regions display the 90\% confidence level (CL) uncertainty bands.
    Figure taken from Ref.~\cite{nCTEQ:2026ewr}.
    }
    \label{fig:pdfCompare}
\end{figure*}
\begin{figure*}[!tbhp] 
    \centering
    \includegraphics[width=0.99\linewidth]{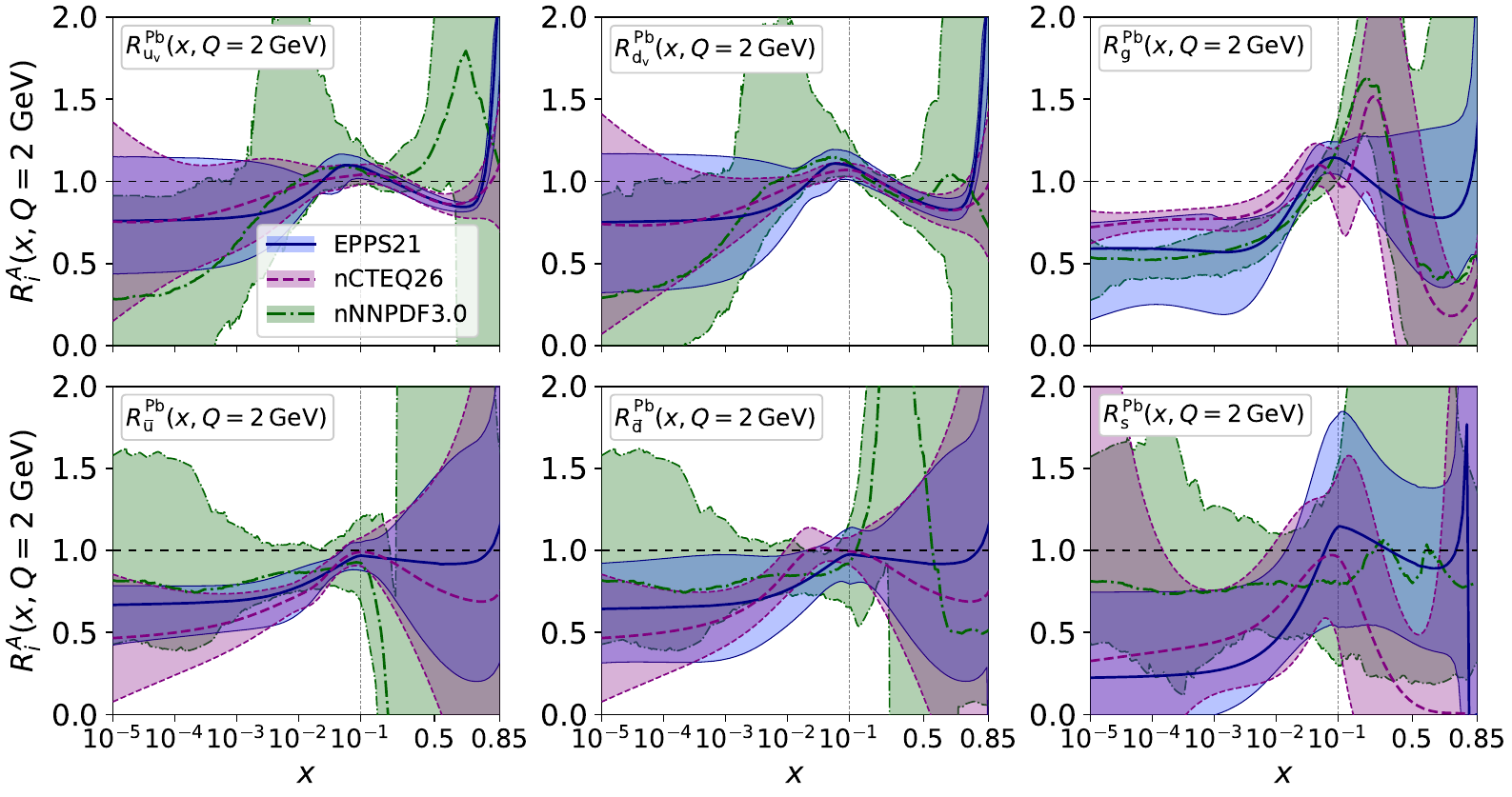}
    \caption{We show the nuclear modification ratios for selected PDFs as a function of the momentum fraction $x$.
    The PDFs are
    EPPS21~\cite{Eskola:2021nhw},
    nCTEQ26~\cite{nCTEQ:2026ewr}, and 
    nNNPDF3.0~\cite{AbdulKhalek:2022fyi}. 
    The shaded regions display the 90\% confidence level (CL) uncertainty bands. 
    Figure taken from Ref.~\cite{nCTEQ:2026ewr}.
    }
    \label{fig:pdfCompareRatio}
\end{figure*}
\subsection{Sample Comparisons}

\fhead{Selected nPDFs for Comparison}
Having established the methodology for quantifying PDF uncertainties, we now examine several modern nuclear PDF sets and compare their key features and uncertainties.

Figure~\ref{fig:pdfCompare} shows selected flavor PDFs  as a function of momentum fraction $x$ for a lead nucleus (${}^{208}Pb$) at $Q=2$~GeV. 
The nPDF sets displayed are:
    EPPS21~\cite{Eskola:2021nhw}
    nNNPDF3.0~\cite{AbdulKhalek:2022fyi},
    nCTEQ26~\cite{nCTEQ:2026ewr}. 
For each PDF set, a solid line represents the central value, with the corresponding uncertainty shown as a colored band.

\fhead{nPDF Ratio Comparison}
Similarly, figure~\ref{fig:pdfCompareRatio} shows the nuclear modification factors for a selection of nPDFs, including 
    EPPS21~\cite{Eskola:2021nhw}
    nNNPDF3.0~\cite{AbdulKhalek:2022fyi},
    nCTEQ26~\cite{nCTEQ:2026ewr}. 
    Without nuclear modifications, this ratio would be unity. This plot is comparable to Figure~\ref{fig:emc}.
For each PDF set, a solid line represents the central value, with the corresponding uncertainty shown as a colored band.

\fhead{Proton Baseline Uncertainties}
When comparing Fig.~\ref{fig:pdfCompare},  it is important to account for the uncertainty in the proton baseline and how this is incorporated into the analysis.

\begin{figure*}[tbp]
    \centering
    \includegraphics[width=0.95\linewidth]{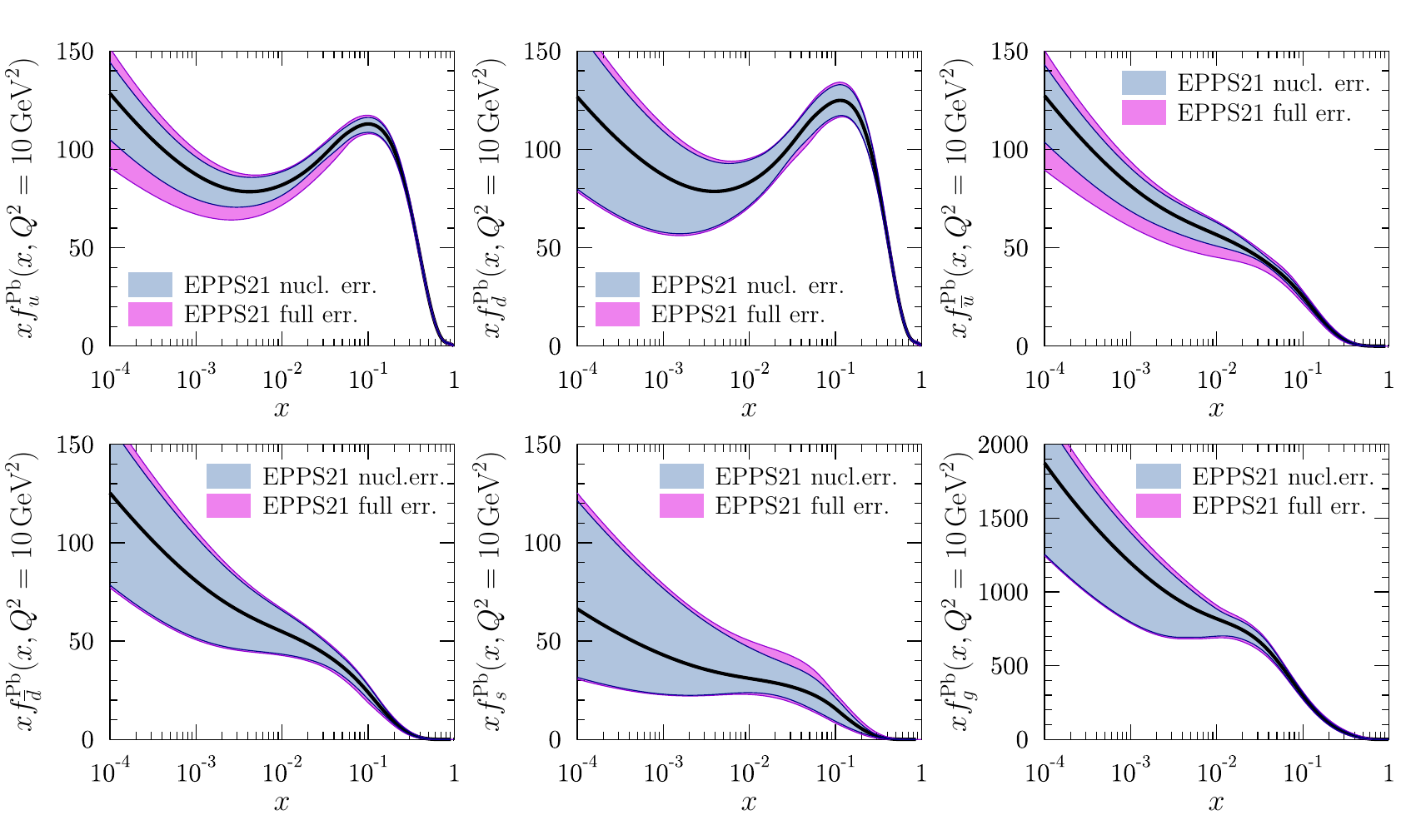}
    \caption{EPPS21 analysis showing  the comparison of the 90\% confidence-level nuclear uncertainty (blue bands) as compared with the full uncertainty (purple) with the nuclear and baseline errors added in quadrature.
    Figure from Ref.~\cite{Eskola:2021nhw}.
    }
    \label{fig:eppsUnc}
\end{figure*}

The EPPS21~\cite{Eskola:2021nhw} analysis fits ratios of nuclear PDFs to the corresponding proton PDFs, using the CT18ANLO set as its proton baseline. EPPS21 propagates proton-baseline uncertainties into the resulting nuclear PDFs.
Figure~\ref{fig:eppsUnc} shows representative results from the EPPS21 analysis, illustrating the contributions to the overall PDF uncertainty from both the nuclear modifications and the underlying proton baseline.

The nNNPDF3.0~\cite{AbdulKhalek:2022fyi} analysis employs a dedicated proton baseline PDF set, whose central values are close to those of NNPDF4.0, and propagates the associated proton PDF uncertainties into the resulting nuclear PDF sets.

The nCTEQ26~\cite{nCTEQ:2026ewr} analysis employs a custom, fixed proton baseline derived from the CJ15 proton PDFs, with minimal nuclear data included to avoid double counting. This baseline provides the $A=1$ boundary condition from which the nuclear PDFs are constructed and fitted for $A>1$. The uncertainty bands reported in nCTEQ26 do not include uncertainties associated with the proton baseline itself.

When interpreting the comparisons shown in Fig.~\ref{fig:pdfCompare}, it is important to consider the differences in the underlying methodologies, input data sets, treatment of correlated uncertainties, and choice of proton baseline. These factors can influence the resulting nuclear PDFs and their associated uncertainty bands.

An EPPS study of W-boson production in proton–lead collisions investigated the impact of proton PDF uncertainties on the extraction of nuclear PDFs. The study found that, at present, the residual dependence on the free-proton PDFs has a relatively small effect on the determination of nuclear modifications. However, this dependence is expected to become increasingly important as experimental data and analysis precision improve in the coming years~\cite{Eskola:2022rlm}.

\fhead{nPDF Comparison}
We find that all the PDF sets are broadly consistent within their respective uncertainties.
This level of agreement is far from trivial, as each analysis employs a different combination of experimental data, theoretical inputs, parameterization strategies, and fitting techniques. For instance, nNNPDF3.0 uses neural-network parameterizations for maximal flexibility in the initial PDFs, EPPS21 parameterizes nuclear modification ratios relative to proton PDFs, and nCTEQ26 directly parameterize the nuclear PDFs.

We now highlight several noteworthy features of these PDF sets, emphasizing both their common characteristics and the distinctive features of each analysis.

\begin{itemize}

\item  
The nuclear modification ratios $R_i^{\rm Pb}(x,Q)$ depend on the proton PDF set used as the denominator baseline, which differs among the PDF sets shown. Consequently, these differences should be taken into account when making direct comparisons between the nuclear modification ratios.

\item 
Across all parton flavors, these PDFs broadly follow the nuclear modification pattern shown in Fig.~\ref{fig:emc}. As $x$ increases, one can identify the familiar shadowing, anti-shadowing, EMC, and Fermi-motion regions. While these characteristic features are evident for most flavors, the enhancement associated with the Fermi-motion region is less pronounced and is not uniformly observed in all distributions.

\item 
For the nuclear modification ratios, $R_i^{\rm Pb}(x,Q)$,  shown in Fig.~\ref{fig:pdfCompareRatio}, the central values exhibit weak flavor-dependent differences, while the associated uncertainties remain sizeable. Consequently, it is not yet possible to establish whether nuclear modifications are universal across parton flavors, or if they exhibit genuine flavor dependence. Substantially reduced uncertainties will be needed to resolve this question.

\item 
We observe that the $u$-valence and $d$-valence quark distributions (Fig.~\ref{fig:pdfCompare}) are generally well constrained at medium to large $x$ values, whereas their anti-quark counterparts, $\bar{u}$ and $\bar{d}$, exhibit comparably larger uncertainties. 
The gluon distribution is also relatively well constrained in the intermediate $x$ region by the experimental processes discussed previously. In contrast, the strange-quark PDF remains comparatively poorly constrained, reflecting the experimental and theoretical challenges described in Sec.~\ref{sec:dimuon}.

\end{itemize}

\fhead{Recap}
The convergence of these independent analyses provides an important validation of the global PDF framework. Their overall agreement, despite differing methodologies and data selections, demonstrates the robustness and stability of the extracted PDFs.

\section{Conclusion and Outlook}

Modern global analyses of proton and nuclear parton distribution functions (PDFs) establish a robust framework for understanding the quark and gluon structure of hadrons, drawing on a wide array of experimental data across diverse physical processes and kinematic regimes. Continued progress in theoretical calculations, computational methods, and experimental precision is essential to refine these distributions and reduce uncertainties. Furthermore, upcoming facilities such as the High-Luminosity Large Hadron Collider (HL-LHC) and the Electron–Ion Collider (EIC) are set to provide transformative insights into QCD dynamics and the structure of nuclear matter.

The EIC, currently under construction at Brookhaven National Laboratory, will combine high luminosity, advanced beam-polarization capabilities, and a broad range of nuclear species to enable a new era of precision studies in QCD. These capabilities will provide unprecedented three-dimensional imaging of hadronic matter, deepen our understanding of the proton’s spin structure, and probe quark and gluon behavior in nuclei across a wide range of kinematic regimes. In particular, the EIC will offer a powerful opportunity to investigate gluon saturation and the emergence of dense gluonic matter, including the possible formation of a Color Glass Condensate (CGC). Together with complementary studies at existing and future facilities, these measurements will help clarify the transition from the partonic structure of individual nucleons to the collective dynamics of strongly interacting matter.

The HL-LHC heavy-ion program represents the next major milestone in relativistic heavy-ion physics at CERN. Building upon the foundational discoveries of Runs 1–3, the HL-LHC phase is designed to transition the field from qualitative exploration to high-precision quantitative characterization of the Quark-Gluon Plasma (QGP) and QCD under extreme energy densities.

The synergy between the EIC and the HL-LHC offers a compelling and complementary approach to advancing our understanding of QCD. By combining insights from lepton–hadron and hadron–hadron collisions, these facilities will provide unprecedented opportunities to constrain parton distribution functions, test QCD across a broad range of kinematic regimes, and investigate the emergence of collective phenomena and dense gluonic matter. Together, the EIC and HL-LHC will usher in a new era of precision QCD, deepen our understanding of the quark and gluon structure of matter, and help shape the next generation of discoveries in high-energy particle and nuclear physics.

\section*{Acknowledgments}

We thank 
\mbox{Michael~Klasen},
\mbox{Emanuele~Nocera},
\mbox{Petja~Paakkinen},
\mbox{Peter Risse},
\mbox{Bjoern~Schenke},
\mbox{Ingo~Schienbein},
\mbox{Raju~Venugopalan},
and
\mbox{Ji-Young~Yu} 
for feedback and valuable discussions.
We are also deeply grateful to our colleagues in the nCTEQ, CTEQ, xFitter, and SURGE collaborations, whose contributions, insights, and work have provided many of the examples presented here.

Some of the material presented here is based on lectures and presentations delivered at various summer schools organized by CTEQ, MCnet, and the Center for Frontiers in Nuclear Science (CFNS). We gratefully acknowledge support from the U.S. Department of Energy (DOE), the National Science Foundation (NSF), the European Union Marie Skłodowska-Curie program, and other sponsors and supporters of these educational programs.
 
Work at the University of Münster has been supported by the BMFTR under contract 05P24PMA. 
A.K. is grateful for the support of National Science Centre Poland under the OPUS grant no. 2023/49/B/ST2/03862.
The work at SMU was supported by 
the U.S.~DoE  Grant No.~DE-SC0010129,
and 
by the  U.S.~DoE, Office of Science, Office of Nuclear Physics, 
within the framework of the Saturated Glue (SURGE) Topical Theory Collaboration.

Statement on the Use of Large Language Models: In accordance with arXiv and the publisher's policies on the use of generative artificial intelligence tools, we disclose that Grammarly was used to proofread the text during the preparation of this manuscript. No AI system is an author of this work, and the authors take full responsibility for its entire content.

\renewenvironment{glossary}{}{}
\def\term#1{\noindent\textbf{\textcolor{blue}{#1}}}
\appendix
\section*{Glossary}

\def\tterm#1{\vspace{6pt}\term{#1:}}

\subsection*{Selected Facilities and Experiments}

\tterm{BNL}   %
(Brookhaven National Laboratory) BNL is a U.S. Department of Energy (DOE) multipurpose research institution located in Upton, New York, on Long Island.
BNL is home to the  ``Relativistic Heavy Ion Collider'' \textbf{(RHIC)} designed to study the properties of nuclear matter by colliding heavy atomic nuclei, such as gold, as well as polarized protons at relativistic energies.
The  Electron-Ion Collider \textbf{(EIC)} is a next-generation accelerator facility currently under construction at BNL. It will collide high-energy electrons with protons and heavier nuclei to provide insight into the quark and gluon structure of matter. The facility is being developed by repurposing and upgrading existing RHIC infrastructure.

\tterm{CERN}  %
(European Organization for Nuclear Research) CERN is an international particle physics laboratory located near Geneva, Switzerland, straddling the French-Swiss border. 
Established in 1954, CERN has hosted a wide range of significant experiments, including the ``European Muon Collaboration'' \textbf{(EMC)} and the ``CERN Hybrid Oscillation Research ApparatUS'' \textbf{(CHORUS)}. 
CERN is also home to the ``Large Hadron Collider'' \textbf{(LHC)}, which began operations in 2008 and collides protons and heavy nuclei at the highest energies currently accessible in laboratory experiments. In 2026, CERN initiated a major upgrade to develop the ``High-Luminosity Large Hadron Collider'' \textbf{(HL-LHC)}, which will substantially increase the machine's collision rate and integrated luminosity.

\tterm{DESY}    %
(Deutsches Elektronen-Synchrotron) DESY, located in Hamburg, Germany, is a leading international center for research in particle physics and accelerator science.
DESY was home to the  ``Hadron-Electron Ring Accelerator'' \textbf{(HERA)} facility, which operated from 1992 to 2007. HERA was the world's first high-energy electron–proton (and positron–proton) collider.

\tterm{Fermilab}   %
 (Fermi National Accelerator Laboratory) Fermilab is a U.S. Department of Energy national laboratory dedicated to high-energy particle physics, located near Batavia, Illinois.
Fermilab's fixed-target physics program began in 1972 and included a broad range of experiments.
This included the  ``Chicago–Columbia–Fermilab–Rochester'' \textbf{(CCFR)} and  ``Neutrinos at the Tevatron'' \textbf{(NuTeV)} experiments, which provided important measurements of neutrino and antineutrino scattering,
and also the \textbf{SeaQuest} experiment, which used the Drell-Yan process to study the antiquark structure of nucleons.
Fermilab also operated the \textbf{Tevatron}, a proton–antiproton collider, from 1983 to 2011.
Today, Fermilab's research program is primarily focused on neutrino physics, alongside a broader program in particle physics and accelerator science.

\tterm{JLab}   %
(Thomas Jefferson National Accelerator Facility) JLab, located in Newport News, Virginia, is a leading U.S. research center for nuclear physics. 
Its primary accelerator, the ``Continuous Electron Beam Accelerator Facility'' (\textbf{CEBAF}), delivers continuous, high-precision electron beams that probe the internal structure of protons, neutrons, and atomic nuclei, providing insights into the quark and gluon structure of matter.

\subsection*{Selected Nuclear Parton Distribution Function Analyses}

\tterm{CTEQ}
The ``Coordinated Theoretical-Experimental Project on QCD,'' \textbf{(CTEQ)} is a multi-institutional collaboration of high-energy physicists studying Quantum Chromodynamics (QCD) and its role in the Standard Model and beyond. 
Within the CTEQ collaboration, several research groups have developed and released a series of proton PDF sets, including \textbf{CT} and \textbf{CJ}, as well as nuclear PDF sets under the \textbf{nCTEQ} program.

\tterm{EPPS}
The EPPS collaboration (Eskola, Paakkinen, Paukkunen, and Salgado) has developed and released a series of nuclear parton distribution function (nPDF) sets to describe the modifications of quark and gluon distributions inside nuclei relative to those in free protons. The \textbf{EPPS21} set updates the earlier \textbf{EPPS16} analysis, incorporating additional experimental data and improved constraints on nuclear PDFs.

\tterm{NNPDF}
``Neural Network Parton Distribution Functions'' \textbf{(NNPDF)} is a particle physics collaboration and machine learning methodology used to extract parton distribution functions (PDFs).
NNPDF uses neural networks as flexible interpolants paired with Monte Carlo sampling to propagate experimental uncertainties into a probability distribution over function space.  
The collaboration has released a series of proton PDF sets, as well as nuclear PDF sets known as \textbf{nNNPDF}, extending this methodology to describe the partonic structure of nuclei.

\clearpage
\begin{widetext}
\section*{See Also}
The following chapters provide supplementary background and additional details that complement the material presented here. They expand on several of the key concepts and methods introduced in this chapter and offer further context for readers interested in exploring these topics in greater depth.
 
\vspace{10pt}
\begin{itemize} 
 \setlength{\itemsep}{5pt}
 
\item
``From the quark parton model to QCD,'' 
Davison E. Soper~\cite{Soper:2026kvo}. 

\item
``Collinear Factorization and Evolution,'' 
George Sterman, Zhite Yu~\cite{Sterman:2026vuh}. 

\item
``HERA at low-x,'' 
A M Cooper-Sarkar, P R Newman~\cite{Cooper-Sarkar:2026yzt}. 

\item
``Higher twists in QCD,'' 
W. Melnitchouk~\cite{Melnitchouk:2026isw}. 

\item
``Nuclear parton distributions and nuclear shadowing,'' 
Petja Paakkinen, Vadim Guzey~\cite{Paakkinen:2026dnh}. 

\item
``Short-range correlations in nuclei,'' 
Or Hen, Holly Szumila-Vance, Lawrence Weinstein~\cite{Hen:2026hyi}. 

\item
``Global analyses of helicity-dependent parton distribution functions,'' 
Emanuele R. Nocera~\cite{Nocera:2026est}. 

\item
``Generalized parton distributions from lattice QCD,'' 
Krzysztof Cichy, Martha Constantinou~\mbox{\cite{Cichy:2026xrh}}. 

\item
``Parton distribution functions from lattice QCD,'' 
Martha Constantinou, Krzysztof Cichy~\cite{Constantinou:2026wii}. 

\end{itemize}

\nobreak
\begin{table*}[!b]
 \textbf{\Large \qquad Nomenclature \hfill ~ \\[15pt]}
    \centering
\begin{tabular}{|>{\centering}m{0.5in}|>{\raggedright}p{5in}|}
\hline 
\textbf{TERM} & \textbf{Description}\tabularnewline
\hline 
\hline 
\textbf{DGLAP} & The Dokshitzer--Gribov--Lipatov--Altarelli--Parisi (\textbf{DGLAP})
evolution equations govern the scale dependence of parton distribution
functions (PDFs), describing how quark and gluon distributions evolve
with the energy scale of the interaction. \tabularnewline
\hline 
\textbf{DIS} & Deep Inelastic Scattering (\textbf{DIS}) is a experimental process
used to probe the internal quark and gluon structure of hadrons, providing
insight into the fundamental constituents of matter and their dynamics.
For example, a lepton $\ell$ scattering on a nuclear target $N$
can produce a scattered lepton $\ell'$ and an unobserved final state
$X$: $\ell N\to\ell'X$.\tabularnewline
\hline 
\textbf{DY} & The Drell--Yan (\textbf{DY}) process occurs when two hadrons collide,
producing a virtual boson (photon, $W^{\pm},Z$) that subsequently
decays into a lepton--antilepton pair. For example, two nuclei ($N_{1},N_{2}$)
can scatter to produce an intermediate photon $\gamma$ which decays
into a pair of leptons: $N_{1}N_{2}\to\gamma\to\ell_{1}\ell_{2}$.\tabularnewline
\hline 
\textbf{LO} & Perturbative processes are characterized by an expansion in powers
of the coupling constant. The successive contributions are classified
by their order: Leading Order (\textbf{LO}), followed by Next-to-Leading
Order (\textbf{NLO}), Next-to-Next-to-Leading Order (\textbf{NNLO}),
and so on.\tabularnewline
\hline 
\textbf{PDF} & Parton distribution functions (\textbf{PDFs}) describe the probability
distributions of finding a particular quark or gluon inside a proton
or nucleus, carrying a given fraction of the parent hadron's momentum
at a specified energy scale. For nuclear parton distribution functions,
we use the notation \textbf{nPDFs}.\tabularnewline
\hline 
\textbf{QCD} & Quantum Chromodynamics (\textbf{QCD}) is the theory of the strong
interaction, which binds quarks together to form hadrons such as protons
and neutrons. Because the strong coupling becomes large at low energies,
many aspects of QCD are not amenable to perturbative calculations
and require non-perturbative methods.\tabularnewline
\hline 
\textbf{QGP} & Quark--gluon plasma (\textbf{QGP}) is a state of matter in which
quarks and gluons, normally confined within protons and neutrons,
become deconfined and can move collectively over distances larger
than the size of individual nucleons. This extreme state of matter
can be created, for example, in high-energy collisions of heavy nuclei.\tabularnewline
\hline 
\textbf{SIH} & Single-Inclusive Hadron (\textbf{SIH}) production is a process in
which a specific hadron, such as a pion or kaon, is detected in the
final state, while all other particles are summed over inclusively.
For example, two leptons scatter to produce a pion and an unobserved
final state $X$: $\ell_{1}\ell_{2}\to\pi\,X$.\tabularnewline
\hline 
\textbf{SM} & The Standard Model (\textbf{SM}) of particle physics provides our
current theoretical framework for describing three of the four fundamental
interactions: electromagnetic, weak, and strong (\textbf{QCD}) interactions.
(Gravity is not included in this framework.) The SM has proven remarkably
successful, with its predictions tested to extraordinary precision
across a wide range of physical processes and energy scales.\tabularnewline
\hline 
\end{tabular}
\end{table*}

\end{widetext}%
\clearpage
\bibliography{extra,main}

\providecommand{\href}[2]{#2}\begingroup\raggedright\begin{thebibliography}{10}

\bibitem{ZurbanoFernandez:2020cco}
I.~Zurbano~Fernandez {\em et~al.}, ``{High-Luminosity Large Hadron Collider (HL-LHC): Technical design report},''.

\bibitem{AbdulKhalek:2021gbh}
R.~Abdul~Khalek {\em et~al.}, ``{Science Requirements and Detector Concepts for the Electron-Ion Collider}: {EIC Yellow Report},'' \href{http://dx.doi.org/10.1016/j.nuclphysa.2022.122447}{{\em Nucl. Phys. A} {\bfseries 1026} (2022) 122447}, \href{http://arxiv.org/abs/2103.05419}{{\ttfamily arXiv:2103.05419 [physics.ins-det]}}.

\bibitem{LHeC:2020van}
{\bfseries LHeC, FCC-he Study Group} Collaboration, P.~Agostini {\em et~al.}, ``{The Large Hadron{\textendash}Electron Collider at the HL-LHC},'' \href{http://dx.doi.org/10.1088/1361-6471/abf3ba}{{\em J. Phys. G} {\bfseries 48} no.~11, (2021) 110501}, \href{http://arxiv.org/abs/2007.14491}{{\ttfamily arXiv:2007.14491 [hep-ex]}}.

\bibitem{ParticleDataGroup:2024cfk}
{\bfseries Particle Data Group} Collaboration, S.~Navas {\em et~al.}, ``{Review of particle physics},'' \href{http://dx.doi.org/10.1103/PhysRevD.110.030001}{{\em Phys. Rev. D} {\bfseries 110} no.~3, (2024) 030001}.

\bibitem{Ball:2026dyb}
R.~D. Ball, T.~Giani, F.~Hekhorn, J.~t. Hoeve, T.~R. Rabemananjara, J.~Rojo, R.~Stegeman, and M.~Ubiali, ``{Parton distribution functions and theory parameters: an NNPDF perspective},'' \href{http://arxiv.org/abs/2602.24005}{{\ttfamily arXiv:2602.24005 [hep-ph]}}.

\bibitem{Cridge:2026sqj}
T.~Cridge, L.~A. Harland-Lang, M.~Reader, and R.~S. Thorne, ``{Parton distribution functions and strong coupling constant: MSHT},'' \href{http://dx.doi.org/10.1016/j.physrep.2026.09.006}{{\em Phys. Rept.} {\bfseries 1213} (2027) 1--13}, \href{http://arxiv.org/abs/2610.16573}{{\ttfamily arXiv:2610.16573 [hep-ph]}}.

\bibitem{Hou:2019efy}
T.-J. Hou {\em et~al.}, ``{New CTEQ global analysis of quantum chromodynamics with high-precision data from the LHC},'' \href{http://dx.doi.org/10.1103/PhysRevD.103.014013}{{\em Phys. Rev. D} {\bfseries 103} no.~1, (2021) 014013}, \href{http://arxiv.org/abs/1912.10053}{{\ttfamily arXiv:1912.10053 [hep-ph]}}.

\bibitem{PDF4LHCWorkingGroup:2022cjn}
{\bfseries PDF4LHC Working Group} Collaboration, R.~D. Ball {\em et~al.}, ``{The PDF4LHC21 combination of global PDF fits for the LHC Run III},'' \href{http://dx.doi.org/10.1088/1361-6471/ac7216}{{\em J. Phys. G} {\bfseries 49} no.~8, (2022) 080501}, \href{http://arxiv.org/abs/2203.05506}{{\ttfamily arXiv:2203.05506 [hep-ph]}}.

\bibitem{Soper:2026kvo}
D.~E. Soper, ``{From the quark parton model to QCD},'' \href{http://arxiv.org/abs/2606.27618}{{\ttfamily arXiv:2606.27618 [hep-ph]}}.

\bibitem{Constantinou:2026wii}
M.~Constantinou and K.~Cichy, ``{Parton distribution functions from lattice QCD},'' \href{http://arxiv.org/abs/2608.00251}{{\ttfamily arXiv:2608.00251 [hep-lat]}}.

\bibitem{Collins:1989gx}
J.~C. Collins, D.~E. Soper, and G.~F. Sterman, ``{Factorization of Hard Processes in QCD},'' \href{http://dx.doi.org/10.1142/9789814503266_0001}{{\em Adv. Ser. Direct. High Energy Phys.} {\bfseries 5} (1989) 1--91}, \href{http://arxiv.org/abs/hep-ph/0409313}{{\ttfamily arXiv:hep-ph/0409313}}.

\bibitem{xfitter2026}
xFitter Collaboration {\em et~al.}, ``{Parton distribution functions at N3LO in QCD from HERA deep-inelastic scattering data}.'' Manuscript in preparation, 2026.

\bibitem{Eskola:2021nhw}
K.~J. Eskola, P.~Paakkinen, H.~Paukkunen, and C.~A. Salgado, ``{EPPS21: a global QCD analysis of nuclear PDFs},'' \href{http://dx.doi.org/10.1140/epjc/s10052-022-10359-0}{{\em Eur. Phys. J. C} {\bfseries 82} no.~5, (2022) 413}, \href{http://arxiv.org/abs/2112.12462}{{\ttfamily arXiv:2112.12462 [hep-ph]}}.

\bibitem{AbdulKhalek:2022fyi}
R.~Abdul~Khalek, R.~Gauld, T.~Giani, E.~R. Nocera, T.~R. Rabemananjara, and J.~Rojo, ``{nNNPDF3.0: evidence for a modified partonic structure in heavy nuclei},'' \href{http://dx.doi.org/10.1140/epjc/s10052-022-10417-7}{{\em Eur. Phys. J. C} {\bfseries 82} no.~6, (2022) 507}, \href{http://arxiv.org/abs/2201.12363}{{\ttfamily arXiv:2201.12363 [hep-ph]}}.

\bibitem{nCTEQ:2026ewr}
{\bfseries nCTEQ} Collaboration, K.~Greve {\em et~al.}, ``{nCTEQ26 nuclear parton distribution functions},'' \href{http://arxiv.org/abs/2610.13633}{{\ttfamily arXiv:2610.13633 [hep-ph]}}.

\bibitem{Helenius:2021tof}
I.~Helenius, M.~Walt, and W.~Vogelsang, ``{NNLO nuclear parton distribution functions with electroweak-boson production data from the LHC},'' \href{http://dx.doi.org/10.1103/PhysRevD.105.094031}{{\em Phys. Rev. D} {\bfseries 105} no.~9, (2022) 094031}, \href{http://arxiv.org/abs/2112.11904}{{\ttfamily arXiv:2112.11904 [hep-ph]}}.

\bibitem{Carli:2010rw}
T.~Carli, D.~Clements, A.~Cooper-Sarkar, C.~Gwenlan, G.~P. Salam, F.~Siegert, P.~Starovoitov, and M.~Sutton, ``{A posteriori inclusion of parton density functions in NLO QCD final-state calculations at hadron colliders: The APPLGRID Project},'' \href{http://dx.doi.org/10.1140/epjc/s10052-010-1255-0}{{\em Eur. Phys. J. C} {\bfseries 66} (2010) 503--524}, \href{http://arxiv.org/abs/0911.2985}{{\ttfamily arXiv:0911.2985 [hep-ph]}}.

\bibitem{Kluge:2006xs}
T.~Kluge, K.~Rabbertz, and M.~Wobisch, \href{http://dx.doi.org/10.1142/9789812706706_0110}{``{FastNLO: Fast pQCD calculations for PDF fits},''} in {\em {14th International Workshop on Deep Inelastic Scattering}}, pp.~483--486.
\newblock 9, 2006.
\newblock \href{http://arxiv.org/abs/hep-ph/0609285}{{\ttfamily arXiv:hep-ph/0609285}}.

\bibitem{Carrazza:2020gss}
S.~Carrazza, E.~R. Nocera, C.~Schwan, and M.~Zaro, ``{PineAPPL: combining EW and QCD corrections for fast evaluation of LHC processes},'' \href{http://dx.doi.org/10.1007/JHEP12(2020)108}{{\em JHEP} {\bfseries 12} (2020) 108}, \href{http://arxiv.org/abs/2008.12789}{{\ttfamily arXiv:2008.12789 [hep-ph]}}.

\bibitem{NNPDF:2014otw}
{\bfseries NNPDF} Collaboration, R.~D. Ball {\em et~al.}, ``{Parton distributions for the LHC Run II},'' \href{http://dx.doi.org/10.1007/JHEP04(2015)040}{{\em JHEP} {\bfseries 04} (2015) 040}, \href{http://arxiv.org/abs/1410.8849}{{\ttfamily arXiv:1410.8849 [hep-ph]}}.

\bibitem{Khanpour:2020zyu}
H.~Khanpour, M.~Soleymaninia, S.~Atashbar~Tehrani, H.~Spiesberger, and V.~Guzey, ``{Nuclear parton distribution functions with uncertainties in a general mass variable flavor number scheme},'' \href{http://dx.doi.org/10.1103/PhysRevD.104.034010}{{\em Phys. Rev. D} {\bfseries 104} no.~3, (2021) 034010}, \href{http://arxiv.org/abs/2010.00555}{{\ttfamily arXiv:2010.00555 [hep-ph]}}.

\bibitem{deFlorian:2011fp}
D.~de~Florian, R.~Sassot, P.~Zurita, and M.~Stratmann, ``{Global Analysis of Nuclear Parton Distributions},'' \href{http://dx.doi.org/10.1103/PhysRevD.85.074028}{{\em Phys. Rev. D} {\bfseries 85} (2012) 074028}, \href{http://arxiv.org/abs/1112.6324}{{\ttfamily arXiv:1112.6324 [hep-ph]}}.

\bibitem{Klasen:2023uqj}
M.~Klasen and H.~Paukkunen, ``{Nuclear Parton Distribution Functions After the First Decade of LHC Data},'' \href{http://dx.doi.org/10.1146/annurev-nucl-102122-022747}{{\em Ann. Rev. Nucl. Part. Sci.} {\bfseries 74} no.~1, (2024) 49--87}, \href{http://arxiv.org/abs/2311.00450}{{\ttfamily arXiv:2311.00450 [hep-ph]}}.

\bibitem{Arleo:2025oos}
F.~Arleo {\em et~al.}, ``{Nuclear cold QCD: Review and future strategy},'' \href{http://dx.doi.org/10.1103/4jd1-tgh5}{{\em Phys. Rev. C} {\bfseries 113} no.~4, (2026) 040501}, \href{http://arxiv.org/abs/2506.17454}{{\ttfamily arXiv:2506.17454 [hep-ph]}}.

\bibitem{nCTEQ:2023cpo}
{\bfseries nCTEQ} Collaboration, A.~W. Denniston {\em et~al.}, ``{Modification of Quark-Gluon Distributions in Nuclei by Correlated Nucleon Pairs},'' \href{http://dx.doi.org/10.1103/PhysRevLett.133.152502}{{\em Phys. Rev. Lett.} {\bfseries 133} no.~15, (2024) 152502}, \href{http://arxiv.org/abs/2312.16293}{{\ttfamily arXiv:2312.16293 [hep-ph]}}.

\bibitem{Ruiz:2023ozv}
R.~Ruiz {\em et~al.}, ``{Target mass corrections in lepton{\textendash}nucleus DIS: Theory and applications to nuclear PDFs},'' \href{http://dx.doi.org/10.1016/j.ppnp.2023.104096}{{\em Prog. Part. Nucl. Phys.} {\bfseries 136} (2024) 104096}, \href{http://arxiv.org/abs/2301.07715}{{\ttfamily arXiv:2301.07715 [hep-ph]}}.

\bibitem{Paakkinen:2026dnh}
P.~Paakkinen and V.~Guzey, ``{Nuclear parton distributions and nuclear shadowing},''
\newblock 6, 2026.
\newblock \href{http://arxiv.org/abs/2606.08830}{{\ttfamily arXiv:2606.08830 [hep-ph]}}.

\bibitem{Kovarik:2010uv}
K.~Kovarik, I.~Schienbein, F.~I. Olness, J.~Y. Yu, C.~Keppel, J.~G. Morfin, J.~F. Owens, and T.~Stavreva, ``{Nuclear Corrections in Neutrino-Nucleus DIS and Their Compatibility with Global NPDF Analyses},'' \href{http://dx.doi.org/10.1103/PhysRevLett.106.122301}{{\em Phys. Rev. Lett.} {\bfseries 106} (2011) 122301}, \href{http://arxiv.org/abs/1012.0286}{{\ttfamily arXiv:1012.0286 [hep-ph]}}.

\bibitem{Muzakka:2022wey}
K.~F. Muzakka {\em et~al.}, ``{Compatibility of neutrino DIS data and its impact on nuclear parton distribution functions},'' \href{http://dx.doi.org/10.1103/PhysRevD.106.074004}{{\em Phys. Rev. D} {\bfseries 106} no.~7, (2022) 074004}, \href{http://arxiv.org/abs/2204.13157}{{\ttfamily arXiv:2204.13157 [hep-ph]}}.

\bibitem{PDFLattice2024}
PDFLattice2024 {\em et~al.}, ``{Parton distributions and lattice QCD calculations: Uncertainty Quantification (PDFLattice2024)}.'' Manuscript in preparation, 2026.

\bibitem{Bailey:2020ooq}
S.~Bailey, T.~Cridge, L.~A. Harland-Lang, A.~D. Martin, and R.~S. Thorne, ``{Parton distributions from LHC, HERA, Tevatron and fixed target data: MSHT20 PDFs},'' \href{http://dx.doi.org/10.1140/epjc/s10052-021-09057-0}{{\em Eur. Phys. J. C} {\bfseries 81} no.~4, (2021) 341}, \href{http://arxiv.org/abs/2012.04684}{{\ttfamily arXiv:2012.04684 [hep-ph]}}.

\bibitem{NNPDF:2024dpb}
{\bfseries NNPDF} Collaboration, R.~D. Ball {\em et~al.}, ``{Determination of the theory uncertainties from missing higher orders on NNLO parton distributions with percent accuracy},'' \href{http://dx.doi.org/10.1140/epjc/s10052-024-12772-z}{{\em Eur. Phys. J. C} {\bfseries 84} no.~5, (2024) 517}, \href{http://arxiv.org/abs/2401.10319}{{\ttfamily arXiv:2401.10319 [hep-ph]}}.

\bibitem{Kovarik:2015cma}
K.~Kovarik {\em et~al.}, ``{nCTEQ15 - Global analysis of nuclear parton distributions with uncertainties in the CTEQ framework},'' \href{http://dx.doi.org/10.1103/PhysRevD.93.085037}{{\em Phys. Rev. D} {\bfseries 93} no.~8, (2016) 085037}, \href{http://arxiv.org/abs/1509.00792}{{\ttfamily arXiv:1509.00792 [hep-ph]}}.

\bibitem{Ball:2022qks}
{\bfseries NNPDF} Collaboration, R.~D. Ball, A.~Candido, J.~Cruz-Martinez, S.~Forte, T.~Giani, F.~Hekhorn, K.~Kudashkin, G.~Magni, and J.~Rojo, ``{Evidence for intrinsic charm quarks in the proton},'' \href{http://dx.doi.org/10.1038/s41586-022-04998-2}{{\em Nature} {\bfseries 608} no.~7923, (2022) 483--487}, \href{http://arxiv.org/abs/2208.08372}{{\ttfamily arXiv:2208.08372 [hep-ph]}}.

\bibitem{Lyonnet:2015dca}
F.~Lyonnet, A.~Kusina, T.~Je{\v{z}}o, K.~Kovar{\'\i}k, F.~Olness, I.~Schienbein, and J.-Y. Yu, ``{On the intrinsic bottom content of the nucleon and its impact on heavy new physics at the LHC},'' \href{http://dx.doi.org/10.1007/JHEP07(2015)141}{{\em JHEP} {\bfseries 07} (2015) 141}, \href{http://arxiv.org/abs/1504.05156}{{\ttfamily arXiv:1504.05156 [hep-ph]}}.

\bibitem{NuTeV:2007uwm}
{\bfseries NuTeV} Collaboration, D.~Mason {\em et~al.}, ``{Measurement of the Nucleon Strange-Antistrange Asymmetry at Next-to-Leading Order in QCD from NuTeV Dimuon Data},'' \href{http://dx.doi.org/10.1103/PhysRevLett.99.192001}{{\em Phys. Rev. Lett.} {\bfseries 99} (2007) 192001}.

\bibitem{Catani:2004nc}
S.~Catani, D.~de~Florian, G.~Rodrigo, and W.~Vogelsang, ``{Perturbative generation of a strange-quark asymmetry in the nucleon},'' \href{http://dx.doi.org/10.1103/PhysRevLett.93.152003}{{\em Phys. Rev. Lett.} {\bfseries 93} (2004) 152003}, \href{http://arxiv.org/abs/hep-ph/0404240}{{\ttfamily arXiv:hep-ph/0404240}}.

\bibitem{Accardi:2016qay}
A.~Accardi, L.~T. Brady, W.~Melnitchouk, J.~F. Owens, and N.~Sato, ``{Constraints on large-$x$ parton distributions from new weak boson production and deep-inelastic scattering data},'' \href{http://dx.doi.org/10.1103/PhysRevD.93.114017}{{\em Phys. Rev. D} {\bfseries 93} no.~11, (2016) 114017}, \href{http://arxiv.org/abs/1602.03154}{{\ttfamily arXiv:1602.03154 [hep-ph]}}.

\bibitem{Devenish:2004pb}
R.~Devenish and A.~Cooper-Sarkar, \href{http://dx.doi.org/10.1093/acprof:oso/9780198506713.001.0001}{{\em {Deep inelastic scattering}}}.
\newblock 2004.

\bibitem{Spezzano:2025kvi}
E.~Spezzano, T.~Je{\v{z}}o, M.~Klasen, P.~Risse, and I.~Schienbein, ``{NLO heavy-quark contributions to DIS structure functions in the ACOT scheme},'' \href{http://dx.doi.org/10.22323/1.512.0136}{{\em PoS} {\bfseries DIS2025} (2025) 136}, \href{http://arxiv.org/abs/2511.02407}{{\ttfamily arXiv:2511.02407 [hep-ph]}}.

\bibitem{Callan:1969uq}
C.~G. Callan, Jr. and D.~J. Gross, ``{High-energy electroproduction and the constitution of the electric current},'' \href{http://dx.doi.org/10.1103/PhysRevLett.22.156}{{\em Phys. Rev. Lett.} {\bfseries 22} (1969) 156--159}.

\bibitem{Schwartz:2010bz}
{\bfseries H1, ZEUS} Collaboration, J.~Schwartz, ``{The Longitudinal Proton Structure Function at HERA},'' in {\em {21st Hadron Collider Physics Symposium}}.
\newblock 10, 2010.
\newblock \href{http://arxiv.org/abs/1010.1023}{{\ttfamily arXiv:1010.1023 [hep-ex]}}.

\bibitem{Nocera:2026est}
E.~R. Nocera, ``{Global analyses of helicity-dependent parton distribution functions},''
\newblock 7, 2026.
\newblock \href{http://arxiv.org/abs/2607.24613}{{\ttfamily arXiv:2607.24613 [hep-ph]}}.

\bibitem{Segarra:2020gtj}
E.~P. Segarra {\em et~al.}, ``{Extending nuclear PDF analyses into the high-$x$ , low-$Q^2$ region},'' \href{http://dx.doi.org/10.1103/PhysRevD.103.114015}{{\em Phys. Rev. D} {\bfseries 103} no.~11, (2021) 114015}, \href{http://arxiv.org/abs/2012.11566}{{\ttfamily arXiv:2012.11566 [hep-ph]}}.

\bibitem{Li:2023yda}
S.~Li, A.~Accardi, M.~Cerutti, I.~P. Fernando, C.~E. Keppel, W.~Melnitchouk, P.~Monaghan, G.~Niculescu, M.~I. Niculescu, and J.~F. Owens, ``{Extraction of the neutron F2 structure function from inclusive proton and deuteron deep-inelastic scattering data},'' \href{http://dx.doi.org/10.1103/PhysRevD.109.074036}{{\em Phys. Rev. D} {\bfseries 109} no.~7, (2024) 074036}, \href{http://arxiv.org/abs/2309.16851}{{\ttfamily arXiv:2309.16851 [hep-ph]}}.

\bibitem{Alekhin:2022tip}
S.~I. Alekhin, S.~A. Kulagin, and R.~Petti, ``{Nuclear effects in the deuteron and global QCD analyses},'' \href{http://dx.doi.org/10.1103/PhysRevD.105.114037}{{\em Phys. Rev. D} {\bfseries 105} no.~11, (2022) 114037}, \href{http://arxiv.org/abs/2203.07333}{{\ttfamily arXiv:2203.07333 [hep-ph]}}.

\bibitem{Hen:2026hyi}
O.~Hen, H.~Szumila-Vance, and L.~Weinstein, ``{Short-range correlations in nuclei},'' \href{http://arxiv.org/abs/2605.12626}{{\ttfamily arXiv:2605.12626 [nucl-ex]}}.

\bibitem{Melnitchouk:2026isw}
W.~Melnitchouk, ``{Higher twists in QCD},''
\newblock 9, 2026.
\newblock \href{http://arxiv.org/abs/2609.19620}{{\ttfamily arXiv:2609.19620 [hep-ph]}}.

\bibitem{Morfin:2021ujm}
J.~G. Morf{\'\i}n, ``{From Gargamelle to MINERvA: exploring the structure of the nucleon with neutrinos},'' \href{http://dx.doi.org/10.1140/epjs/s11734-021-00298-4}{{\em Eur. Phys. J. ST} {\bfseries 230} no.~24, (2021) 4221--4241}.

\bibitem{CHORUS:2005cpn}
{\bfseries CHORUS} Collaboration, G.~Onengut {\em et~al.}, ``{Measurement of nucleon structure functions in neutrino scattering},'' \href{http://dx.doi.org/10.1016/j.physletb.2005.10.062}{{\em Phys. Lett. B} {\bfseries 632} (2006) 65--75}.

\bibitem{NuTeV:2001dfo}
{\bfseries NuTeV} Collaboration, M.~Goncharov {\em et~al.}, ``{Precise Measurement of Dimuon Production Cross-Sections in $\nu_{\mu}$ Fe and $\bar{\nu}_{\mu}$ Fe Deep Inelastic Scattering at the Tevatron.},'' \href{http://dx.doi.org/10.1103/PhysRevD.64.112006}{{\em Phys. Rev. D} {\bfseries 64} (2001) 112006}, \href{http://arxiv.org/abs/hep-ex/0102049}{{\ttfamily arXiv:hep-ex/0102049}}.

\bibitem{NuTeV:2005wsg}
{\bfseries NuTeV} Collaboration, M.~Tzanov {\em et~al.}, ``{Precise measurement of neutrino and anti-neutrino differential cross sections},'' \href{http://dx.doi.org/10.1103/PhysRevD.74.012008}{{\em Phys. Rev. D} {\bfseries 74} (2006) 012008}, \href{http://arxiv.org/abs/hep-ex/0509010}{{\ttfamily arXiv:hep-ex/0509010}}.

\bibitem{Paukkunen:2013grz}
H.~Paukkunen and C.~A. Salgado, ``{Agreement of Neutrino Deep Inelastic Scattering Data with Global Fits of Parton Distributions},'' \href{http://dx.doi.org/10.1103/PhysRevLett.110.212301}{{\em Phys. Rev. Lett.} {\bfseries 110} no.~21, (2013) 212301}, \href{http://arxiv.org/abs/1302.2001}{{\ttfamily arXiv:1302.2001 [hep-ph]}}.

\bibitem{Paukkunen:2010hb}
H.~Paukkunen and C.~A. Salgado, ``{Compatibility of neutrino DIS data and global analyses of parton distribution functions},'' \href{http://dx.doi.org/10.1007/JHEP07(2010)032}{{\em JHEP} {\bfseries 07} (2010) 032}, \href{http://arxiv.org/abs/1004.3140}{{\ttfamily arXiv:1004.3140 [hep-ph]}}.

\bibitem{Arratia:2020azl}
M.~Arratia, Y.~Furletova, T.~J. Hobbs, F.~Olness, and S.~J. Sekula, ``{Charm jets as a probe for strangeness at the future Electron-Ion Collider},'' \href{http://dx.doi.org/10.1103/PhysRevD.103.074023}{{\em Phys. Rev. D} {\bfseries 103} no.~7, (2021) 074023}, \href{http://arxiv.org/abs/2006.12520}{{\ttfamily arXiv:2006.12520 [hep-ph]}}.

\bibitem{CCFR:1994ikl}
{\bfseries CCFR} Collaboration, A.~O. Bazarko {\em et~al.}, ``{Determination of the strange quark content of the nucleon from a next-to-leading order QCD analysis of neutrino charm production},'' \href{http://dx.doi.org/10.1007/BF01571875}{{\em Z. Phys. C} {\bfseries 65} (1995) 189--198}, \href{http://arxiv.org/abs/hep-ex/9406007}{{\ttfamily arXiv:hep-ex/9406007}}.

\bibitem{Drell:1970wh}
S.~D. Drell and T.-M. Yan, ``{Massive Lepton Pair Production in Hadron-Hadron Collisions at High-Energies},'' \href{http://dx.doi.org/10.1103/PhysRevLett.25.316}{{\em Phys. Rev. Lett.} {\bfseries 25} (1970) 316--320}. [Erratum: Phys.Rev.Lett. 25, 902 (1970)].

\bibitem{SeaQuest:2021zxb}
{\bfseries SeaQuest} Collaboration, J.~Dove {\em et~al.}, ``{The asymmetry of antimatter in the proton},'' \href{http://dx.doi.org/10.1038/s41586-022-04707-z}{{\em Nature} {\bfseries 590} no.~7847, (2021) 561--565}, \href{http://arxiv.org/abs/2103.04024}{{\ttfamily arXiv:2103.04024 [hep-ph]}}. [Erratum: Nature 604, E26 (2022)].

\bibitem{FNALE906SeaQuest:2025kjo}
{\bfseries FNAL E906/SeaQuest} Collaboration, C.~H. Leung {\em et~al.}, ``{Final SeaQuest Results on the Flavor Asymmetry of the Proton Light-Quark Sea with Proton-Induced Drell-Yan Process},'' \href{http://dx.doi.org/10.1103/fdrg-gw3s}{{\em Phys. Rev. Lett.} {\bfseries 136} no.~17, (2026) 171901}, \href{http://arxiv.org/abs/2512.17564}{{\ttfamily arXiv:2512.17564 [hep-ex]}}.

\bibitem{ATLAS:2016nqi}
{\bfseries ATLAS} Collaboration, M.~Aaboud {\em et~al.}, ``{Precision measurement and interpretation of inclusive $W^+$ , $W^-$ and $Z/\gamma ^*$ production cross sections with the ATLAS detector},'' \href{http://dx.doi.org/10.1140/epjc/s10052-017-4911-9}{{\em Eur. Phys. J. C} {\bfseries 77} no.~6, (2017) 367}, \href{http://arxiv.org/abs/1612.03016}{{\ttfamily arXiv:1612.03016 [hep-ex]}}.

\bibitem{CMS:2013wql}
{\bfseries CMS} Collaboration, S.~Chatrchyan {\em et~al.}, ``{Measurement of Associated W + Charm Production in pp Collisions at $\sqrt{s}$ = 7 TeV},'' \href{http://dx.doi.org/10.1007/JHEP02(2014)013}{{\em JHEP} {\bfseries 02} (2014) 013}, \href{http://arxiv.org/abs/1310.1138}{{\ttfamily arXiv:1310.1138 [hep-ex]}}.

\bibitem{Cooper-Sarkar:2018ufj}
A.~M. Cooper-Sarkar and K.~Wichmann, ``{QCD analysis of the ATLAS and CMS $W^{\pm}$ and $Z$ cross-section measurements and implications for the strange sea density},'' \href{http://dx.doi.org/10.1103/PhysRevD.98.014027}{{\em Phys. Rev. D} {\bfseries 98} no.~1, (2018) 014027}, \href{http://arxiv.org/abs/1803.00968}{{\ttfamily arXiv:1803.00968 [hep-ex]}}.

\bibitem{Kusina:2016fxy}
A.~Kusina, F.~Lyonnet, D.~B. Clark, E.~Godat, T.~Jezo, K.~Kovarik, F.~I. Olness, I.~Schienbein, and J.~Y. Yu, ``{Vector boson production in pPb and PbPb collisions at the LHC and its impact on nCTEQ15 PDFs},'' \href{http://dx.doi.org/10.1140/epjc/s10052-017-5036-x}{{\em Eur. Phys. J. C} {\bfseries 77} no.~7, (2017) 488}, \href{http://arxiv.org/abs/1610.02925}{{\ttfamily arXiv:1610.02925 [nucl-th]}}.

\bibitem{Helenius:2026uuz}
I.~Helenius, H.~Paukkunen, and S.~Yrj{\"a}nheikki, ``{Dimuon production in neutrino-nucleus collisions at next-to-next-to-leading order in perturbative QCD},'' \href{http://dx.doi.org/10.1007/JHEP06(2026)254}{{\em JHEP} {\bfseries 06} (2026) 254}, \href{http://arxiv.org/abs/2603.09646}{{\ttfamily arXiv:2603.09646 [hep-ph]}}.

\bibitem{CMS:2018jpl}
{\bfseries CMS} Collaboration, A.~M. Sirunyan {\em et~al.}, ``{Constraining gluon distributions in nuclei using dijets in proton-proton and proton-lead collisions at $\sqrt{s_{_\mathrm{NN}}} =$ 5.02 TeV},'' \href{http://dx.doi.org/10.1103/PhysRevLett.121.062002}{{\em Phys. Rev. Lett.} {\bfseries 121} no.~6, (2018) 062002}, \href{http://arxiv.org/abs/1805.04736}{{\ttfamily arXiv:1805.04736 [hep-ex]}}.

\bibitem{Niehues2024}
J.~Niehues, ``{Jet Production at the LHC},'' {Bachelor's thesis}, Universit\"at M\"uenster, Institute for Theoretical Physics, M\"unster Germany, 2024.

\bibitem{Larkoski:2024uoc}
A.~J. Larkoski, ``{QCD masterclass lectures on jet physics and machine learning},'' \href{http://dx.doi.org/10.1140/epjc/s10052-024-13341-0}{{\em Eur. Phys. J. C} {\bfseries 84} no.~10, (2024) 1117}, \href{http://arxiv.org/abs/2407.04897}{{\ttfamily arXiv:2407.04897 [hep-ph]}}.

\bibitem{Duwentaster:2021ioo}
P.~Duwent{\"a}ster, L.~A. Husov{\'a}, T.~Je{\v{z}}o, M.~Klasen, K.~Kova{\v{r}}{\'\i}k, A.~Kusina, K.~F. Muzakka, F.~I. Olness, I.~Schienbein, and J.~Y. Yu, ``{Impact of inclusive hadron production data on nuclear gluon PDFs},'' \href{http://dx.doi.org/10.1103/PhysRevD.104.094005}{{\em Phys. Rev. D} {\bfseries 104} (2021) 094005}, \href{http://arxiv.org/abs/2105.09873}{{\ttfamily arXiv:2105.09873 [hep-ph]}}.

\bibitem{Kom:2011bd}
C.~H. Kom, A.~Kulesza, and W.~J. Stirling, ``{Pair Production of J/psi as a Probe of Double Parton Scattering at LHCb},'' \href{http://dx.doi.org/10.1103/PhysRevLett.107.082002}{{\em Phys. Rev. Lett.} {\bfseries 107} (2011) 082002}, \href{http://arxiv.org/abs/1105.4186}{{\ttfamily arXiv:1105.4186 [hep-ph]}}.

\bibitem{Kusina:2020dki}
A.~Kusina, J.-P. Lansberg, I.~Schienbein, and H.-S. Shao, ``{Reweighted nuclear PDFs using heavy-flavor production data at the LHC},'' \href{http://dx.doi.org/10.1103/PhysRevD.104.014010}{{\em Phys. Rev. D} {\bfseries 104} no.~1, (2021) 014010}, \href{http://arxiv.org/abs/2012.11462}{{\ttfamily arXiv:2012.11462 [hep-ph]}}.

\bibitem{Kusina:2017gkz}
A.~Kusina, J.-P. Lansberg, I.~Schienbein, and H.-S. Shao, ``{Gluon Shadowing in Heavy-Flavor Production at the LHC},'' \href{http://dx.doi.org/10.1103/PhysRevLett.121.052004}{{\em Phys. Rev. Lett.} {\bfseries 121} no.~5, (2018) 052004}, \href{http://arxiv.org/abs/1712.07024}{{\ttfamily arXiv:1712.07024 [hep-ph]}}.

\bibitem{Duwentaster:2022kpv}
P.~Duwent{\"a}ster, T.~Je{\v{z}}o, M.~Klasen, K.~Kova{\v{r}}{\'\i}k, A.~Kusina, K.~F. Muzakka, F.~I. Olness, R.~Ruiz, I.~Schienbein, and J.~Y. Yu, ``{Impact of heavy quark and quarkonium data on nuclear gluon PDFs},'' \href{http://dx.doi.org/10.1103/PhysRevD.105.114043}{{\em Phys. Rev. D} {\bfseries 105} no.~11, (2022) 114043}, \href{http://arxiv.org/abs/2204.09982}{{\ttfamily arXiv:2204.09982 [hep-ph]}}.

\bibitem{Pumplin:2001ct}
J.~Pumplin, D.~Stump, R.~Brock, D.~Casey, J.~Huston, J.~Kalk, H.~L. Lai, and W.~K. Tung, ``{Uncertainties of predictions from parton distribution functions. 2. The Hessian method},'' \href{http://dx.doi.org/10.1103/PhysRevD.65.014013}{{\em Phys. Rev. D} {\bfseries 65} (2001) 014013}, \href{http://arxiv.org/abs/hep-ph/0101032}{{\ttfamily arXiv:hep-ph/0101032}}.

\bibitem{Ball:2008by}
{\bfseries NNPDF} Collaboration, R.~D. Ball, L.~Del~Debbio, S.~Forte, A.~Guffanti, J.~I. Latorre, A.~Piccione, J.~Rojo, and M.~Ubiali, ``{A Determination of parton distributions with faithful uncertainty estimation},'' \href{http://dx.doi.org/10.1016/j.nuclphysb.2008.09.037}{{\em Nucl. Phys. B} {\bfseries 809} (2009) 1--63}, \href{http://arxiv.org/abs/0808.1231}{{\ttfamily arXiv:0808.1231 [hep-ph]}}. [Erratum: Nucl.Phys.B 816, 293 (2009)].

\bibitem{DelDebbio:2004xtd}
{\bfseries NNPDF} Collaboration, L.~Del~Debbio, S.~Forte, J.~I. Latorre, A.~Piccione, and J.~Rojo, ``{Unbiased determination of the proton structure function F(2)**p with faithful uncertainty estimation},'' \href{http://dx.doi.org/10.1088/1126-6708/2005/03/080}{{\em JHEP} {\bfseries 03} (2005) 080}, \href{http://arxiv.org/abs/hep-ph/0501067}{{\ttfamily arXiv:hep-ph/0501067}}.

\bibitem{Watt:2012tq}
G.~Watt and R.~S. Thorne, ``{Study of Monte Carlo approach to experimental uncertainty propagation with MSTW 2008 PDFs},'' \href{http://dx.doi.org/10.1007/JHEP08(2012)052}{{\em JHEP} {\bfseries 08} (2012) 052}, \href{http://arxiv.org/abs/1205.4024}{{\ttfamily arXiv:1205.4024 [hep-ph]}}.

\bibitem{Hou:2016sho}
T.-J. Hou {\em et~al.}, ``{Reconstruction of Monte Carlo replicas from Hessian parton distributions},'' \href{http://dx.doi.org/10.1007/JHEP03(2017)099}{{\em JHEP} {\bfseries 03} (2017) 099}, \href{http://arxiv.org/abs/1607.06066}{{\ttfamily arXiv:1607.06066 [hep-ph]}}.

\bibitem{Carrazza:2015aoa}
S.~Carrazza, S.~Forte, Z.~Kassabov, J.~I. Latorre, and J.~Rojo, ``{An Unbiased Hessian Representation for Monte Carlo PDFs},'' \href{http://dx.doi.org/10.1140/epjc/s10052-015-3590-7}{{\em Eur. Phys. J. C} {\bfseries 75} no.~8, (2015) 369}, \href{http://arxiv.org/abs/1505.06736}{{\ttfamily arXiv:1505.06736 [hep-ph]}}.

\bibitem{Risse:2025qlo}
P.~Risse, N.~Derakhshanian, T.~Jezo, K.~Kovarik, and A.~Kusina, ``{Determination of proton PDF uncertainties with Markov chain Monte~Carlo},'' \href{http://dx.doi.org/10.1103/5y5y-5yhy}{{\em Phys. Rev. D} {\bfseries 113} no.~5, (2026) 054049}, \href{http://arxiv.org/abs/2510.16158}{{\ttfamily arXiv:2510.16158 [hep-ph]}}.

\bibitem{Derakhshanian:2026zkx}
N.~Derakhshanian, P.~Risse, T.~Jezo, M.~Klasen, K.~Kovarik, and A.~Kusina, ``{Determination of nuclear PDFs using Markov chain Monte~Carlo methods},'' \href{http://dx.doi.org/10.1103/6bpd-yrm4}{{\em Phys. Rev. D} {\bfseries 114} no.~3, (2026) 034037}, \href{http://arxiv.org/abs/2603.13150}{{\ttfamily arXiv:2603.13150 [hep-ph]}}.

\bibitem{Eskola:2022rlm}
K.~J. Eskola, P.~Paakkinen, H.~Paukkunen, and C.~A. Salgado, ``{Proton-PDF uncertainties in extracting nuclear PDFs from $W^\pm $ production in p+Pb collisions},'' \href{http://dx.doi.org/10.1140/epjc/s10052-022-10179-2}{{\em Eur. Phys. J. C} {\bfseries 82} no.~3, (2022) 271}, \href{http://arxiv.org/abs/2202.01074}{{\ttfamily arXiv:2202.01074 [hep-ph]}}.

\bibitem{Sterman:2026vuh}
G.~Sterman and Z.~Yu, {\em {Collinear Factorization and Evolution}}.
\newblock 10, 2026.
\newblock \href{http://arxiv.org/abs/2610.38666}{{\ttfamily arXiv:2610.38666 [hep-ph]}}.

\bibitem{Cooper-Sarkar:2026yzt}
A.~M. Cooper-Sarkar and P.~R. Newman, ``{HERA at low-x},'' \href{http://arxiv.org/abs/2610.26393}{{\ttfamily arXiv:2610.26393 [hep-ph]}}.

\bibitem{Cichy:2026xrh}
K.~Cichy and M.~Constantinou, ``{Generalized parton distributions from lattice QCD},'' \href{http://arxiv.org/abs/2607.29574}{{\ttfamily arXiv:2607.29574 [hep-lat]}}.

\end{thebibliography}\endgroup

\end{document}